\documentclass[11pt,a4paper]{article}
\usepackage[margin=2.5cm]{geometry}
\usepackage{amsmath,amssymb,amsthm}
\usepackage{graphicx}
\usepackage{booktabs,array,tabularx}
\usepackage{enumitem}
\usepackage{xcolor}
\usepackage{tikz}
\usetikzlibrary{arrows.meta,positioning}
\usepackage[numbers,sort&compress]{natbib}
\usepackage[hidelinks]{hyperref}
\usepackage{float}

\newcommand{\dd}{\mathrm{d}}
\newcommand{\eff}{\mathrm{eff}}

\theoremstyle{remark}

\definecolor{fwdc}{HTML}{D9620B}
\definecolor{revc}{HTML}{0F5E5E}
\definecolor{xfill}{HTML}{EFEFEF}
\definecolor{xbfill}{HTML}{FDEBD8}
\definecolor{xbbfill}{HTML}{DCEFEC}
\definecolor{notec}{HTML}{1F4E9C}
\tikzset{
  sp/.style={draw=black!70,rounded corners=3pt,align=center,minimum height=0.95cm,text width=2.05cm,font=\small},
  fwd/.style={-{Stealth[length=2.2mm]},thick,draw=fwdc},
  rev/.style={-{Stealth[length=2.2mm]},thick,draw=revc},
  lab/.style={font=\small,inner sep=1pt},
  nt/.style={font=\footnotesize\itshape,text=notec,align=center},
}
\begin{document}

\title{Multi-state nodes and the node reduction approximation}
% TODO: confirm author list, order and affiliations
\author{Chathranee Jayathilaka\thanks{School of Mathematics, Monash University, Clayton, VIC 3800, Australia.}
\and Mark B. Flegg\footnotemark[1]}
\date{}
\maketitle

\begin{abstract}
Network-level models of signalling pathways represent each protein by a single activity variable and each interaction by an activating or inhibiting edge. Results at this level, such as when a pathway can be rewritten in an all-activation (oriented) form and when it carries travelling activation fronts, assume that every node switches between one inactive and one active form. Many signalling proteins, including the mitogen-activated protein kinases of the ERK cascade, are instead activated in two sequential phosphorylation steps through an intermediate form. We ask when such a node can be replaced by a two-form node with effective parameters, and what is lost when it cannot. We build a three-form node in which each step obeys the Michaelis--Menten edge law of the network-level model, with catalytic or first-order (relaxation) deactivation, and reduce a to a two-form node by a quasi-steady-state closure of the first step. Resting states do not depend on the step timescales. In the mass-action limit the reduction is exact, but only with an effective bias that depends on the input and lies below the nominal bias. Because only the intermediate form can be activated, a two-form node that copies the kinetic parameters always over-activates, and a fitted node needs a lower bias, a lower saturation and a slightly slower timescale; a Latin hypercube study of $10^4$ parameter sets confirms the downward bias shift throughout parameter space. At the pathway level, three-form pathways are never exactly orientable, and the orientation error at steady state is smallest near a nominal bias of $\sqrt5-2$, where the fitted node is close to unbiased; with a full stimulus, by contrast, the error mainly measures differences in response time. The intermediate form also makes the response to a weak upstream signal quadratic, so the inactive state of a uniform pathway is stable for every bias below one. Three-form pathways are therefore bistable, and carry constant-speed fronts, over a wider range of bias than two-form pathways, although these fronts are slower; with relaxation deactivation, the three-form node is bistable whereas its two-form counterpart never is.
\end{abstract}


%==================================================================
\section{Introduction}\label{sec:intro}
%==================================================================

Cells sense and integrate extracellular cues—growth factors, hormones, and environmental stress—through signalling pathways: directed chains of molecular interactions in which the state of one component modulates the next \cite{hunter2000signaling,azeloglu2015signaling}. The mitogen-activated protein kinase (MAPK) cascade is a canonical example. In its archetypal three-tier architecture, a MAPK kinase kinase (MAP3K) activates a MAPK kinase (MAP2K, e.g.\ MEK), which then activates a MAPK (e.g.\ ERK). This module is conserved from yeast to mammals \cite{widmann1999mitogen,pearson2001mitogen} and helps translate transient biochemical signals into cell-fate decisions such as proliferation, differentiation, and survival \cite{chang2001mammalian}.

Signalling pathways can be modelled at multiple levels of resolution. At the \emph{kinetic level}, proteins are represented by their distinct chemical forms and interactions by reaction fluxes between those forms. At the \emph{network level}, each protein is often compressed into a single activity variable and each interaction into an activating or inhibiting edge. Network-level models emphasise circuit structure and are well suited to questions about motifs, sign patterns, and signal transmission along long chains. In earlier work we developed a network-level formulation with an edge law derived from Michaelis--Menten kinetics. One study \cite{jayathilaka2024two} identified when inhibition can be approximated as inverse activation, enabling reduction to an \emph{oriented} all-activation pathway, while another \cite{jayathilaka2024wave} determined when uniform pathways support travelling activation fronts and predicted their speeds to support reduced network ODE models based on downstream information transfer rather than explicit intermediate-state dynamics.

A key simplifying assumption in those analyses is that each node behaves as a two-form (inactive/active) switch. Many signalling proteins are activated in multiple steps. In the case of the aforementioned ERK cascade, for example, MAPK activation requires phosphorylation on two sites, typically added sequentially by MEK through a distributive mechanism \cite{FerrellBhatt1997}. The kinase then occupies three interconverting forms (unphosphorylated, monophosphorylated, and doubly phosphorylated), with most activity residing in the doubly phosphorylated species \cite{HuangFerrell1996,Markevich2004}. Such multi-step activation can strongly reshape input--output behaviour, generating ultrasensitivity, thresholds, and bistability \cite{HuangFerrell1996,gunawardena2005multisite,Markevich2004}. What is less clear is how these biochemical details modify conclusions drawn from network-level models \cite{jayathilaka2024two,jayathilaka2024wave}.

Reduced descriptions based on the same two-form active/inactive node framework are also practically useful beyond the analyses above. Such coarse-grained signalling models are routinely used to interpret large perturbation datasets, to compare candidate network topologies, and to build predictive models for pathway-targeted interventions, where detailed kinetic parameterisation is rarely available \cite{kholodenko2006cell,schoeberl2002computational}. Moreover, bistability and excitable or wave-like propagation in kinase cascades have been proposed as mechanisms for long-range information transfer in space, suggesting that seemingly local modelling choices at the node level can affect qualitative, tissue-scale predictions \cite{Markevich2006}.

Here we ask when a three-form node can (or should) be represented in a network-level model by a single activity variable and a single effective two-form edge law, with recalibrated parameters controlling the response timescale, saturation, and activation--deactivation asymmetry (an effective ``bias''); denoted by $\alpha'$, $\beta'$, and $\phi'$, respectively. We focus on three-form nodes, with one intermediate form between the inactive and active forms. This is the best characterised multi-form node in signalling: the MAPKs ERK, JNK and p38 are activated by phosphorylation of both the threonine and the tyrosine of a Thr--X--Tyr motif in their activation loop \cite{widmann1999mitogen,pearson2001mitogen}, ERK is phosphorylated on these two sites sequentially by MEK through a distributive mechanism \cite{FerrellBhatt1997}, and the kinetic consequences of dual phosphorylation underlie classical analyses of MAPK cascades \cite{HuangFerrell1996,Markevich2004}. Three forms are also the smallest number that introduces an intermediate form, the feature missing from two-form models. Nodes with more forms ($n$-form nodes with $n>3$) are discussed in Section~\ref{sec:discussion}, where the main results are shown to extend to them. We shall call the replacement of a three-form node by a two-form node the \emph{node reduction approximation} (NRA). We focus on three questions: \emph{(i) node reduction}-what is the best two-form approximation of a three-form node, how do its effective parameters depend on the two-step kinetics, and how large is the error; \emph{(ii) canonicalisation}-in previous work \cite{jayathilaka2024two} we introduced an orientation procedure in which a pathway (a linear chain of connected nodes) is rewritten in a canonical, or oriented, form in which every edge is an activation; the oriented pathway constitutes a reasonable approximation of the original only under certain conditions on the edges, and under other conditions it is a poor (and sometimes very poor) substitute. We ask how these conditions, and the size of the error, change when each node is a three-form node, and whether they are recovered when each three-form node is replaced by its reduced two-form node; and \emph{(iii) wave propagation}-in previous work \cite{jayathilaka2024wave} we study the existence and propagation rate of activation/deactivation waves in a pathway in response to upstream input stimulus and will study these waves under the three-form model and their reduced two-form reduction.

% Our main findings can be summarised as follows. First, the three-form node has a unique resting state, independent of the relative timescales of the two activation steps. Second, when the first step is fast, a quasi-steady-state closure yields a reduced single-equation description in which activation draws only from the intermediate pool. In the mass-action limit this reduction becomes exact, but with an \emph{input-dependent} effective bias $\phi_\eff(y)<\phi$; consequently, no two-form node with fixed parameters matches the three-form node uniformly over inputs, and an two-form node with the nominal parameters systematically over-activates. Third, at the pathway level the intermediate form acts like an intrinsic negative bias: three-form pathways are never exactly orientable, and the smallest orientation error occurs near $\phi=\sqrt5-2$ rather than at $\phi=0$. Finally, in uniform pathways the response to weak upstream signals is quadratic, which prevents the spontaneous activation seen in two-form pathways at positive bias, widens the bistable window to $-1/B_2<\phi<1$, and introduces an additional per-node delay proportional to $1/\alpha_1$.

Section~\ref{sec:background} summarises the network-level framework and the main conclusions of \cite{jayathilaka2024two,jayathilaka2024wave}. Section~\ref{sec:methods} introduces the three-form node models we study, the quasi-steady-state closure used to obtain a reduced description, and the numerical experiments used to assess accuracy. Section~\ref{sec:results} then quantifies (i) how well an effective two-form node can reproduce three-form behaviour, (ii) how intermediate forms affect pathway orientation predictions, and (iii) how two-step activation changes bistability and travelling-front propagation. Finally, Section~\ref{sec:discussion} interprets these findings in a signalling context and highlights key modelling caveats, including the dependence of some quantitative predictions on the relaxation-model bias convention, the focus on distributive mechanisms without sequestration or feedback, and the restriction of the wave analysis to uniform pathways.

Appendix~\ref{app:root} proves that the quasi-steady-state closure is well defined, Appendix~\ref{app:tikhonov} justifies it for a fast first step, and Appendix~\ref{app:suppfigs} gives the pathway-by-pathway orientation errors that are summarised in Section~\ref{sec:res_canon}.

%==================================================================
\section{Background}\label{sec:background}
%==================================================================

%Multisite phosphorylation in signalling
Mathematical modelling has shown that multi-step activation-a seemingly local biochemical detail-can reshape behavior at the level of whole pathways. In the model of Huang and Ferrell \cite{HuangFerrell1996}, dual phosphorylation combined with enzyme saturation (zero-order ultrasensitivity \cite{GoldbeterKoshland1981}) produces a sigmoidal input--output curve at each tier, and repeated tiers compound the steepness. More broadly, multisite modification can create thresholds \cite{gunawardena2005multisite}, bistability \cite{Markevich2004,ortega2006bistability} and, with sufficiently many sites, multiple stable states \cite{thomson2009unlimited}; when embedded in feedback architectures, it can also generate sustained oscillations \cite{kholodenko2000negative}. Because MAPKs sit at the intersection of many inputs and outputs, their responses in particular are further shaped by scaffolds, inhibitory regulators and feedback \cite{kolch2005coordinating,kholodenko2006cell}. Reviews \cite{salazar2009multisite,ferrell2014ultrasensitivity} survey these mechanisms. At the detailed end, mechanistic kinetic models can reproduce experimental dynamics \cite{schoeberl2002computational}; at the reduced end, kinase--phosphatase motifs isolate what sets signal amplitude, duration and timing \cite{heinrich2002mathematical}.

%Network-level models
Alongside mechanistic descriptions, signalling has long been modelled at a coarser, node-based level. Boolean networks restrict each node to an on/off state \cite{kauffman1969metabolic,thomas1973boolean,glass1975classification}, while continuous formulations replace hard switches with smooth response functions but retain one variable per node \cite{wittmann2009transforming,kraeutler2010modeling}. These models make network structure explicit and are well suited to questions about motifs and topology \cite{milo2002network,ma2009defining}, and about constraints imposed by the sign pattern of interactions \cite{angeli2004detection}.

In this setting, a signalling pathway is a sequential chain of nodes connected by directed edges. Each node represents one signalling component, typically a protein such as a kinase, whose activity can change between an inactive and an active form. Each edge represents the regulatory influence of one component on the next and is either an activation, in which an active upstream component promotes activation of the downstream one, or an inhibition, in which it promotes deactivation. A signal enters the pathway at its first node from an external stimulus, such as a receptor responding to a ligand, and is passed from node to node along the edges until it reaches the last node, the output, whose state is the response of the pathway. A three-tier MAPK cascade, in which a MAP3K activates a MAP2K that activates a MAPK, is a pathway of this kind with three nodes and two activating edges. Pathways are linear (in the biological sense, not the mathematical one) when each node has exactly one incoming edge from the node before it; networks are formed when pathways are joined through branching, cross-talk and feedback. Here, as in \cite{jayathilaka2024two,jayathilaka2024wave}, we consider linear pathways, so the behaviour of a pathway is determined by the type and parameters of each edge and by how each node responds to its single upstream input.

In \cite{jayathilaka2024two}, each node $i=1,\dots,N$ in such a pathway carries a single scalar state, and each edge contributes an activation and a deactivation rate to the node it points to. The states are non-dimensionalised and shifted to lie in $[-1,1]$, with $+1$ and $-1$ representing saturation of the component in its active and inactive forms and $0$ the half-active (balanced) state. Papers \cite{jayathilaka2024two,jayathilaka2024wave} denote these states by $x_i$; however, since $x$ will denote the unphosphorylated form in this paper (Section~\ref{sec:tier}), we write the state of node $i$ as $\chi_i\in[-1,1]$. For a linear pathway, node $i$ has a single incoming edge, from node $i-1$, and its state obeys (Eqs.~(1)--(10) of \cite{jayathilaka2024two}; Eq.~(1) of \cite{jayathilaka2024wave})

\begin{equation}\label{eq:pathwayI}
\begin{aligned}
\frac{\dd\chi_i}{\dd t}&=\frac{1+\phi_i}{4}\,\big(1+\sigma_i\chi_{i-1}\big)\,F(\chi_i;\alpha_i,\beta_i)-\frac{1-\phi_i}{4}\,\big(1-\sigma_i\chi_{i-1}\big)\,F(-\chi_i;\alpha_i,\beta_i), \quad \text{where}\\[4pt]
F(\chi;\alpha,\beta)&:=\frac{\alpha\beta\,(1-\chi)}{2\beta-(1+\chi)},
\end{aligned}
\end{equation}

for $i=1,\dots,N$, where $\sigma_i=+1$ if the edge into node $i$ is an activation and $\sigma_i=-1$ if it is an inhibition, and node~1 is driven by an external stimulus $\chi_0\in[-1,1]$, a constant input parameter. The first term activates node $i$; it consumes the inactive part of the node, through the factor $1-\chi_i$ in $F$, and is driven by the active part of the upstream node, through $1+\sigma_i\chi_{i-1}$. The second term deactivates node $i$ in the same way, with the roles of active and inactive forms exchanged. The function $F$ is a Michaelis--Menten rate written in the $[-1,1]$ coordinates. Each edge carries three effective parameters: a timescale $\alpha_i>0$; a saturation $\beta_i>1$, where $\beta_i-1$ plays the role of a Michaelis constant, so that $\beta_i\to1$ gives a saturated (zero-order) enzyme and $\beta_i\to\infty$ gives mass-action kinetics; and a bias $\phi_i\in[-1,1]$, which weights activation against deactivation. With $\phi_i=1$ the edge only activates; with $\phi_i=-1$ it only deactivates; and $\phi_i=0$ balances the two. Throughout we use $B:=2\beta-1$. Section~\ref{sec:paperIfractions} isolates a single node of \eqref{eq:pathwayI}, writing $\chi=\chi_i$ for its state and $y=\sigma_i\chi_{i-1}$ for its upstream drive, and dropping the index. This single-node edge law described in Equation (\ref{eq:pathwayI}) requires two-form states (on--off) for each node which can be described with just a single degree of freedom $\chi_i\in[-1,1]$. This simplified description of proteins which may intrinsically carry more complex forms (such as the three-form node) is the target of the reduction in this paper.

In the framework whereby activation edges are modelled using (\ref{eq:pathwayI}), inhibition edges can be modelled as the opposite of activation by \emph{flipping} a node, that is, replacing its state $\chi_i$ by $\chi_i^*:=\tilde\chi_i$, which exchanges its active and inactive forms; every edge leaving or entering the flipped node then changes type. In particular, this is possible since the model (\ref{eq:pathwayI}) assumes, via the parameter $\phi$, that both forms of the upstream node can possibly have an impact on the downstream node (for example, the upstream inactive form can promote the downstream inactive form and the upstream active form can promote the downstream active form -- both are examples of node-to-node activation). In flipping (or reorienting) node $i$ by negating its state variable $\chi_i$ (which amounts to just a relabelling of what is \textit{active} and \textit{inactive} forms of that node) and negating $\sigma_i$ to ensure the correct upstream effect is considered, the inhibition is effectively transformed into an activation. The downstream edge $\sigma_{i+1}$ should also be negated to preserve the effect on the downstream nodes for flipping $\chi_i$. A linear pathway for a model of the type (\ref{eq:pathwayI}) is \emph{canonicalised}, or oriented, by applying such flips starting from the node upstream of the output node and continuing upstream (if its upstream edge is an inhibition) until every internal edge is an activation (Algorithm~1 of \cite{jayathilaka2024two}); the output node is never flipped to preserve the orientation of the output signal, and the stimulus changes type if node~1 is flipped. Theorem~2 of \cite{jayathilaka2024two} shows that the oriented pathway has exactly the same output as the original one when every edge is unbiased and symmetric, which for \eqref{eq:pathwayI} is the case $\phi_i=0$. For $\phi\neq0$, the outputs of a pathway and its oriented form differ. Measuring this difference over all linear pathways of five nodes, averaged over many choices of $(\alpha_i,\beta_i)$, \cite{jayathilaka2024two} found that orientation remains accurate near $\phi=0$, and remains accurate for negative bias when the stimulus changes type under the orientation process and for positive bias otherwise. Models with bias in the other direction cannot be transformed into a canonical form without potentially very significant errors in the pathway behaviour. Beyond a critical bias in both directions, the discrepancy between a pathway and its canonical form (the \textit{error}) grows rapidly, in the worst cases to $\pm2$, meaning that the two pathways settle at maximal opposite extremes, and this critical bias lies closer to zero the more nodes which require flipping in the orientation process \textit{and} when these flips are further downstream.

The companion study \cite{jayathilaka2024wave} considered information transfer from input to output along oriented pathways; first the study considers uniform pathways where parameters $(\alpha,\beta,\phi)$ are constant for each edge. A uniform state $\chi_i=\chi_{i-1}=\chi$ of \eqref{eq:pathwayI} obeys

\begin{equation}\label{eq:uniformII}
\frac{\dd\chi}{\dd t}=\frac{\alpha\beta\,(1-\chi^2)(\chi+\phi B)}{2\,(B^2-\chi^2)},
\end{equation}

whose equilibria are the fully active state $\chi=1$, the fully inactive state $\chi=-1$, and $\chi = \xi:=-\phi B$ (with some conditions below). The pathway is bistable, with $\chi=\pm1$ stable and $\xi$ an unstable threshold between them, exactly when

\begin{equation}\label{eq:bistabII}
-\frac1B<\phi<\frac1B
\end{equation}

(Region~2 in \cite{jayathilaka2024wave}). For $\phi<-1/B$ (Region~1) only the inactive state is stable, and for $\phi>1/B$ (Region~3) only the active state is stable, so a pathway at rest activates spontaneously. Within the bistable window, a stimulus at node~1 launches an activation front that travels down the pathway at constant speed $c$, measured in nodes per unit time. Because \eqref{eq:pathwayI} is linear in the upstream state, it can be written exactly as $\dd\chi_i/\dd t=f(\chi_i,\chi_i)+f_1(\chi_i,\chi_i)\,(\chi_{i-1}-\chi_i)$, where $f(\chi_i,\chi_{i-1})$ denotes the right-hand side of \eqref{eq:pathwayI} and $\partial f/\partial\chi_{i-1}$. Treating $i$ as continuous then gives a reaction--advection--diffusion equation whose reaction term is \eqref{eq:uniformII}, and from it the closed-form estimate

\begin{equation}\label{eq:speedII}
c\approx\frac{\alpha}{4}\big(1+\phi\sqrt B\big)
\end{equation}

(Eqs.~(15)--(19) of \cite{jayathilaka2024wave}). The closed form \eqref{eq:speedII} is itself approximate: it agrees with the computed speeds to within a few per cent for strongly saturated edges but becomes less accurate as $B$ decreases. Because the fronts are narrow, spanning only a few nodes, \cite{jayathilaka2024wave} further proposed approximating the passage of a signal through a pathway whose edges differ by assigning each edge $i$ the speed $c(\alpha_i,B_i,\phi_i)$ of a uniform pathway with its parameters, so that the edge contributes a delay of approximately $1/c(\alpha_i,B_i,\phi_i)$. The transit time is then approximated by

\begin{equation}\label{eq:transitII}
T\approx\sum_{i}\frac{1}{c(\alpha_i,B_i,\phi_i)}
\end{equation}

(Eq.~(20) of \cite{jayathilaka2024wave}). This is an approximation rather than an exact result. Numerical tests in \cite{jayathilaka2024wave} showed it to be accurate when the edge parameters, and hence the edge delays, vary slowly along the pathway, and to fail when neighbouring edges differ sharply or when the bias approaches the stalling thresholds $\pm1/B$. Where it holds, a run of edges can be approximated by a single delay differential equation whose delay is given by \eqref{eq:transitII}. These results; the bistable window \eqref{eq:bistabII} and constant-speed fronts in uniform pathways, are the properties whose fate under multi-step activation we examine in Section~\ref{sec:res_waves}.

%Model reduction
Reducing detailed kinetic models to fewer variables is standard practice. Classical tools include the quasi-steady-state approximation \cite{briggs1925note,segel1989quasi} and its justification via singular perturbation theory \cite{Tikhonov1952,Fenichel1979}, lumping of species into pools \cite{wei1969lumping,okino1998simplification}, and reduction methods tailored to biochemical reaction networks \cite{gunawardena2012linear,rao2014model,radulescu2012reduction,snowden2017methods}. Intermediate stages can also act as effective delays; for example, a chain of linear stages yields an Erlang-distributed delay (the linear chain trick) \cite{hurtado2019generalizations}. Reductions are usually assessed by how well the reduced system reproduces trajectories of the full model. Less often asked is whether reduction preserves the qualitative properties that network-level analyses rely on-for example, the symmetry that permits canonicalisation or the conditions that determine whether an activation front propagates. That is the question we address here in the context of nodes which may take more than two forms.

%==================================================================
\section{Models and methods}\label{sec:methods}
%==================================================================

We model each node as a conserved pool of protein partitioned among a small number of biochemical ``forms'' (e.g., phosphorylation states). All form variables are therefore, fractions of the node's total protein and sum to $1$. Each node is driven by a single upstream node with state $y\in[-1,1]$ in the sense of \cite{jayathilaka2024two} described above (note that $y$ here is used instead of $\sigma_i\chi_{i-1}$ to emphasize the fact that we are interested in an arbitrary edge to define the model and are uninterested in the node number $i$); values near $+1$ correspond to strong activation drive and values near $-1$ to strong deactivation drive.

\subsection{General procedure}\label{sec:procedure}

All node models in this chapter share the same structure, so we first describe the procedure in general terms and then carry it out for the catalytic models (Section~\ref{sec:catalytic}) and the relaxation models (Section~\ref{sec:relaxation}). A three-form node consists of the forms $x$, $\bar{x}$ and $\bar{\bar{x}}$, linked in a chain $x\rightleftharpoons\bar{x}\rightleftharpoons\bar{\bar{x}}$ by two modification steps with net fluxes $F_1$ (from $x$ to $\bar{x}$) and $F_2$ (from $\bar{x}$ to $\bar{\bar{x}}$), so that
\[
\frac{\dd x}{\dd t}=-F_1,\qquad \frac{\dd\bar{x}}{\dd t}=F_1-F_2,\qquad \frac{\dd\bar{\bar{x}}}{\dd t}=F_2 ,
\]
with $x+\bar{x}+\bar{\bar{x}}=1$. A two-form node has the single flux $F_2$, which acts between the inactive fraction $X=1-\bar{\bar{x}}$ and $\bar{\bar{x}}$. The two models of each type differ only in the form of $F_1$ and $F_2$. Three steps are applied to each model.

\emph{Step 1: resting states.} With the input $y$ held constant, a resting state has all three derivatives equal to zero. Because the forms lie on a chain, the end forms $x$ and $\bar{\bar{x}}$ each have only one flux, so $F_1=0$ and $F_2=0$ separately: each step balances on its own. In both model types the forward and reverse fluxes of a step carry the same timescale factor, so the timescales $\alpha_1,\alpha_2$ cancel and the resting state depends only on $(\phi,\beta_1,\beta_2,y)$. Writing $s:=\bar{\bar{x}}^*$ for the resting active fraction, the balance $F_2=0$ gives $\bar{x}^*$ as an increasing function of $s$, and $F_1=0$ then gives $x^*$ as an increasing function of $\bar{x}^*$. The conservation condition $S(s):=x^*(s)+\bar{x}^*(s)+s=1$ is a single scalar equation with exactly one root, $s=A(y)$, which we find by bisection. For a two-form node, $F_2=0$ with $X^*=1-\bar{\bar{x}}^*$ reduces to a quadratic with exactly one admissible root.

\emph{Step 2: quasi-steady-state closure.} The equation $\dd\bar{\bar{x}}/\dd t=F_2$ of a three-form node is not closed, because $F_2$ depends on $\bar{x}$ as well as on $\bar{\bar{x}}$. When step~1 is fast ($\alpha_1\gg\alpha_2$) we assume that it is always balanced, $F_1=0$, with $x+\bar{x}=X$. This determines the intermediate form as a function of the inactive fraction, $\bar{x}=\Phi(X)$, and substituting it into $F_2$ gives a single equation for $\bar{\bar{x}}$, the \emph{closed node}. Because the closure imposes $F_1=0$, the closed node has the same resting states as the full node (Step~1).

\emph{Step 3: reduced two-form node.} The closed node is approximated by a two-form node of the same type with constant parameters $(\alpha',\beta',\phi')$, chosen as described in Section~\ref{sec:fits}. Steps~1 and~2 depend on the model type and are carried out separately below; Step~3 is the same for both types.

\subsection{The two-form model}\label{sec:paperIfractions}

Isolating a single node of the pathway model \eqref{eq:pathwayI}, we write $\chi=\chi_i$ for its state and $y=\sigma_i\chi_{i-1}$ for its upstream drive, and drop the index. Writing out $F$, obeys;

\begin{equation}\label{eq:paperI}
\frac{\dd\chi}{\dd t}=\frac{1+\phi}{4}\,(1+y)\,\frac{\alpha\beta(1-\chi)}{2\beta-(1+\chi)}
-\frac{1-\phi}{4}\,(1-y)\,\frac{\alpha\beta(1+\chi)}{2\beta-(1-\chi)}
\end{equation}
% (Eqs.~(6), (7) and (10) of \cite{jayathilaka2024two}; Eq.~(1) of \cite{jayathilaka2024wave}).

% The two terms represent competing catalytic fluxes. When the upstream node is high ($y\approx 1$) the first term dominates and pushes $\chi$ upward; when the upstream node is low ($y\approx -1$) the second term dominates and pushes $\chi$ downward. The bias parameter $\phi\in[-1,1]$ tilts the balance between these two drives.

For mechanistic interpretation it is convenient to work with fractions of the overall node pool in each of the node forms (active versus inactive). We define the active fraction
$\bar{\bar{x}}:=(1+\chi)/2\in[0,1]$
(and hence the inactive fraction $X:=1-\bar{\bar{x}}$). Substituting $1\pm\chi$ and the corresponding denominators into \eqref{eq:paperI} and dividing by $2$ yields, exactly,
\begin{equation}\label{eq:onoff}
\frac{\dd\bar{\bar{x}}}{\dd t}=\frac{(1+\phi)(1+y)}{8}\,\alpha\beta\,\frac{X}{X+\beta-1}
-\frac{(1-\phi)(1-y)}{8}\,\alpha\beta\,\frac{\bar{\bar{x}}}{\bar{\bar{x}}+\beta-1}. 
\end{equation}
In this form, activation consumes substrate from the inactive pool $X$, while deactivation consumes substrate from the active pool $\bar{\bar{x}}$. Both fluxes have the same Michaelis constant $\beta-1$ (expressed as a fraction of total protein). Intuitively, every inactive molecule is ``one step away'' from becoming active.

To streamline notation and to align the two-form and multi-form models, we introduce the upstream drive factors
\begin{equation}\label{eq:PM}
P:=(1+\phi)(1+y),\qquad M:=(1-\phi)(1-y)
\end{equation}
so that
\begin{equation}\label{eq:PMid}
P-M=2(\phi+y),\qquad P+M=2(1+\phi y).
\end{equation}
For a generic catalytic step with saturation parameter $\beta_k$, we write
\begin{equation}\label{eq:mk}
K_k:=\beta_k-1,\qquad m_k(z):=\frac{z}{z+K_k},
\end{equation}
which is an increasing saturating function on $[0,\infty)$ with $m_k(0)=0$ and $m_k(z)<1$. For the two-form node we abbreviate $K=\beta-1$ and $m(z)=z/(z+K)$. With this notation, \eqref{eq:onoff} becomes

\begin{equation}\label{eq:onoffcompact}
\frac{\dd\bar{\bar{x}}}{\dd t}=\frac{\alpha\beta}{8}\Big[P\,m(X)-M\,m(\bar{\bar{x}})\Big],
\end{equation}
where $X=X(\bar{\bar{x}})=1-\bar{\bar{x}}$ is the inactive fraction, so that \eqref{eq:onoffcompact} is a closed equation for the active fraction $\bar{\bar{x}}$ alone. We refer to \eqref{eq:onoffcompact} as the \emph{catalytic two-form node} (C2).

\subsection{The three-form tier}\label{sec:tier}

To represent two-step activation mechanistically, we use a three-form module with fractions $x$, $\bar{x}$ and $\bar{\bar{x}}$ (unphosphorylated, singly phosphorylated, and doubly phosphorylated), satisfying $x+\bar{x}+\bar{\bar{x}}=1$. Conversion occurs in two stages, $x\rightleftharpoons\bar{x}$ and $\bar{x}\rightleftharpoons\bar{\bar{x}}$; we call this module a \emph{three-form tier}. From here on we consider a single node and drop the node index $i$ of \eqref{eq:pathwayI}; the subscripts $k=1,2$ on $\alpha_k$, $\beta_k$, $K_k$, $m_k$ and $F_k$ instead label the modification step within the node. Each stage follows the same catalytic edge law \eqref{eq:onoff}, but with its own parameters: $(\alpha_1,\beta_1)$ for the first step and $(\alpha_2,\beta_2)$ for the second. Importantly, each reaction acts only on its own substrate fraction.

\begin{figure}[t]
\centering
% \textbf{(a) two-form node C2, Eq.~\eqref{eq:onoffcompact}}\\[3pt]
% \onoffdiagram{$\dfrac{\alpha\beta}{8}\,P\,m(X)$}{$\dfrac{\alpha\beta}{8}\,M\,m(\bar{\bar{x}})$}{}{inactive: all one step away}\\[8pt]
% \textbf{(b) Three-form tier C3, Eqs.~\eqref{eq:flux1}--\eqref{eq:tier}}\\[3pt]
% \tierdiagram{$\dfrac{\alpha_1\beta_1}{8}\,P\,m_1(x)$}{$\dfrac{\alpha_1\beta_1}{8}\,M\,m_1(\bar{x})$}{$\dfrac{\alpha_2\beta_2}{8}\,P\,m_2(\bar{x})$}{$\dfrac{\alpha_2\beta_2}{8}\,M\,m_2(\bar{\bar{x}})$}{}{}{}
\includegraphics[width=0.4\textheight]{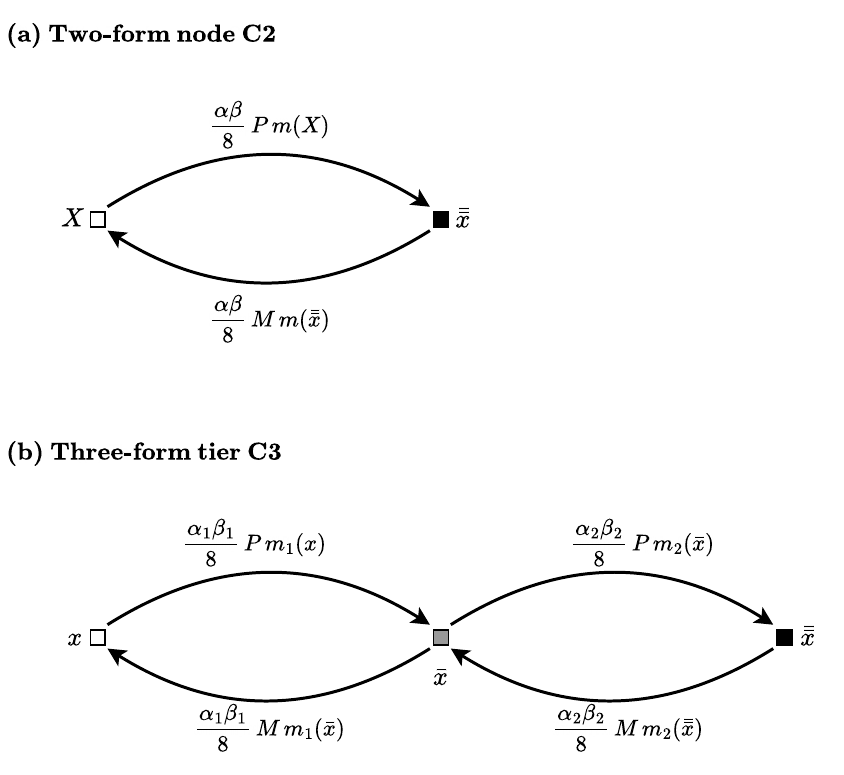}
\caption{The catalytic node models, each arrow labelled with its flux. (a) The two-form node C2, Eq.~\eqref{eq:onoffcompact}: the inactive fraction $X$ (hollow square) and the active form $\bar{\bar{x}}$ (filled square). (b) The three-form tier C3, Eqs.~\eqref{eq:flux1}--\eqref{eq:tier}: the unphosphorylated form $x$ (hollow), the intermediate form $\bar{x}$ (grey) and the active form $\bar{\bar{x}}$ (filled). Upper arrows are activating, with drive $P=(1+\phi)(1+y)$; lower arrows are deactivating, with drive $M=(1-\phi)(1-y)$. With $\alpha=\alpha_2$ and $\beta=\beta_2$ the deactivation fluxes of $\bar{\bar{x}}$ are identical; the activation fluxes differ only in their substrate: all of $X$ in (a) and only $\bar{x}$ in (b).}
\label{fig:models}
\end{figure}

Both stages are driven by the same upstream state $y$ and bias $\phi$, corresponding to a distributive mechanism in which a single upstream kinase catalyses both additions \cite{FerrellBhatt1997,HuangFerrell1996}. This choice also keeps all fluxes within the $\phi$-family defined in \cite{jayathilaka2024two}. The directed fluxes are
\begin{align}
x\to\bar{x}:&\quad \frac{\alpha_1\beta_1}{8}\,P\,m_1(x), &
\bar{x}\to x:&\quad \frac{\alpha_1\beta_1}{8}\,M\,m_1(\bar{x}), \label{eq:flux1}\\
\bar{x}\to\bar{\bar{x}}:&\quad \frac{\alpha_2\beta_2}{8}\,P\,m_2(\bar{x}), &
\bar{\bar{x}}\to\bar{x}:&\quad \frac{\alpha_2\beta_2}{8}\,M\,m_2(\bar{\bar{x}}). \label{eq:flux2}
\end{align}
Defining the corresponding net fluxes
\begin{equation}\label{eq:netflux}
F_1:=\frac{\alpha_1\beta_1}{8}\Big[P\,m_1(x)-M\,m_1(\bar{x})\Big],\qquad
F_2:=\frac{\alpha_2\beta_2}{8}\Big[P\,m_2(\bar{x})-M\,m_2(\bar{\bar{x}})\Big],
\end{equation}
mass balance yields the \emph{catalytic three-form tier} (C3):
\begin{equation}\label{eq:tier}
\frac{\dd x}{\dd t}=-F_1,\qquad \frac{\dd\bar{x}}{\dd t}=F_1-F_2,\qquad \frac{\dd\bar{\bar{x}}}{\dd t}=F_2.
\end{equation}
Because total protein is conserved, the tier has two degrees of freedom. We therefore use $(\bar{x},\bar{\bar{x}})$ as coordinates, with $x=1-\bar{x}-\bar{\bar{x}}$, and we define the total inactive pool (all forms that are not doubly modified) as
\begin{equation}\label{eq:pool}
X:=x+\bar{x}=1-\bar{\bar{x}}.
\end{equation}
Figure~\ref{fig:models} contrasts C2 and C3. When we set $\alpha=\alpha_2$ and $\beta=\beta_2$, the deactivation flux out of $\bar{\bar{x}}$ is identical in both models; the difference lies in activation. In C2, activation draws substrate from the entire inactive pool $X$, whereas in C3 only the intermediate form $\bar{x}$ can be converted to $\bar{\bar{x}}$.

\subsection{Relaxation models}\label{sec:relaxation}

In the catalytic models (C2/C3), the upstream signal modulates not only activation but also deactivation through the factor $M$ in \eqref{eq:onoff}. In many phosphorylation cycles, however, removal of phosphate is mediated by a phosphatase that does not ``read'' the upstream signal. To capture this common situation, we also study \emph{relaxation} models, in which every reverse reaction is (i) first order in its substrate and (ii) independent of $y$.

We construct these models from \eqref{eq:onoff} by a simple limiting procedure. First, we give the reverse reaction its own saturation parameter $\beta^-$ and take $\beta^-\to\infty$ with $\alpha$ fixed; because $\beta^-/(\bar{\bar{x}}+\beta^--1)\to 1$ uniformly for $\bar{\bar{x}}\in[0,1]$, the reverse Michaelis--Menten term reduces to a linear decay and the reverse flux tends to $\tfrac{M}{8}\alpha\bar{\bar{x}}$. Second, we remove the dependence on the upstream input by freezing $M$ at the neutral signal $y=0$, where $M=1-\phi$. This defines the relaxation rates
\begin{equation}\label{eq:gamma}
\gamma:=\frac{(1-\phi)\,\alpha}{8},\qquad \gamma_k:=\frac{(1-\phi)\,\alpha_k}{8}\quad(k=1,2).
\end{equation}
This convention preserves the interpretation of $\phi$ in both directions: for example, $\phi=1$ removes deactivation entirely, as in \cite{jayathilaka2024two}. Other parameterisations are possible (Definition~1 of \cite{jayathilaka2024two} does not apply once the reverse rate is independent of $y$); in settings where only the ratios $\alpha_k/\gamma_k$ matter, our results extend to free choices of $\gamma_k$.

\begin{figure}[t]
\centering
\includegraphics[width=0.4\textheight]{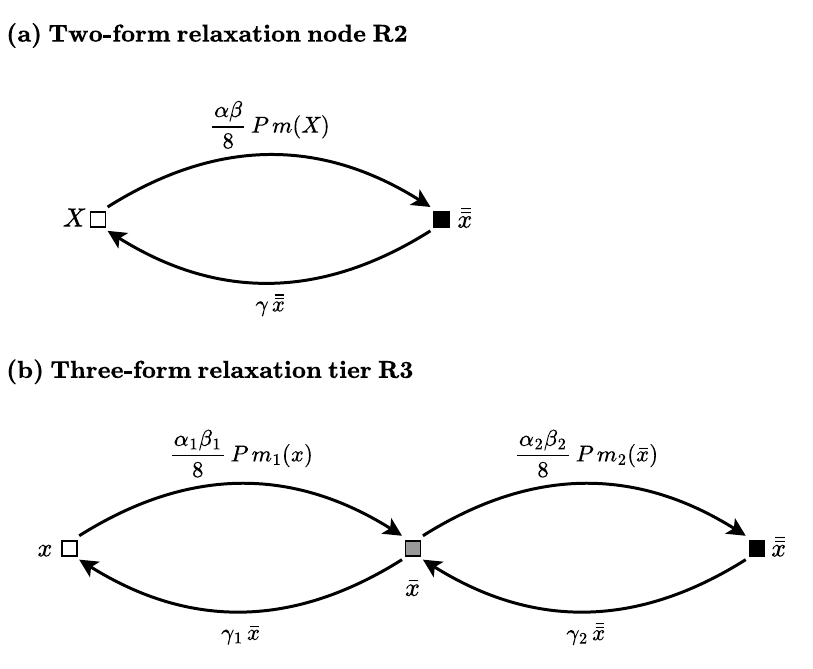}
\caption{The relaxation models, drawn as in Figure~\ref{fig:models}. (a) The two-form relaxation node R2, Eq.~\eqref{eq:R2}. (b) The three-form relaxation tier R3, Eq.~\eqref{eq:R3}. The activating (upper) arrows are unchanged. The deactivating (lower) arrows are first order in their substrate, without saturation, with rates $\gamma=(1-\phi)\alpha/8$ and $\gamma_k=(1-\phi)\alpha_k/8$ \eqref{eq:gamma}, and no longer depend on the input $y$, as for a phosphatase that does not see the upstream signal.}
\label{fig:relax}
\end{figure}

With these rates, the \emph{two-form relaxation node} (R2) and \emph{three-form relaxation tier} (R3) are
\begin{align}
\text{R2:}\quad &\frac{\dd\bar{\bar{x}}}{\dd t}=\frac{\alpha\beta}{8}\,P\,m(X)-\gamma\,\bar{\bar{x}}, \label{eq:R2}\\
\text{R3:}\quad &\eqref{eq:tier}\text{ with } F_1=\frac{\alpha_1\beta_1}{8}\,P\,m_1(x)-\gamma_1\,\bar{x},\quad
F_2=\frac{\alpha_2\beta_2}{8}\,P\,m_2(\bar{x})-\gamma_2\,\bar{\bar{x}}. \label{eq:R3}
\end{align}
Relative to Figure~\ref{fig:models}, only the deactivating (lower) arrows change (Figure~\ref{fig:relax}). Using $\gamma_k=\tfrac{\alpha_k\beta_k}{8}(1-\phi)/\beta_k$, the R3 net fluxes can be written as
\begin{equation}\label{eq:netfluxR}
F_1=\frac{\alpha_1\beta_1}{8}\Big[P\,m_1(x)-(1-\phi)\,\frac{\bar{x}}{\beta_1}\Big],\qquad
F_2=\frac{\alpha_2\beta_2}{8}\Big[P\,m_2(\bar{x})-(1-\phi)\,\frac{\bar{\bar{x}}}{\beta_2}\Big],
\end{equation}
which shows that $y$ and $\phi$ enter only through the dimensionless drive ratio
\begin{equation}\label{eq:rR}
r_R:=\frac{P}{1-\phi}=\frac{(1+\phi)(1+y)}{1-\phi}\;\ge0 ,
\end{equation}
so $r_R$ increases linearly from $0$ at $y=-1$ to $2(1+\phi)/(1-\phi)$ at $y=1$.

% \begin{figure}[t]
% \centering
% \textbf{(a) two-form relaxation node R2, Eq.~\eqref{eq:R2}}\\[3pt]
% \onoffdiagram{$\dfrac{\alpha\beta}{8}\,P\,m(X)$}{$\gamma\,\bar{\bar{x}}$}{reverse arrow: first order, no saturation, no $y$}{inactive: all one step away}\\[8pt]
% \textbf{(b) Three-form relaxation tier R3, Eq.~\eqref{eq:R3}}\\[3pt]
% \tierdiagram{$\dfrac{\alpha_1\beta_1}{8}\,P\,m_1(x)$}{$\gamma_1\,\bar{x}$}{$\dfrac{\alpha_2\beta_2}{8}\,P\,m_2(\bar{x})$}{$\gamma_2\,\bar{\bar{x}}$}{reverse arrows: phosphatase, independent of $y$}{}{}
% \caption{The relaxation models, drawn as in Figure~\ref{fig:models}. The activating arrows are unchanged. The deactivating arrows are first order in their substrate, with rates $\gamma=(1-\phi)\alpha/8$ and $\gamma_k=(1-\phi)\alpha_k/8$ \eqref{eq:gamma}, and no longer depend on $y$.}
% \label{fig:relax}
% \end{figure}

In the canonicalisation and wave-propagation results, nodes of any of the four types are joined into linear pathways: chains of nodes $i=1,\dots,N$ in which node $i$ is driven by node $i-1$ through

\begin{equation}\label{eq:coupling}
y_{i-1}=\sigma_i\chi_{i-1}=2\bar{\bar{x}}_{i-1}-1 ,
\end{equation}

so only the active form influences the next node, as in a MAPK cascade where the doubly phosphorylated kinase phosphorylates the next tier. Node~1 receives a constant stimulus $\chi_0$. An inhibitory edge is an activating edge driven by $-y$ (Definition~3 of \cite{jayathilaka2024two}), i.e.\ $P=(1+\phi)(1-y)$ and $M=(1-\phi)(1+y)$. A pathway is \emph{uniform} if all its edges have the same parameters.

\subsection{Resting states}\label{sec:rest}

A \emph{resting state} of a node is a steady state of its equations when its upstream drive $y$ is held constant. For a three-form tier it is the configuration $(x^*,\bar{x}^*,\bar{\bar{x}}^*)$ at which
\[
\frac{\dd}{\dd t}\big(x,\bar{x},\bar{\bar{x}}\big)=0\qquad\text{for fixed }y,
\]
that is, at which the right-hand sides of \eqref{eq:tier} vanish; for a two-form node it is the pair $(X^*,\bar{\bar{x}}^*)$ at which $\dd\bar{\bar{x}}/\dd t=0$. We write $A(y):=\bar{\bar{x}}^*(y)$ for the resting active fraction of a node as a function of its constant input $y$.

At rest, all derivatives in \eqref{eq:tier} are zero, implying that $F_1 = F_2 = 0$. Each net flux must independently vanish, as the molecular species are organised in a linear chain rather than a cyclic structure: $x$ and $\bar{\bar{x}}$ represent the terminal forms, and any nonzero net flux into or out of these would alter their concentrations. For the catalytic tier C3, whose net fluxes are given by \eqref{eq:netflux}, the positive prefactors $\alpha_k\beta_k/8$ cancel, and the resting state satisfies: 

\begin{equation}\label{eq:rest}
P\,m_1(x^*)=M\,m_1(\bar{x}^*),\qquad P\,m_2(\bar{x}^*)=M\,m_2(\bar{\bar{x}}^*),\qquad x^*+\bar{x}^*+\bar{\bar{x}}^*=1 .
\end{equation}
These equilibrium conditions depend on the parameters $(\phi, \beta_1, \beta_2, y)$, but are independent of the timescale parameters $(\alpha_1, \alpha_2)$. As a result, the resting state of a tier depends only on these parameters and not on the kinetic rates of the individual steps.

For constant $y$ with $P,M>0$, this system admits a unique resting state. To show this, we treat the active fraction as a free variable $s$ and solve the two balances in \eqref{eq:rest} for the other two forms as functions of $s$. Solving an equation of the form $P\,m_k(u)=M\,m_k(v)$ for $u$ gives $u=K_k\,w/(1-w)$, where $w:=(M/P)\,m_k(v)$ increases with $v$. The second balance therefore gives $\bar{x}^*(s)$ as an increasing function of $s$, and the first balance gives $x^*(s)$ as an increasing function of $\bar{x}^*(s)$, hence of $s$. Both vanish at $s=0$: since $m_k(0)=0$, setting $s=0$ gives $w=0$ and so $\bar{x}^*(0)=0$, and then in the same way $x^*(0)=0$. The total
\[
S(s):=x^*(s)+\bar{x}^*(s)+s
\]
is therefore continuous and strictly increasing, with $S(0)=0$ and $S(s)\ge s$. Either $S(1)\ge1$, or $S$ grows without bound as $w\to1$ at some $s<1$; in both cases the conservation condition $S(s)=1$ has exactly one root $s=\bar{\bar{x}}^*$ in $(0,1]$, and the corresponding $\bar{x}^*(s)$ and $x^*(s)$ complete the resting state.

% For constant $y$ with $P, M > 0$, this system admits a unique resting state. To demonstrate uniqueness, define $s := \bar{\bar{x}}^*$. Solving an equation of the form $P m(u) = M m(v)$ for $u$ yields $u = K w/(1-w)$, where $w := (M/P)m(v)$ and $w$ is a monotonically increasing function of $v$. Consequently, the second balance in \eqref{eq:rest} provides $\bar{x}^*$ as an increasing function of $s$, and the first balance returns $x^*$ as an increasing function of $\bar{x}^*$. Defining the total $S(s) := x^* + \bar{x}^* + s$, we observe that $S$ is continuous and strictly increasing, with $S(0) = 0$ and $S(s) \geq s$. Either $S(1) \geq 1$, or $S$ diverges as $w \to 1$ for some $s < 1$; in both scenarios, the conservation equation $S(s) = 1$ has precisely one solution in $(0, 1]$.

\emph{Computing catalytic resting states.} In all numerical experiments the resting state of a three-form node is computed from the uniqueness argument above. For a given value of $s$, the two balances in \eqref{eq:rest} give the less active forms explicitly:
\begin{equation}\label{eq:restC3s}
\bar{x}^*(s)=\frac{K_2\,w_2}{1-w_2},\quad w_2:=\frac MP\,m_2(s);\qquad
x^*(s)=\frac{K_1\,w_1}{1-w_1},\quad w_1:=\frac MP\,m_1\big(\bar{x}^*(s)\big).
\end{equation}
The only implicit step is the conservation condition $S(s)=x^*(s)+\bar{x}^*(s)+s=1$, a single scalar equation for $s$. Since $S$ is continuous and strictly increasing with $S(0)=0$, its root $s=\bar{\bar{x}}^*$ is bracketed in $(0,1]$ and is found by bisection.

For the catalytic two-form node C2, $F_2=0$ in \eqref{eq:onoffcompact} gives the resting condition
\begin{equation}\label{eq:restonoff}
P\,m(X^*)=M\,m(\bar{\bar{x}}^*),\qquad X^*+\bar{\bar{x}}^*=1 .
\end{equation}
Writing $a:=\bar{\bar{x}}^*$ and clearing denominators with $X^*=1-a$ gives the quadratic
\begin{equation}\label{eq:quadC2}
(M-P)\,a^2+\big[P(1-K)-M(1+K)\big]\,a+P\,K=0 .
\end{equation}
The left-hand side is $PK\ge0$ at $a=0$ and $-MK\le0$ at $a=1$, so exactly one root lies in $[0,1]$.

\emph{Relaxation models.} In the relaxation models the forward and reverse fluxes of a step no longer carry the same factor: the forward flux is scaled by $\alpha_k\beta_k/8$ and the reverse flux by $\gamma_k$. Their ratio, however, is fixed by \eqref{eq:gamma}, so the timescales still cancel from the balances, and the input and bias enter only through the drive ratio $r_R$ \eqref{eq:rR}. For R3, dividing $F_1=F_2=0$ in \eqref{eq:netfluxR} by $\alpha_k\beta_k/8$ and $1-\phi$ gives
\begin{equation}\label{eq:restR}
\beta_1\,r_R\,m_1(x^*)=\bar{x}^*,\qquad \beta_2\,r_R\,m_2(\bar{x}^*)=\bar{\bar{x}}^*,\qquad x^*+\bar{x}^*+\bar{\bar{x}}^*=1 .
\end{equation}
Solving the first two conditions in turn, with $s=\bar{\bar{x}}^*<\beta_2r_R$, gives the less active forms in closed form,
\begin{equation}\label{eq:xbsR}
\bar{x}^*(s)=\frac{K_2\,s}{\beta_2\,r_R-s},\qquad x^*(s)=\frac{K_1\,\bar{x}^*(s)}{\beta_1\,r_R-\bar{x}^*(s)} ,
\end{equation}
both increasing in $s$, so the same argument as for C3 gives a unique resting state, which is computed by bisection on $S(s)=1$ using \eqref{eq:xbsR}.

For the two-form relaxation node R2, the balance $\tfrac{\alpha\beta}{8}P\,m(1-a)=\gamma a$ \eqref{eq:R2} with $\gamma=(1-\phi)\alpha/8$ \eqref{eq:gamma} becomes
\begin{equation}\label{eq:quadR2}
a^2-\beta\,(1+r_R)\,a+\beta\,r_R=0 .
\end{equation}
The left-hand side is $\beta r_R\ge0$ at $a=0$ and $1-\beta<0$ at $a=1$, so the smaller root, which lies in $[0,1]$, is the resting state.

\subsection{The node reduction approximation}\label{sec:closure}\label{sec:reduced}

The NRA applies in the same way to the catalytic tier C3 and the relaxation tier R3, and proceeds in two stages.

A quasi-steady-state reduction first turns the three-form tier into a single equation for the active fraction, the \emph{closed node}; this closed node is then approximated by a two-form node with constant parameters.

%Quasi-steady-state reduction of the inactive forms.

The tier's $\bar{\bar{x}}$-equation, $\dd\bar{\bar{x}}/\dd t=F_2$, is not closed because it contains $\bar{x}$, which is not a function of $\bar{\bar{x}}$ alone. To reduce the tier to an two-form node we need a rule giving $\bar{x}$ in terms of $X=1-\bar{\bar{x}}$. We therefore make a quasi-steady-state assumption for step~1. If step~1 is much faster than step~2 ($\alpha_1\gg\alpha_2$), protein moves between $x$ and $\bar{x}$ many times before any of it moves on, and any departure of $x$ and $\bar{x}$ from their mutual balance is corrected on the fast timescale of step~1, while their sum $X$ changes only slowly through step~2. We therefore assume that $x$ and $\bar{x}$ are in this balance at all times, $F_1=0$, i.e.
\begin{equation}\label{eq:balance}
P\,m_1(x)=M\,m_1(\bar{x}),\qquad x+\bar{x}=X .
\end{equation}
Substituting $x=X-\bar{x}$ and clearing denominators gives a quadratic for $\bar{x}$,
\begin{equation}\label{eq:quad}
q(\bar{x}):=-(\phi+y)\,\bar{x}^2+\big[(\phi+y)X-(1+\phi y)K_1\big]\bar{x}+\tfrac12 P\,K_1X=0 ,
\end{equation}
with $q(0)=\tfrac12PK_1X\ge0$ and $q(X)=-\tfrac12MK_1X\le0$. It has exactly one root in $[0,X]$ (Appendix~\ref{app:root}), which we denote $\Phi(X)$:
% \begin{equation}\label{eq:Phi}
% \bar{x}=\Phi(X)=\frac{(1+\phi)(1+y)K_1X}{D(X)},
% \end{equation}
% \[
% D(X):=(1+\phi y)K_1-(\phi+y)X+\sqrt{\big((\phi+y)X-(1+\phi y)K_1\big)^2+2(\phi+y)(1+\phi)(1+y)K_1X},
% \]

\begin{equation}\label{eq:Phi}
\bar{x}=\Phi(X)=\frac{P\,K_1X}{(1+\phi y)K_1-(\phi+y)X+\Delta(X)},
\end{equation}
where $\Delta(X)\ge0$ is given by
\[
\Delta(X)^2=\big((\phi+y)X-(1+\phi y)K_1\big)^2+2(\phi+y)\,P\,K_1X .
\]
The right-hand side is the discriminant of \eqref{eq:quad}, which is non-negative because $q$ changes sign on $[0,X]$.

\begin{figure}[t]
\centering
\includegraphics[width=0.4\textheight]{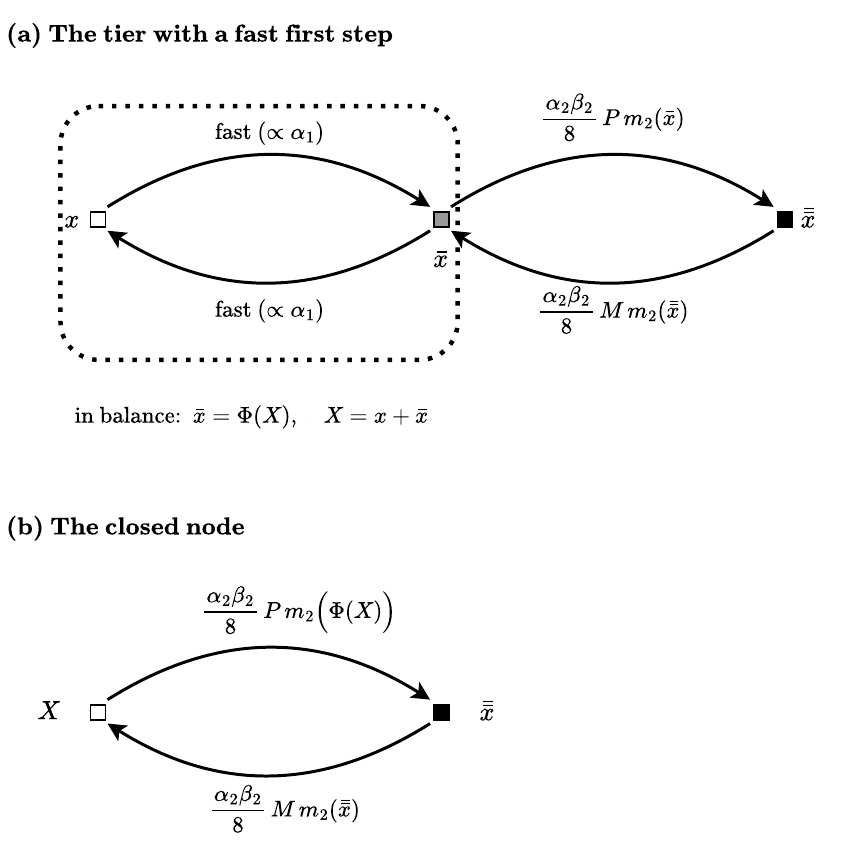}
\caption{From the tier to the closed node. (a) When step~1 is fast compared with step~2, $x$ and $\bar{x}$ (dashed box) are assumed to be in the balance \eqref{eq:balance}, which attracts nearby states, so that the intermediate form is $\bar{x}=\Phi(X)$ \eqref{eq:Phi}. (b) The closed node \eqref{eq:closed}: the activation flux acts only on the part $\Phi(X)$ of the inactive fraction $X$ instead of on all of it; this is the only difference from the two-form node \eqref{eq:onoffcompact}.}
\label{fig:collapse}
\end{figure}

We set $\Phi:=0$ when $PX=0$. The form \eqref{eq:Phi} is valid in all three cases $\phi+y>0$, $\phi+y<0$ and $\phi+y=0$; in the last case it reduces to $\Phi=X/2$. Where its dependence on the input matters we write $\Phi(X;y)$. Substituting $\bar{x}=\Phi(X)$ into the $\bar{\bar{x}}$-equation gives the \emph{closed node}
\begin{equation}\label{eq:closed}
\frac{\dd\bar{\bar{x}}}{\dd t}=\frac{\alpha_2\beta_2}{8}\Big[P\,m_2\big(\Phi(X)\big)-M\,m_2(\bar{\bar{x}})\Big],\qquad X=1-\bar{\bar{x}} .
\end{equation}
It has the form of the two-form node \eqref{eq:onoffcompact} except that $\Phi(X)$ replaces $X$ in the activation flux (Figure~\ref{fig:collapse}). Its activation term depends on $y$ both through $P$ and through $\Phi$, so unlike \eqref{eq:onoff} it is not linear in $y$. Since a resting state of \eqref{eq:closed} has $F_2=0$ with $F_1=0$ imposed by the closure, the closed node has exactly the resting states \eqref{eq:rest} of the tier: the closure changes how the node approaches rest, but not where it settles.

%Relaxation tier

For R3, setting $F_1=0$ in \eqref{eq:netfluxR} and substituting $x=X-\bar{x}$ gives a quadratic with unit leading coefficient,
\begin{equation}\label{eq:quadR}
f(\bar{x}):=\bar{x}^2-b_R\,\bar{x}+\beta_1r_R\,X=0,\qquad b_R:=X+K_1+\beta_1r_R ,
\end{equation}
with $f(0)\ge0$ and $f(X)=-K_1X\le0$, so exactly one root lies in $[0,X]$ (Appendix~\ref{app:root}):
\begin{equation}\label{eq:PhiR}
\bar{x}=\Phi_R(X)=\frac{2\,\beta_1r_R\,X}{b_R+\sqrt{b_R^2-4\beta_1r_R\,X}} ,
\end{equation}
and the closed relaxation node is
\begin{equation}\label{eq:closedR}
\frac{\dd\bar{\bar{x}}}{\dd t}=\frac{\alpha_2\beta_2}{8}\,P\,m_2\big(\Phi_R(X)\big)-\gamma_2\,\bar{\bar{x}} .
\end{equation}
In both cases the slow manifold $F_1=0$ is attracting, and the closed node approximates the tier with error $O(\alpha_2/\alpha_1)$ after an initial layer (Appendix~\ref{app:tikhonov}).

% \begin{figure}[t]
% \centering
% \textbf{(a) The tier with a fast first step}\\[3pt]
% \tierdiagram{fast (rate $\propto\alpha_1$)}{fast (rate $\propto\alpha_1$)}{$\dfrac{\alpha_2\beta_2}{8}\,P\,m_2(\bar{x})$}{$\dfrac{\alpha_2\beta_2}{8}\,M\,m_2(\bar{\bar{x}})$}{in balance \eqref{eq:balance}: $\bar{x}=\Phi(X)$ \eqref{eq:Phi}}{}{}\\[8pt]
% \textbf{(b) The closed node \eqref{eq:closed}}\\[3pt]
% \onoffdiagram{$\dfrac{\alpha_2\beta_2}{8}\,P\,m_2\big(\Phi(X)\big)$}{$\dfrac{\alpha_2\beta_2}{8}\,M\,m_2(\bar{\bar{x}})$}{only the part $\Phi(X)$ of $X$ is available to the activating arrow}{inactive, $X=1-\bar{\bar{x}}$}
% \caption{From the tier to the closed node. (a) Step~1 is fast, so $x$ and $\bar{x}$ stay in the balance \eqref{eq:balance}. (b) The activation flux then acts on $\Phi(X)$ instead of the whole inactive fraction $X$; this is the only difference from the two-form node \eqref{eq:onoffcompact}.}
% \label{fig:collapse}
% \end{figure}

%Reduced two-form nodes.

The NRA replaces each three-form node by an two-form node of the same type (C3 by C2, R3 by R2) with parameters $(\alpha',\beta',\phi')$. The closed node \eqref{eq:closed} is not itself an two-form node, because its activation flux acts on $\Phi(X)$ rather than on $X$, and Section~\ref{sec:res_exact} shows that no two-form node with constant parameters reproduces it at every input. The parameters of the reduced node must therefore be chosen, and we consider three choices: the kinetic parameters copied directly, and two fits that minimise the discrepancy with the tier in different senses. 

We consider three choices.
\begin{enumerate}[label=(\alph*)]
\item \emph{Nominal node}: $(\alpha',\beta',\phi')=(\alpha_2,\beta_2,\phi)$, i.e.\ the kinetic parameters of the second step are copied.
\item \emph{Method 1 (resting-state fit)}: $(\beta',\phi')$ minimise $\sum_j\big[\bar{\bar{x}}^*_{\rm node}(y_j)-\bar{\bar{x}}^*_{\rm tier}(y_j)\big]^2$ over $41$ equally spaced inputs $y_j\in[-0.98,0.98]$. Resting states do not depend on timescales, so $\alpha'$ is not determined. The error is reported as the root-mean-square (rms) resting-state difference over the same inputs.
\item \emph{Method 2 (rate fit)}: $(\alpha',\beta',\phi')$ minimise the relative $L^2$ distance
\begin{equation}\label{eq:J}
J=\frac{\|R_{\rm closed}-R_{\rm node}\|^2}{\|R_{\rm closed}\|^2},\qquad \|g\|^2=\int_{-1}^{1}\!\!\int_0^1 g(X,y)^2\,\dd X\,\dd y ,
\end{equation}
between the right-hand side $R_{\rm closed}$ of the closed node (\eqref{eq:closed} or \eqref{eq:closedR}) and the right-hand side $R_{\rm node}$ of the two-form node, both evaluated at $\bar{\bar{x}}=1-X$. The integrals are evaluated by the trapezoidal rule on a $41\times41$ grid with $\alpha_2=1$.
\end{enumerate}
Both fits use the Nelder--Mead simplex method (MATLAB \texttt{fminsearch}) with the reparametrisation $\alpha'=e^{u_1}$, $\beta'=1+e^{u_2}$, $\phi'=\tanh u_3$, which enforces $\alpha'>0$, $\beta'>1$ and $|\phi'|<1$. Method 2 starts at the nominal node; Method 1 starts at the nominal node and at $(\beta',\phi')=(1.5,\phi-0.3)$ and keeps the better fit. Fits depend only on $(\beta_1,\beta_2,\phi)$ and, for Method 2, returns $\alpha'$ as a multiple of $\alpha_2$ which is applied to each edge's own $\alpha_2$.

%==================================================================
\section{Results}\label{sec:results}
%==================================================================

All computations were performed in MATLAB. Resting states were computed as described in Section~\ref{sec:rest} and reduced nodes were fitted as in Section~\ref{sec:closure}. Transients of single nodes were integrated with a stiff solver (\texttt{ode15s}), and pathways with the classical fourth-order Runge--Kutta method at a fixed step. The parameters, inputs, initial conditions and output measures of each simulation are given at the start of the subsection below that reports its results.

The results are organised as follows. Section~\ref{sec:res_cat} applies the node reduction approximation to the catalytic models (C3 reduced to C2): how the intermediate form divides the inactive fraction (Section~\ref{sec:res_share}), the exact reduction and effective bias in the mass-action limit (Section~\ref{sec:res_exact}), the over-activation of the nominal reduced node (Section~\ref{sec:res_nominal}), and the parameters of the fitted reduced nodes (Section~\ref{sec:res_bestnode}). Section~\ref{sec:res_relax} repeats these steps for the relaxation models (R3 reduced to R2), and Section~\ref{sec:res_lhs} tests both reductions across a wide parameter space. The remaining sections turn from single nodes to pathways: canonicalisation (Section~\ref{sec:res_canon}) and wave propagation (Section~\ref{sec:res_waves}), each treating the catalytic models first and the relaxation models second.

\subsection{Node reduction for the catalytic models}\label{sec:res_cat}

We first apply the node reduction approximation to the catalytic models, reducing the three-form tier C3 \eqref{eq:tier} to the two-form node C2 \eqref{eq:onoffcompact}. The quasi-steady-state closure \eqref{eq:closed} differs from C2 only in that activation acts on the intermediate form $\Phi(X)$ rather than on the whole inactive fraction $X$. We therefore begin with how $\Phi(X)$ divides the inactive fraction (Section~\ref{sec:res_share}). We then show that in the mass-action limit the reduction is exact but needs an input-dependent bias (Section~\ref{sec:res_exact}), measure the error of the nominal reduced node (Section~\ref{sec:res_nominal}), and fit reduced nodes with constant parameters (Section~\ref{sec:res_bestnode}).

\subsubsection{Quasi-steady-state partition of the inactive forms}\label{sec:res_share}

The ratio $\Phi(X)/X$, referred to as the \emph{intermediate share}, quantifies the proportion of the inactive protein population residing in the intermediate form—one modification step away from becoming active. In conventional on–off node models, this ratio is implicitly set to unity, meaning all inactive protein is assumed to be in the intermediate state. For small $X$, the numerator of \eqref{eq:Phi} is $PK_1X$, while the denominator approaches $2(1+\phi y)K_1 = (P+M)K_1$, yielding

\begin{equation}\label{eq:theta}
\Phi(X)=\theta(y)\,X+O(X^2),\qquad \theta(y):=\frac{P}{P+M}=\frac{(1+\phi)(1+y)}{2(1+\phi y)} .
\end{equation}

This result can also be derived from \eqref{eq:balance}: when $x, \bar{x} \ll K_1$, the Michaelis–Menten function is approximated by $m_1(z) \approx z/K_1$, leading to the relationship $P x = M \bar{x}$ and thus $\bar{x}/(x + \bar{x}) = P/(P + M)$. In the mass-action limit ($\beta_1 \to \infty$), this relationship holds for all values of $X$ as

\begin{equation}\label{eq:thetaexact}
\Phi(X)=\theta(y)\,X\qquad\text{exactly, when }\beta_1\to\infty 
\end{equation}

The intermediate share $\theta$ attains the value $\tfrac{1}{2}$ when $y = -\phi$ (corresponding to $P = M$), $\theta = 1$ at $y = 1$, and $\theta = 0$ at $y = -1$. In the opposite regime, where the first modification step is strongly saturated ($\beta_1 \to 1$, $K_1 \to 0$), \eqref{eq:balance} enforces $\bar{x} \to X$ when $P > M$ and $\bar{x} \to 0$ when $P < M$. In this limit, the closure behaves as a switch from $0$ to $X$ across $y = -\phi$, manifesting the zero-order ultrasensitivity characteristic of the first step~\cite{GoldbeterKoshland1981}. Notably, the parameter $\beta_1$ determines the sharpness of the transition but does not affect its midpoint: all curves cross $\tfrac{1}{2}$ at $y = -\phi$. For large $\beta_1$, the intermediate share follows the smooth function $\theta(y)$; for small $\beta_1$, it displays a step-like behavior. Importantly, even for large $\beta_1$, the tier does not fully emulate an on–off node, as $\theta = 1$ occurs only at $y = 1$.

%Simulation details.
The intermediate share $\Phi(X)/X$ was evaluated numerically from the closed-form expression \eqref{eq:Phi} for $y \in [-1, 1]$ with $\phi = 0$. We calculated first-step saturation parameters $\beta_1 \in \{1.05, 3, 100\}$, corresponding to the strongly saturated, moderately saturated, and near mass-action regimes, respectively, and inactive fractions $X \in \{0.1, 0.5, 1\}$.

\begin{figure}[h]
\centering
\includegraphics[width=\textwidth]{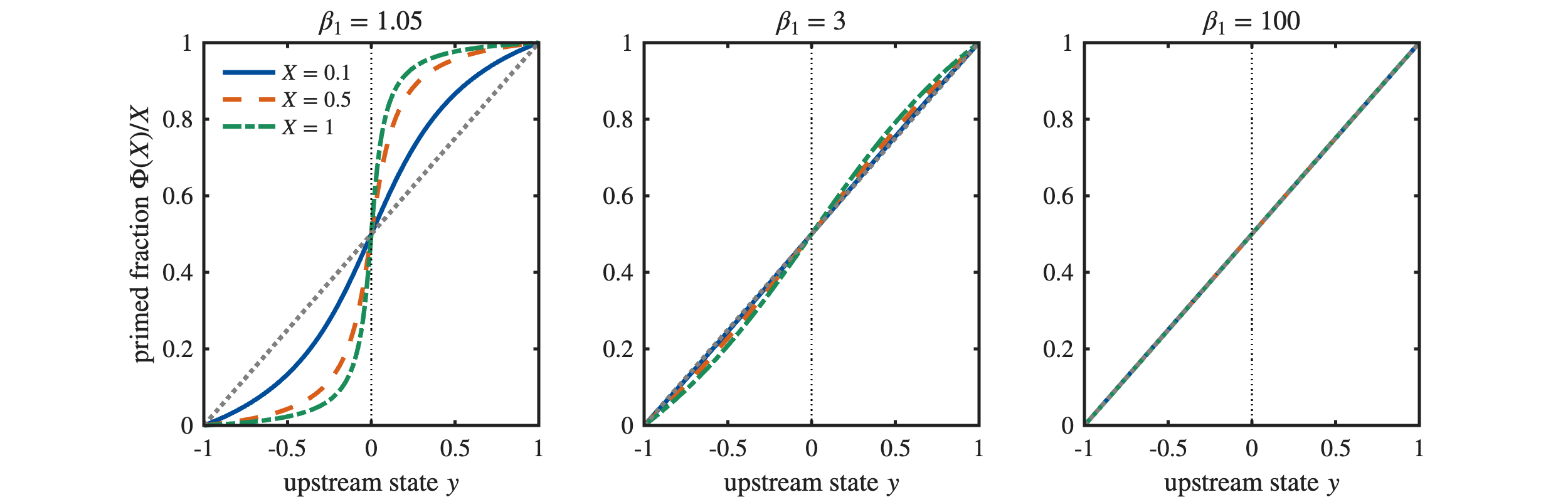}
\caption{intermediate share $\Phi(X)/X$ against the input $y$ ($\phi=0$; $X=0.1,0.5,1$). Left to right: $\beta_1=1.05$, $3$, $100$. Near mass action the share is the smooth function $\theta(y)$ \eqref{eq:theta}, independent of $X$; under strong saturation of the first step it becomes a switch at $y=-\phi$.}
\label{fig:share}
\end{figure}

Figure~\ref{fig:share} illustrates the results and confirms these theoretical limits. Under near mass-action conditions ($\beta_1 = 100$), the intermediate share follows the smooth curve $\theta(y)$, and the results for the three values of $X$ are essentially indistinguishable, as predicted by \eqref{eq:thetaexact}. For moderate saturation ($\beta_1 = 3$), the curves remain smooth and closely track $\theta(y)$, indicating that typical Michaelis–Menten nonlinearities have minimal effect on the distribution. In the near zero-order saturation regime ($\beta_1 = 1.05$), the intermediate share transitions abruptly from near $0$ to near $1$ across $y = -\phi = 0$: as soon as $P$ marginally exceeds $M$, the saturated forward enzyme rapidly shifts nearly all inactive protein into the intermediate form.

\subsubsection{Mass-action limit and the effective bias}\label{sec:res_exact}

We now consider whether a three-form tier can ever be represented exactly by an on–off node with constant parameters. In the mass-action limit, where $\beta_1, \beta_2 \to \infty$, the Michaelis–Menten term $\beta_k/(z+\beta_k-1)$ approaches unity, rendering every flux linear in its substrate: $\alpha_k \beta_k m_k(z) \to \alpha_k z$. Under these conditions, the resting-state equations \eqref{eq:rest} simplify to $P x^* = M \bar{x}^*$ and $P \bar{x}^* = M \bar{\bar{x}}^*$. Defining the drive ratio as

\begin{equation}\label{eq:r}
r:=\frac{P}{M}=\frac{1+\phi}{1-\phi}\cdot\frac{1+y}{1-y},
\end{equation}

it follows that $\bar{x}^* = r x^*$ and $\bar{\bar{x}}^* = r^2 x^*$, and conservation of total protein yields

\begin{equation}\label{eq:restMA}
\bar{\bar{x}}^*_{\rm tier}=\frac{r^2}{1+r+r^2}.
\end{equation}

An on–off node with bias $\phi'$ is characterised by a drive ratio $r' = (1 + \phi')(1 + y) / [(1 - \phi')(1 - y)]$ and a resting state $\bar{\bar{x}}^*_{\rm node} = r' / (1 + r')$. By equating the odds $\bar{\bar{x}}^*/(1-\bar{\bar{x}}^*)$ for the tier and node, we find

\begin{equation}\label{eq:rprime}
r'=\frac{r^2}{1+r}=\theta(y)\,r ,
\end{equation}

since $r/(1+r)=P/(P+M)=\theta(y)$.

In this mass-action regime, the closed node becomes mathematically equivalent to an on–off node. Specifically, with $\Phi(X) = \theta X$ (see \eqref{eq:thetaexact}) and $\beta_2 m_2(z) \to z$, the closed node \eqref{eq:closed} reduces to
\[
\frac{\dd \bar{\bar{x}}}{\dd t} = \frac{\alpha_2}{8} \left[ (1 + \phi)(1 + y) \, \theta(y) \, X - (1 - \phi)(1 - y) \, \bar{\bar{x}} \right],
\]

In comparison, an on–off node with parameters $(\alpha', \phi')$ is governed by $\frac{\alpha'}{8} [ (1 + \phi')(1 + y) X - (1 - \phi')(1 - y) \bar{\bar{x}} ]$. The two systems are identical when the deactivation terms satisfy $\alpha'(1 - \phi') = \alpha_2(1 - \phi)$ and the activation terms satisfy $\alpha'(1 + \phi') = \alpha_2 \, \theta(y)(1 + \phi)$. Define $\phi_{\rm eff}(y)$ and $\alpha_{\rm eff}(y)$ as the values of $\phi'$ and $\alpha'$ that satisfy these conditions. Solving these relations yields

\begin{equation}\label{eq:phieff}
\frac{1+\phi_\eff}{1-\phi_\eff}=\theta(y)\,\frac{1+\phi}{1-\phi},\qquad \alpha_\eff=\alpha_2\,\frac{1-\phi}{1-\phi_\eff} ,
\end{equation}

This result is consistent with the resting-state relationship \eqref{eq:rprime}. Notably, since $\theta(y) < 1$ for $y < 1$, the left-hand side of \eqref{eq:phieff} is smaller than $(1 + \phi)/(1 - \phi)$, implying $\phi_{\rm eff}(y) < \phi$. Consequently, $1 - \phi_{\rm eff} > 1 - \phi$, and thus $\alpha_{\rm eff}(y) < \alpha_2$.

The relations in \eqref{eq:phieff} yield three important consequences. First, the presence of the intermediate form introduces an intrinsic negative bias, as it sequesters a portion of the inactive protein and causes the node to behave as though activation is weaker than predicted by the kinetic parameters. Second, since $\theta$ is input-dependent, $\phi_{\rm eff}$ also varies with $y$, meaning that no on–off node with fixed parameters can exactly replicate the tier across all input values; the sensitivity of $\phi_{\rm eff}(y)$ quantifies this inherent limitation. The two systems coincide only at $y = 1$, where $\theta = 1$. Third, the effective node exhibits slower dynamics than the second modification step alone, reflecting the time required to populate the intermediate form.

\subsubsection{Over-activation by the nominal reduced node}\label{sec:res_nominal}

The nominal node is constructed by directly copying the parameters $(\alpha_2, \beta_2, \phi)$ from the second modification step. As a result, its deactivation flux is identical to that of the closed node (see \eqref{eq:closed}), and any discrepancy between the two models arises solely from differences in the activation flux:

\begin{equation}\label{eq:E}
E(X,y):=R_{\rm nominal}-R_{\rm closed}=\frac{\alpha_2\beta_2}{8}\,P\Big[m_2(X)-m_2\big(\Phi(X)\big)\Big].
\end{equation}

This error term $E(X, y)$ is always non-negative. Since $\Phi(X) \leq X$, $m_2$ is a monotonically increasing function, and $P \geq 0$, it follows that $E(X, y) \geq 0$ for all $X \in [0, 1]$ and $y \in [-1, 1]$. Equality is achieved only in the cases where $X = 0$, $P = 0$ ($y = -1$), or $\Phi(X) = X$ ($M = 0$, $y = 1$). Consequently, the nominal node systematically overestimates activation, both in steady-state and during dynamic transients. At equilibrium, the right-hand side of its governing equation is strictly decreasing in $\bar{\bar{x}}$ and equals $E \geq 0$ at the resting state of the closed node, implying that the resting state of the nominal node satisfies $\bar{\bar{x}}^*_{\rm nominal}(y) \geq \bar{\bar{x}}^*_{\rm tier}(y)$ for all constant inputs. During transient dynamics, both models are governed by scalar equations with the nominal node having a larger right-hand side. Therefore, by the comparison principle for scalar ordinary differential equations, $\bar{\bar{x}}_{\rm nominal}(t) \geq \bar{\bar{x}}_{\rm closed}(t)$ for all $t \geq 0$ when both are initialized from the same initial condition.

In the mass-action limit, the error simplifies to $E \to \tfrac{\alpha_2}{8} P (1 - \theta) X = \tfrac{\alpha_2}{8} \tfrac{P M}{P + M} X$, which is linear in $X$ and attains its maximum near $y = -\phi$, the point at which the forward and reverse drives are balanced.

The error $E(X, y)$ associated with the nominal node (see \eqref{eq:E}) was evaluated numerically on a $101 \times 101$ grid spanning $X \in [0, 1]$ and $y \in [-1, 1]$, with parameter values $\phi = 0$, $\beta_2 = 3$, and $\beta_1 \in \{1.05, 3, 100\}$. The error is reported in units normalized by $\alpha_2 \beta_2 / 8$, eliminating explicit dependence on timescale parameters.

\begin{figure}[h]
\centering
\includegraphics[width=\textwidth]{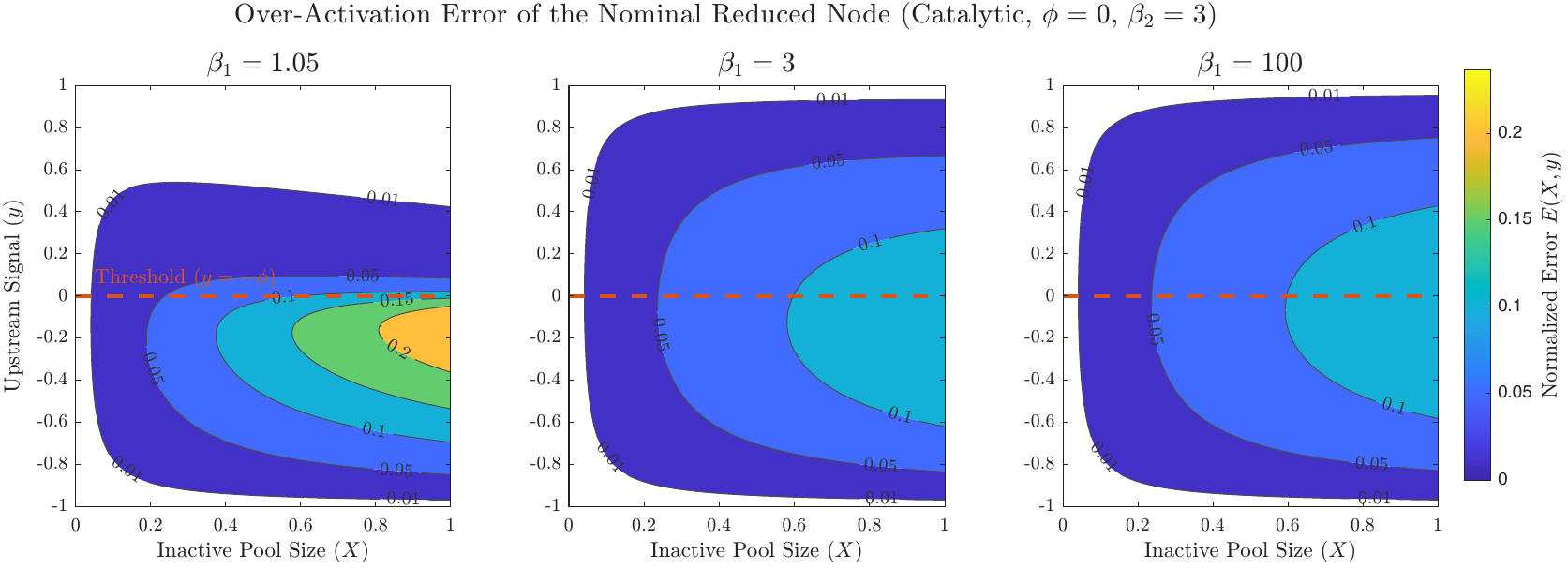}
\caption{Over-activation error of the nominal node, $E(X,y)/(\alpha_2\beta_2/8)$ \eqref{eq:E}, for the catalytic models ($\phi=0$, $\beta_2=3$). Left to right: $\beta_1=1.05$, $3$, $100$. Near mass action and at moderate saturation the error is a smooth ridge peaking near $y=-\phi$; under zero-order saturation of the first step it vanishes for $y>-\phi$ and concentrates just below $y=-\phi$.}
\label{fig:naiveerr}
\end{figure}

Figure~\ref{fig:naiveerr} presents the computed error landscape over the $(X, y)$ domain at $\phi = 0$ and $\beta_2 = 3$. For all three first-step saturation values, the error increases with $X$ and peaks at $X = 1$. In the mass-action ($\beta_1 = 100$) and moderate saturation ($\beta_1 = 3$) regimes, the error forms a smooth ridge, with maxima of $0.135$ (at $y \approx -0.10$) and $0.140$ (at $y \approx -0.18$), respectively, in units of $\alpha_2 \beta_2 / 8$. In the strongly saturated regime ($\beta_1 = 1.05$), the error landscape undergoes a qualitative change: above the threshold ($y > -\phi$), the first step directs nearly all inactive protein into the intermediate form ($\Phi(X) \approx X$), so the error is negligible; just below the threshold, the inactive protein remains in $x$ ($\Phi(X) \approx 0$), while the nominal node continues to activate at the full rate $\tfrac{\alpha_2 \beta_2}{8} P m_2(X)$. The error thus concentrates in a narrow band just below $y = -\phi$, with a larger maximum of $0.237$ at $y \approx -0.16$. These maps lead to three conclusions. First, the nominal node, the simplest possible reduction, over-activates by up to about $0.14$ to $0.24$ in units of $\alpha_2\beta_2/8$, a substantial fraction of the activation flux itself. Second, the error is smallest when the inactive fraction $X$ is small, but this is of little practical consequence, because the activation flux is then small as well. Third, and more importantly, when step~1 is strongly saturated the nominal reduction is accurate for stimulatory inputs: for $y>-\phi$ (that is, $y>0$ at $\phi=0$), step~1 moves almost all of the inactive protein into the intermediate form, $\Phi(X)\approx X$, and the nominal node agrees closely with the closed node. The error is then confined to weak or inhibitory inputs just below the threshold $y=-\phi$. Outside this case, removing the error requires lowering the bias of the reduced node, as quantified next.

\subsubsection{Fitted reduced nodes and their parameters}\label{sec:res_bestnode}

The nominal two-form node over-activates over the full input range (Section~\ref{sec:res_nominal}). In addition, in the mass-action limit the three-form tier reduces to a two-form node only after introducing an \emph{input-dependent} effective bias $\phi_{\mathrm{eff}}(y)$ (Section~\ref{sec:res_exact}). A reduced node with constant parameters can therefore only provide a best compromise, obtained by minimising a global mismatch (Method 1 at steady state; Method 2 for dynamics). These fits serve two purposes: they quantify how far the tier's effective parameters depart from its kinetic ones, and they define the reduced nodes used in the pathway comparisons of Sections~\ref{sec:res_canon} and~\ref{sec:res_waves}. Accordingly, Method 1 targets steady-state tasks (e.g. canonicalisation), whereas Method 2 is used for dynamical ones (e.g. travelling-front speeds).

Two sets of computations were performed. First, for $\beta_1=\beta_2=3$ and $\phi\in\{-0.4,0,0.4\}$, we computed resting dose responses of the tier, the nominal node, and the Method 1  fitted node at $400$ uniformly spaced inputs $y\in[-0.995,0.995]$. Second, for $\beta_2=3$, $\beta_1\in\{1.05,3,100\}$ and $\phi\in\{-0.8,-0.6,\ldots,0.8\}$, we computed both fits and recorded the rms resting-state error (over the input grid) and $\sqrt{J}$, where $J$ \eqref{eq:J} is the relative squared $L^2$ distance between the right-hand sides of the closed node and of the two-form node, the quantity minimised by Method 2 (Section~\ref{sec:reduced}); $\sqrt{J}$ is thus the relative rate error.

\begin{figure}[t]
\centering
\includegraphics[width=\textwidth]{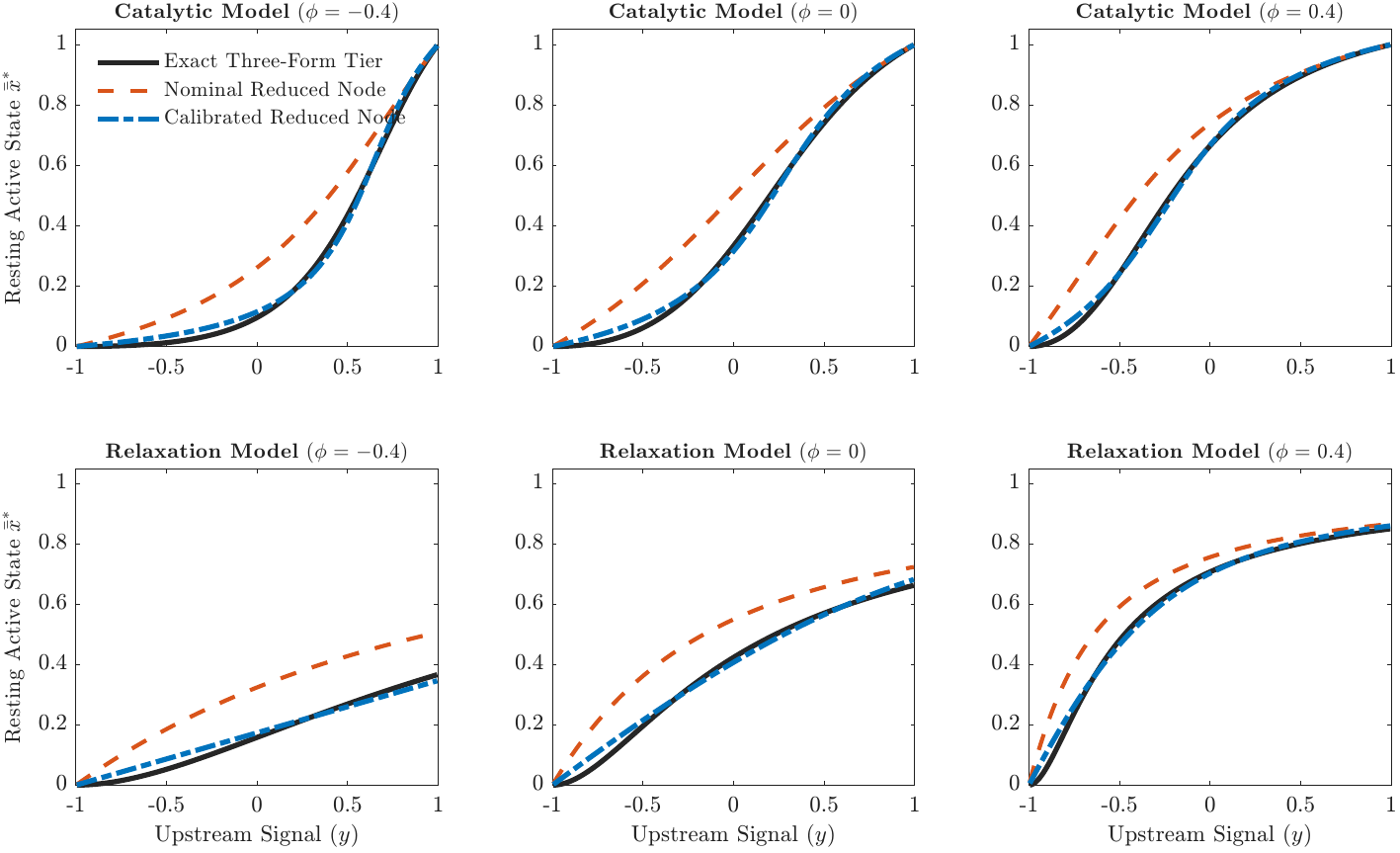}
\caption{Resting dose responses of the three-form tier, the nominal two-form node and the Method 1  node ($\beta_1=\beta_2=3$; $\phi=-0.4$, $0$, $0.4$). The nominal node over-activates at every input; the fitted node, with a lower bias and saturation, follows the tier to within an rms error below $0.02$.}
\label{fig:doseresp}
\end{figure}

Figure~\ref{fig:doseresp} compares resting dose responses for $\beta_1=\beta_2=3$. The nominal node lies above the tier at all inputs, effectively shifting the response towards smaller $y$, with rms errors $0.115$, $0.114$ and $0.099$ at $\phi=-0.4$, $0$ and $0.4$. In contrast, the Method 1  fit tracks the tier closely, with rms errors $0.018$, $0.017$ and $0.014$ (a six- to seven-fold reduction). The fitted biases are $\phi'=-0.57$, $-0.22$ and $0.20$, i.e.\ $0.17$--$0.22$ below the nominal bias, and the fitted saturations are $\beta'=1.57$, $1.62$ and $1.67$, substantially below $\beta_2=3$.

\begin{figure}[h]
\centering
\includegraphics[width=0.65\textheight]{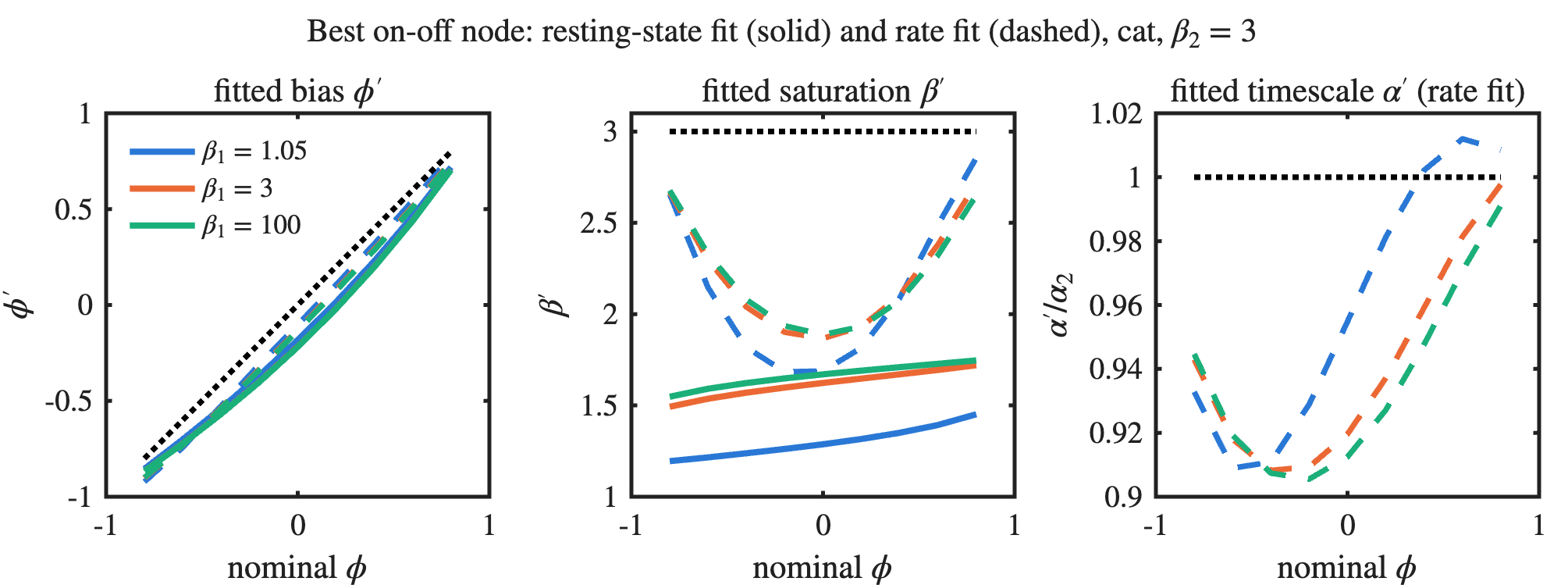}
\caption{Fitted parameters of the reduced node against the nominal bias $\phi$ (catalytic models; $\beta_2=3$; $\beta_1=1.05$, $3$, $100$). Left: fitted bias $\phi'$, below the identity line (dotted) everywhere. Center fitted saturation $\beta'$, below $\beta_2=3$. Right: fitted timescale ratio $\alpha'/\alpha_2$ (Method 2), at most $1.01$ and as low as $0.91$.}
\label{fig:params}
\end{figure}

Figure~\ref{fig:params} summarises how the fitted parameters vary with the nominal bias $\phi$ for $\beta_2=3$.
\begin{enumerate}
\item \emph{Bias.} Both methods consistently yield $\phi'<\phi$ across all biases and saturation regimes tested. With Method 1, the shift $\phi-\phi'$ is largest near $\phi=0$ (e.g.\ $0.18$, $0.22$ and $0.22$ at $\phi=0$ for $\beta_1=1.05$, $3$ and $100$) and decreases towards $\phi=\pm0.8$. Method 2 gives smaller shifts ($0.10$--$0.13$ at $\phi=0$), consistent with its uniform weighting over the full $(X,y)$ domain rather than resting states alone.
\item \emph{Saturation.} The fitted saturation remains below $\beta_2$, with $\beta'=1.19$--$1.75$ under Method 1 and $1.68$--$2.86$ under Method 2.
\item \emph{Timescale.} The Method 2 timescale stays close to that of the second step, with $0.91\le\alpha'/\alpha_2\le1.01$. It is below $1$ at every bias for $\beta_1=3$ and $100$, with the largest slowing (about $9\%$) for $-0.4\le\phi\le-0.2$, and exceeds $1$ by at most $1.2\%$ only for the strongly saturated first step ($\beta_1=1.05$) at $\phi\ge0.4$.
\end{enumerate}
The systematic downward shift of the bias, and the slight slowing of the timescale, are the finite-saturation counterparts of \eqref{eq:phieff}. The dynamical fit also reduces the rate mismatch: the largest observed value of $\sqrt J$ decreases from $0.25$ for the nominal node to $0.17$ for the Method 2 node. The largest residuals occur near $\phi=0$ under strong first-step saturation, where the closure is most switch-like.

\subsection{Node reduction for the relaxation models}\label{sec:res_relax}

We now apply the node reduction approximation to the relaxation models, following the same steps as in Sections~\ref{sec:res_share}--\ref{sec:res_bestnode}. The relaxation tier R3 and the relaxation node R2 also differ only in the substrate of the activation flux, which is $\bar{x}$ for R3 and $X$ for R2. In the mass-action limit the closure \eqref{eq:PhiR} becomes  $\Phi_R(X)=\theta_R(y)X$ with

\begin{equation}\label{eq:thetaRexact}
\theta_R(y):=\frac{r_R}{1+r_R}=\frac{(1+\phi)(1+y)}{2+(1+\phi)y}.
\end{equation}

Whereas the catalytic share reaches $1$ at $y=1$, the relaxation share reaches only $\theta_R(1)=2(1+\phi)/(3+\phi)<1$: because the first-order reverse flux $\gamma_1\bar{x}$ never switches off, part of the protein always remains two steps from active. The argument of Section~\ref{sec:res_exact} gives the exact mass-action resting states $\bar{\bar{x}}^*=r_R^2/(1+r_R+r_R^2)$ for R3 and $r_R'/(1+r_R')$ for R2, and hence the effective bias
\begin{equation}\label{eq:R3MA}
\frac{1+\phi_\eff}{1-\phi_\eff}=\theta_R(y)\,\frac{1+\phi}{1-\phi}.
\end{equation}
Since $\theta_R<1$ for all $y\in[-1,1]$, $\phi_\eff<\phi$ at every input, including $y=1$, where the catalytic effective bias returns to $\phi$. The nominal R2 node again over-activates, with error
\begin{equation}\label{eq:ER}
E_R(X,y):=\frac{\alpha_2\beta_2}{8}\,P\,\Big[m_2(X)-m_2\big(\Phi_R(X)\big)\Big]\ \ge0,
\end{equation}
which tends to $\tfrac{\alpha_2}{8}\,\tfrac{P(1-\phi)}{P+1-\phi}\,X$ in the mass-action limit. Without the factor $1-y$ of the catalytic case, this limit is positive at $y=1$.

 The relaxation error $E_R$ was evaluated on the same $101\times101$ grid and for the same parameters as the catalytic error in Section~\ref{sec:res_nominal}, and the fits of Section~\ref{sec:res_bestnode} were repeated for the relaxation models with $\beta_1=\beta_2=3$.

\begin{figure}[h]
\centering
\includegraphics[width=\textwidth]{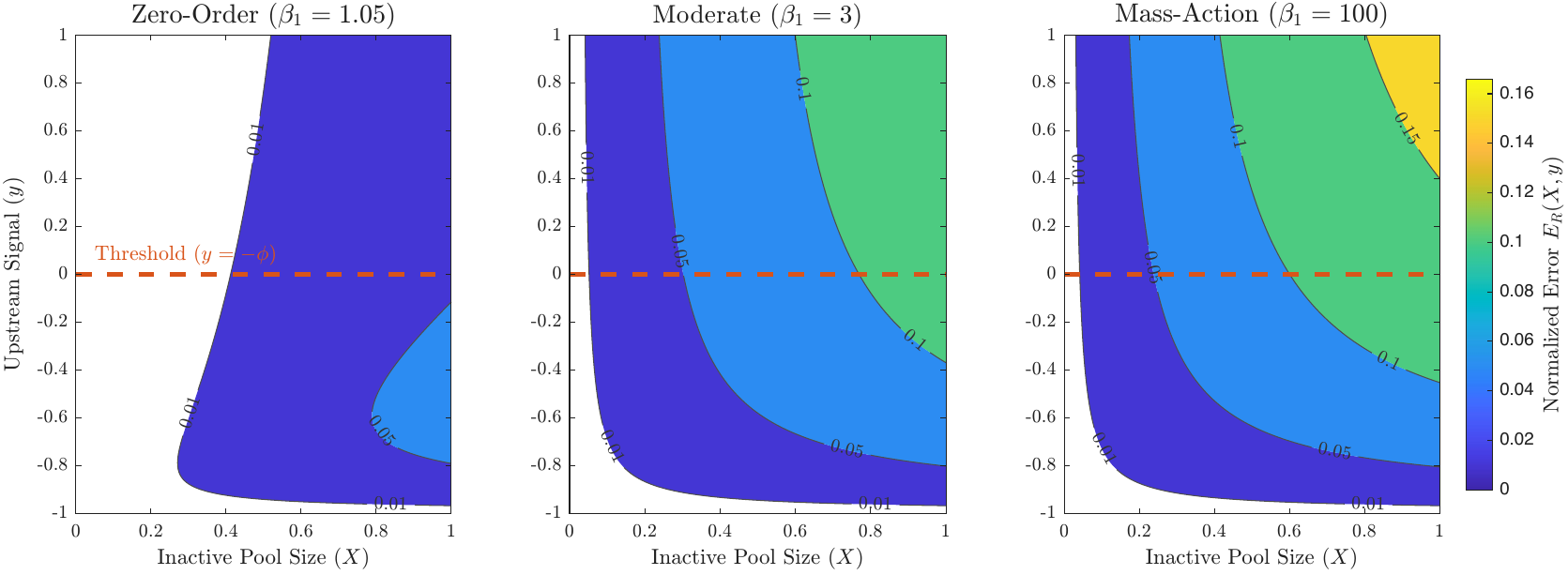}
\caption{Over-activation error of the nominal relaxation node, $E_R(X,y)/(\alpha_2\beta_2/8)$ \eqref{eq:ER} ($\phi=0$, $\beta_2=3$), panels as in Figure~\ref{fig:naiveerr}: $\beta_1=1.05$, $3$ and $100$ from left to right. Under zero-order saturation of the first step the error is small for stimulatory inputs and concentrated at negative inputs, as in the catalytic case; at moderate saturation and near mass action it is largest at high input and, unlike the catalytic error, does not vanish at $y=1$.}
\label{fig:relaxerror}
\end{figure}

 Figure~\ref{fig:relaxerror} shows two regimes. Near mass action ($\beta_1=100$) and at moderate saturation ($\beta_1=3$) the error grows with both $X$ and $y$ and is largest at the corner $X=1$, $y=1$ ($0.166$ and $0.135$ in units of $\alpha_2\beta_2/8$), exactly where the catalytic error vanishes. Under strong saturation of the first step ($\beta_1=1.05$) the picture is different: the saturated forward flux $\tfrac{\alpha_1\beta_1}{8}P\,m_1(x)\approx\tfrac{\alpha_1}{8}P$ balances the reverse flux $\gamma_1\bar{x}$ at $\bar{x}\approx\min\{r_R,X\}$, so the inactive protein is fully primed once $r_R>X$ and the error at high input is small ($0.019$ at $X=1$, $y=1$). The error is instead concentrated at negative inputs, where $r_R<X$, with a maximum of $0.070$ at $y\approx-0.52$.

The relaxation fits show the same three parameter shifts as in the catalytic case, with a stronger bias shift. The Method 1  bias at $\phi=0$ is $\phi'=-0.38$, against $-0.22$ for the catalytic models, and at $\phi=-0.4$, $0$ and $0.4$ the rms resting error falls from $0.142$, $0.119$ and $0.082$ (nominal) to $0.021$, $0.019$ and $0.017$ (fitted). The fitted saturation drops to its lower bound $\beta'=1$ for $\phi\le-0.2$, and the Method 2 timescale satisfies $0.87\le\alpha'/\alpha_2\le0.98$.

\subsection{Global evaluation of the reduction}\label{sec:res_lhs}

Sections~\ref{sec:res_share}--\ref{sec:res_relax} assessed the node reduction approximation in two ways, and neither covers the full parameter space. The analytical results hold only in limiting regimes: the intermediate share $\theta(y)$ \eqref{eq:theta} describes the partition of the inactive forms when the inactive fraction $X$ is small, the exact reduction and the effective bias $\phi_\eff$ \eqref{eq:phieff} hold in the mass-action limit $\beta_1\to\infty$, and the closed node \eqref{eq:closed} is accurate when the first modification step is fast, $\alpha_1\gg\alpha_2$ (Appendix~\ref{app:tikhonov}). We computed the numerical results—the over-activation error of the nominal node and the parameters of the fitted nodes—for a few fixed parameter values, mainly $\beta_2=3$ with $\beta_1\in\{1.05,3,100\}$. In this section we test whether the conclusions drawn from these cases hold when the bias $\phi$, both saturations $\beta_1$ and $\beta_2$, and the timescale ratio $\alpha_1/\alpha_2$ vary together, for both the catalytic and the relaxation models.

\begin{figure}[h]
\centering
\includegraphics[width=\textwidth]{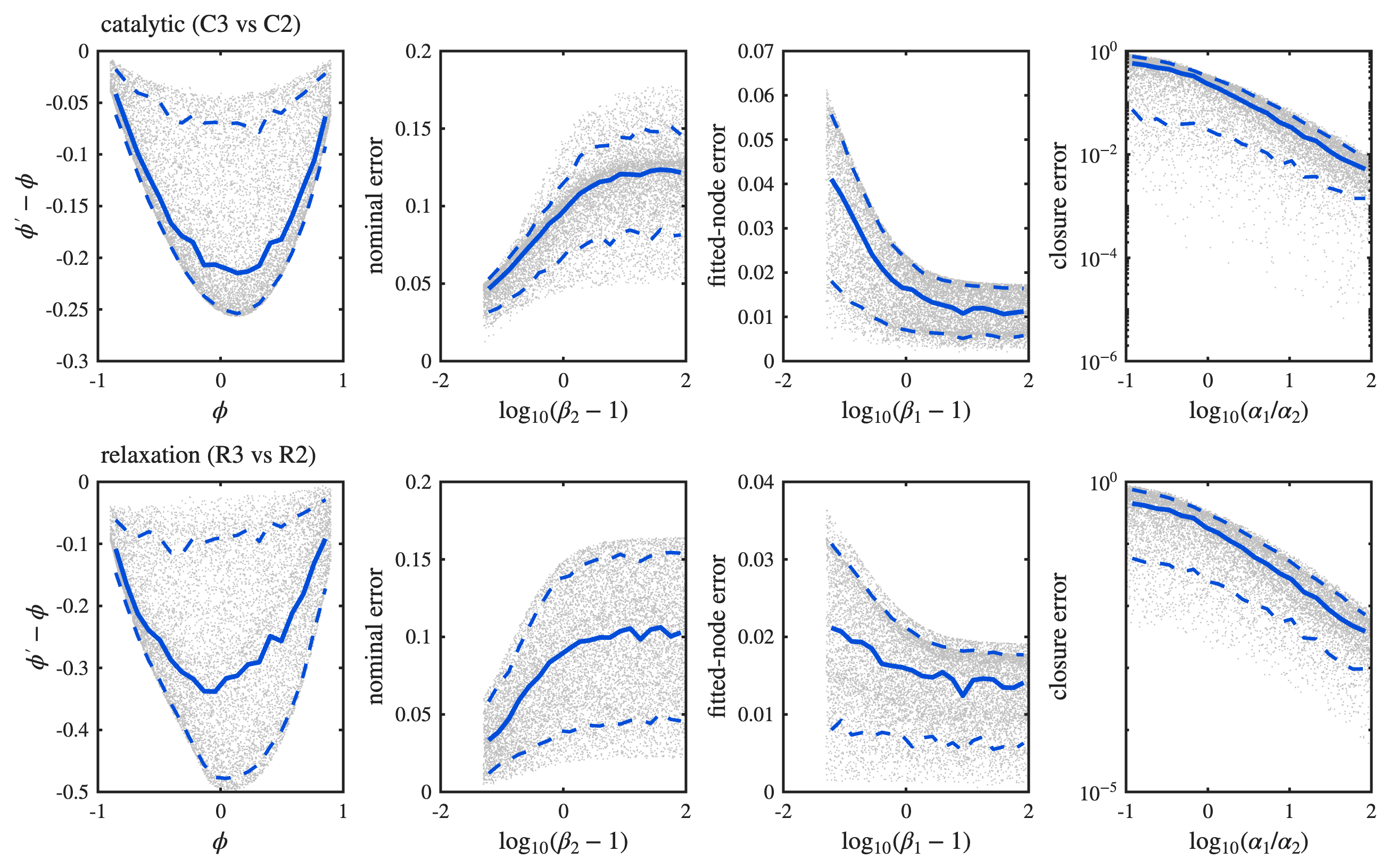}
\caption{Global evaluation of the node-reduction approximation ($10^4$ Latin hypercube samples; top: catalytic C3/C2; bottom: relaxation R3/R2). Grey dots indicate individual samples; solid lines show binned medians and dashed lines the $10$th and $90$th percentiles. Column~1: fitted bias shift $\phi'-\phi$ (Method 1) versus $\phi$, non-positive throughout. Column~2: rms resting-state error of the nominal node versus $\log_{10}(\beta_2-1)$. Column~3: rms resting-state error after Method 1 calibration versus $\log_{10}(\beta_1-1)$. Column~4: closure error over the switch-on transient at $y=0.5$ versus $\alpha_1/\alpha_2$, decaying with slope $-1$ on log--log axes.}
\label{fig:lhs_scatter}
\end{figure}

We generated a Latin hypercube \cite{mckay1979comparison,marino2008methodology} with $N=10^4$ samples in
$\phi\in[-0.9,0.9]$,
$\log_{10}(\beta_1-1),\log_{10}(\beta_2-1)\in[-1.3,2]$ (so $\beta_k-1\in[0.05,100]$, spanning zero-order saturation through mass action), and
$\log_{10}(\alpha_1/\alpha_2)\in[-1,2]$,
using uniform marginals in the listed variables and fixing $\alpha_2=1$.
For each sample and for each model pair (C3/C2 and R3/R2), we computed:
(i) the rms resting-state dose--response error of the nominal node, evaluated on the $41$-point input grid used in Method 1;
(ii) the corresponding Method 1  fit $(\beta',\phi')$ and its rms error; and
(iii) the \emph{closure} error
$\max_{0\le t\le100}\lvert\bar{\bar{x}}_{\rm tier}(t)-\bar{\bar{x}}_{\rm closed}(t)\rvert$
for a switch-on transient initialised at $x(0)=1$ (all protein unphosphorylated) with constant input $y=0.5$.
Transients were integrated with a stiff solver (MATLAB \texttt{ode15s}, with \texttt{ode23s} and \texttt{ode45} as fall-backs at extreme parameter values).
Figure~\ref{fig:lhs_scatter} summarises the resulting distributions using scatter plots with binned medians and $10$th/$90$th percentiles.

\emph{Bias shift.} Column~1 shows that the fitted bias shift $\phi'-\phi$ is non-positive in every sample for both kinetic formulations, so the fitted node is always less biased towards activation than the nominal node. Within each formulation, the shift depends on $\phi$ approximately quadratically, with the largest magnitude near $\phi\approx0$. The two rows should not be compared directly. In the catalytic models $\phi$ weights the activating and deactivating fluxes symmetrically through $P$ and $M$, whereas in the relaxation models deactivation is a relaxation at rate $\gamma_k=(1-\phi)\alpha_k/8$ that does not depend on the input, so the drive ratio is $r_R=P/(1-\phi)$ (Section~\ref{sec:relaxation}). The same value of $\phi$ therefore corresponds to a different balance between activation and deactivation in the two formulations, and the larger shift seen for the relaxation models (bottom row) does not by itself show that the relaxation tier is more strongly biased.

\emph{Resting errors and saturation.} Column~2 shows the rms resting error of the nominal node versus $\log_{10}(\beta_2-1)$: the error is widespread and increases as the second step approaches mass action. Column~3 shows the residual error after Method 1 calibration versus $\log_{10}(\beta_1-1)$: calibration substantially reduces the mismatch, and the smallest residuals occur when the first step is close to mass action, where the closure is closest to the smooth share $\theta(y)$.

% \emph{Closure error.} Column~4 plots the closure error against $\alpha_1/\alpha_2$ on logarithmic axes. The decay follows a slope of $-1$, consistent with the $O(\alpha_2/\alpha_1)$ bound in Appendix~\ref{app:tikhonov}, for both catalytic and relaxation tiers. Thus, when the first step is fast, the closed node provides an accurate description of the tier; the remaining discrepancy of a calibrated reduced node is dominated by replacing the closed node by a two-form two-form surrogate.

\emph{Closure error.} To measure how well the quasi-steady-state reduction itself performs, we compare the active fraction of the full tier with that of its closed node, \eqref{eq:closed} or \eqref{eq:closedR}, during a switch-on: both start with all protein unphosphorylated ($x=1$, so $\bar{\bar{x}}=0$), the input is held at $y=0.5$, and the closure error is the largest difference between the two over $0\le t\le100$,
\begin{equation}\label{eq:closureerr}
\varepsilon_{\rm cl}:=\max_{0\le t\le100}\big|\bar{\bar{x}}_{\rm tier}(t)-\bar{\bar{x}}_{\rm closed}(t)\big| .
\end{equation}
This error isolates the closure step: it compares the tier with the closed node, not with a fitted two-form node. Column~4 plots $\varepsilon_{\rm cl}$ against $\alpha_1/\alpha_2$ on logarithmic axes. For both catalytic and relaxation tiers it decays with slope $-1$, consistent with the $O(\alpha_2/\alpha_1)$ bound of Appendix~\ref{app:tikhonov}. When step~1 is fast, the closed node is therefore an accurate description of the tier, and the remaining discrepancy of a fitted reduced node comes mainly from the second stage of the reduction, which replaces the closed node with a two-form node with constant parameters.

\subsection{Canonicalisation of three-form pathways}\label{sec:res_canon}

We first ask whether a single three-form node can be flipped without error, and then compare whole pathways with their oriented forms, first for the catalytic models and then for the relaxation models.

\subsubsection{Single-node orientation defect}

Canonicalisation, in which nodes are flipped so that every internal edge of a pathway becomes an activation, was described in Section~\ref{sec:background} (see \cite{jayathilaka2024two} for details). Flipping a node exchanges its active and inactive forms and reverses the sign $\sigma$ of its edges, so its input $y$ is replaced by $-y$. For a flip to leave the downstream nodes unchanged, the response of the flipped node to the input $-y$ must therefore be the mirror image of its response to $y$. Recall that  $A(y):=\bar{\bar{x}}^*(y)$ is the resting active fraction of a node held at constant input $y$, that is, the active component of its resting state (Section~\ref{sec:rest}). Perfect orientation requires the mirror symmetry

\begin{equation}\label{eq:orientcond}
A(y)+A(-y)=1\qquad\text{for all }y\in[-1,1],
\end{equation}
that is, the active fraction at input $-y$ must equal the inactive fraction $1-A(y)$ at input $y$. We therefore define the \emph{orientation defect} of the node as
\begin{equation}\label{eq:defect}
\mathcal{D}(y):=A(y)+A(-y)-1 ,
\end{equation}

so that the node can be flipped without error exactly when $\mathcal{D}\equiv0$.

For a catalytic two-form node at $\phi=0$ the symmetry holds exactly: replacing $y$ by $-y$ exchanges $P$ and $M$, and replacing $A$ by $1-A$ exchanges the two sides of \eqref{eq:restonoff} back. For a three-form tier it fails even at the neutral point. At $\phi=0$ and $y=0$, $P=M$, so $m_1(x^*)=m_1(\bar{x}^*)$ and $m_2(\bar{x}^*)=m_2(\bar{\bar{x}}^*)$, and the resting state is the equal partition $x^*=\bar{x}^*=\bar{\bar{x}}^*=\tfrac13$ for all $\alpha_k,\beta_k$; the defect is $-\tfrac13$.

When $\phi=0$ and $\beta_1=\beta_2$, the defect can be found exactly at every input: it equals minus the intermediate form, $\mathcal{D}(y)=-\bar{x}^*(y)$. To show this, we compare the resting states of the tier at inputs $y$ and $-y$.

At $\phi=0$ the drives are $P=1+y$ and $M=1-y$, and $\beta_1=\beta_2$ gives both steps the same Michaelis--Menten function, $m_1=m_2=m$. The resting conditions \eqref{eq:rest} at input $y$ then read
\begin{equation}\label{eq:restsym}
(1+y)\,m(x^*)=(1-y)\,m(\bar{x}^*),\qquad (1+y)\,m(\bar{x}^*)=(1-y)\,m(\bar{\bar{x}}^*),
\end{equation}
together with $x^*+\bar{x}^*+\bar{\bar{x}}^*=1$. At input $-y$ the two drives swap, so a resting state $(x',\bar{x}',\bar{\bar{x}}')$ at $-y$ must satisfy
\begin{equation*}
(1-y)\,m(x')=(1+y)\,m(\bar{x}'),\qquad (1-y)\,m(\bar{x}')=(1+y)\,m(\bar{\bar{x}}').
\end{equation*}
These are the two conditions in \eqref{eq:restsym}, in reverse order, with $x'=\bar{\bar{x}}^*$, $\bar{x}'=\bar{x}^*$ and $\bar{\bar{x}}'=x^*$. Because the resting state is unique (Section~\ref{sec:rest}), this reversed triple is the resting state at $-y$. Reversing the input therefore reverses the order of the three forms: the unmodified and active forms exchange, and the intermediate form is unchanged. In particular, the active fraction at $-y$ equals the unmodified fraction at $y$, $A(-y)=x^*(y)$, and with $A(y)=\bar{\bar{x}}^*(y)$ and conservation,
\begin{equation}\label{eq:mirror}
\mathcal{D}(y)=\bar{\bar{x}}^*(y)+x^*(y)-1=-\bar{x}^*(y)<0 .
\end{equation}

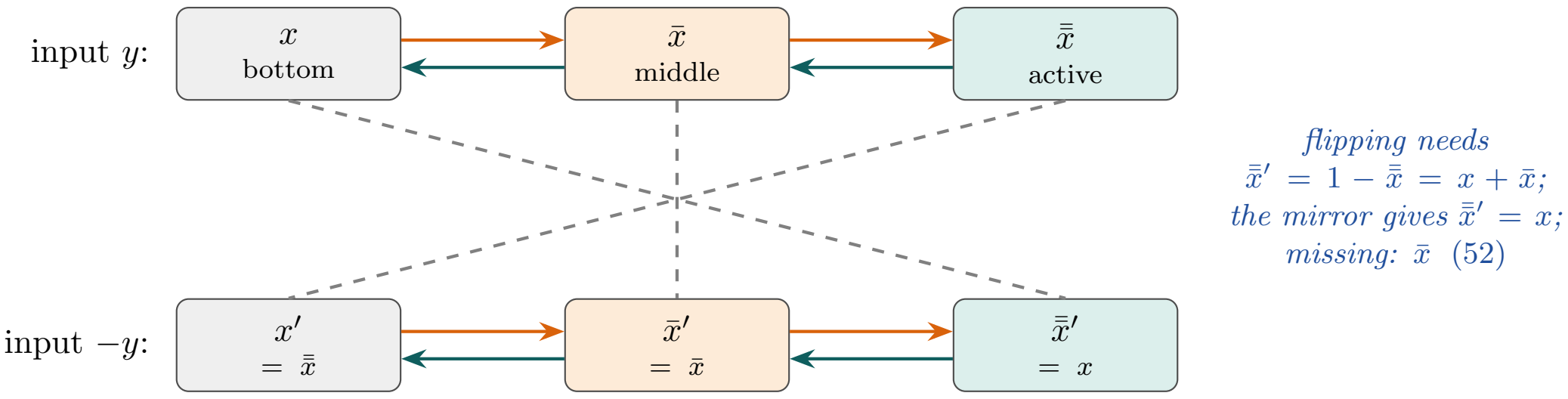
\begin{figure}[t]
\centering
\begin{tikzpicture}[scale=0.85,every node/.style={transform shape}]
\node[sp,fill=xfill]   (a) at (0,0)   {$x$\\[-2pt]{\scriptsize bottom}};
\node[sp,fill=xbfill]  (b) at (4,0)   {$\bar{x}$\\[-2pt]{\scriptsize middle}};
\node[sp,fill=xbbfill] (c) at (8,0)   {$\bar{\bar{x}}$\\[-2pt]{\scriptsize active}};
\draw[fwd] ([yshift=4pt]a.east) -- ([yshift=4pt]b.west); \draw[rev] ([yshift=-4pt]b.west) -- ([yshift=-4pt]a.east);
\draw[fwd] ([yshift=4pt]b.east) -- ([yshift=4pt]c.west); \draw[rev] ([yshift=-4pt]c.west) -- ([yshift=-4pt]b.east);
\node[font=\small,anchor=east] at (-1.3,0) {input $y$:};
\node[sp,fill=xfill]   (a2) at (0,-3)  {$x'$\\[-2pt]{\scriptsize $=\bar{\bar{x}}$}};
\node[sp,fill=xbfill]  (b2) at (4,-3)  {$\bar{x}'$\\[-2pt]{\scriptsize $=\bar{x}$}};
\node[sp,fill=xbbfill] (c2) at (8,-3)  {$\bar{\bar{x}}'$\\[-2pt]{\scriptsize $=x$}};
\draw[fwd] ([yshift=4pt]a2.east) -- ([yshift=4pt]b2.west); \draw[rev] ([yshift=-4pt]b2.west) -- ([yshift=-4pt]a2.east);
\draw[fwd] ([yshift=4pt]b2.east) -- ([yshift=4pt]c2.west); \draw[rev] ([yshift=-4pt]c2.west) -- ([yshift=-4pt]b2.east);
\node[font=\small,anchor=east] at (-1.3,-3) {input $-y$:};
\draw[dashed,gray,thick] (c.south) -- (a2.north); \draw[dashed,gray,thick] (b.south) -- (b2.north);
\draw[dashed,gray,thick] (a.south) -- (c2.north);
\node[nt,text width=4.0cm] at (11.4,-1.5) {flipping needs\\ $\bar{\bar{x}}'=1-\bar{\bar{x}}=x+\bar{x}$;\\ the mirror gives $\bar{\bar{x}}'=x$;\\ missing: $\bar{x}$ \;\eqref{eq:mirror}};
\end{tikzpicture}
\caption{Why a three-form node cannot be flipped exactly ($\phi=0$, $\beta_1=\beta_2$). Top: resting forms at input $y$. Bottom: resting forms $(x',\bar{x}',\bar{\bar{x}}')$ at input $-y$. The dashed lines show that the forms swap ends, so the new active form $\bar{\bar{x}}'$ equals the old bottom form $x$, whereas flipping requires it to equal the old inactive fraction $x+\bar{x}$; the difference is the intermediate form $\bar{x}$ \eqref{eq:mirror}.}
\label{fig:mirror}
\end{figure}

Figure~\ref{fig:mirror} illustrates this. Let $x'$, $\bar{x}'$ and $\bar{\bar{x}}'$ denote the resting forms of the tier when it is driven by $-y$. The top row shows the tier at input $y$ and the bottom row the same tier at input $-y$; the dashed lines show the result above, that the forms swap ends, so $x'=\bar{\bar{x}}^*$, $\bar{x}'=\bar{x}^*$ and $\bar{\bar{x}}'=x^*$. Flipping, however, requires the new active form to equal the whole old inactive fraction, $\bar{\bar{x}}'=1-\bar{\bar{x}}^*=x^*+\bar{x}^*$. The mirror supplies only the bottom form $x^*$, and the missing part is exactly the intermediate form $\bar{x}^*$, which is the defect \eqref{eq:mirror}. A two-form node has no intermediate form, so for it the mirror and the flip coincide. As a numerical example, in the mass-action limit at $y=0.5$ the forms are in the ratio $1:3:9$, so $(x^*,\bar{x}^*,\bar{\bar{x}}^*)=(\tfrac1{13},\tfrac3{13},\tfrac9{13})$; $A(-0.5)=\tfrac1{13}$, and the defect is $\mathcal{D}(0.5)=-\tfrac3{13}$. 

% The defect \eqref{eq:mirror} has a simple meaning. Flipping requires the new active form to equal the whole old inactive fraction, $\bar{\bar{x}}'=1-\bar{\bar{x}}^*=x^*+\bar{x}^*$, but reversing the input supplies only the unmodified form $x^*$; the missing part is exactly the intermediate form $\bar{x}^*$. A two-form node has no intermediate form, so for it reversing the input and flipping coincide. As a numerical example, in the mass-action limit at $y=0.5$ the forms are in the ratio $1:3:9$, so $(x^*,\bar{x}^*,\bar{\bar{x}}^*)=(\tfrac1{13},\tfrac3{13},\tfrac9{13})$; at $y=-0.5$ the ratio is reversed, $A(-0.5)=\tfrac1{13}$, and $\mathcal{D}(0.5)=-\tfrac3{13}=-\bar{x}^*$.

Since the defect acts as a negative bias, a positive nominal bias can partly offset it. The size of this offset can be found exactly in the mass-action limit $\beta_1,\beta_2\to\infty$, where both Michaelis--Menten functions become linear, $m_k(z)\propto z$. The resting conditions \eqref{eq:rest} then reduce to $P\,x^*=M\,\bar{x}^*$ and $P\,\bar{x}^*=M\,\bar{\bar{x}}^*$, so with $r:=P/M$ the three forms are in the ratio $x^*:\bar{x}^*:\bar{\bar{x}}^*=1:r:r^2$ (this is the ratio $1:3:9$ of the example above, where $r=3$). Conservation then gives
\begin{equation}\label{eq:Amass}
A=\frac{r^2}{1+r+r^2}.
\end{equation}
At $y=0$ the mirror symmetry \eqref{eq:orientcond} requires $2A(0)=1$, that is, $A(0)=\tfrac12$: the node must be half active at zero input, as a two-form node at $\phi=0$ is. By \eqref{eq:Amass}, this holds when $2r_0^2=1+r_0+r_0^2$, that is, $r_0^2=1+r_0$, where $r_0=(1+\phi)/(1-\phi)$ is the value of $r$ at $y=0$. Substituting $r_0$ and multiplying by $(1-\phi)^2$ gives $(1+\phi)^2=(1-\phi)^2+(1+\phi)(1-\phi)=2(1-\phi)$, and hence
\begin{equation}\label{eq:golden}
\phi^2+4\phi-1=0\quad\Longrightarrow\quad\phi=\sqrt5-2\approx0.236 ,
\end{equation}
taking the root in $(-1,1)$. For this bias, $r_0=(1+\sqrt5)/2$ is the golden ratio. Centering the node at one input does not, however, center the whole response.

To test whether any bias makes a tier orientable at all inputs, the resting active fraction $A(y)$ of the tier and of the two-form node was computed for each $\phi$ and input $y$, and the defect $\mathcal{D}(y)$ \eqref{eq:defect} was formed. The defect is even in $y$, so $100$ equally spaced inputs $y\in[0,0.99]$ suffice. The defect curves use $\beta_1=\beta_2=3$. For $\phi\in[-0.6,0.8]$ in steps of $0.01$, the largest defect over these inputs was recorded for tiers with $\beta_1=\beta_2\in\{1.5,3,20\}$ and for the two-form node with $\beta=3$. Resting states do not depend on timescales, so none are needed.

\begin{figure}[t]
\centering
\includegraphics[width=\textwidth]{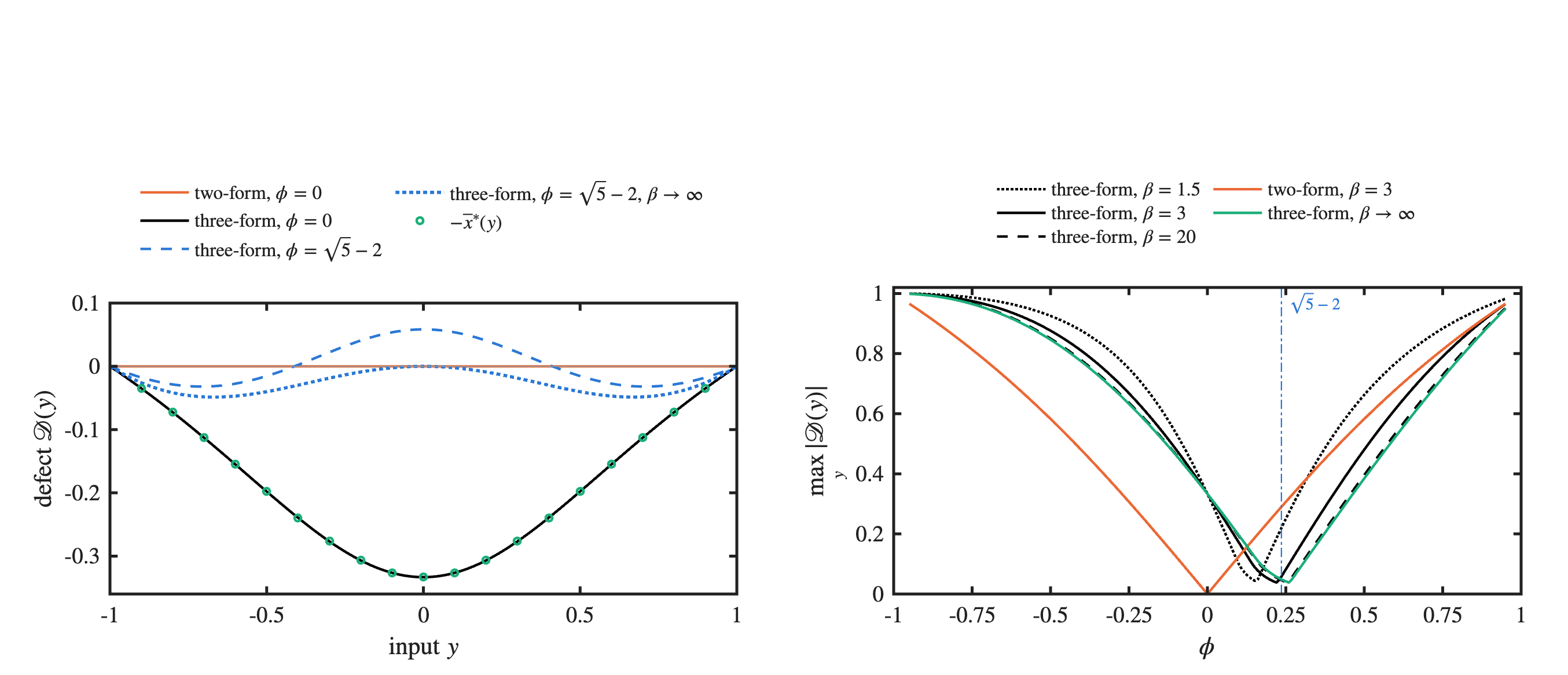}
\caption{Single-node orientation defect. Left: defect $\mathcal{D}(y)$ \eqref{eq:defect} for $\beta_1=\beta_2=3$. The two-form node is exact at $\phi=0$; the tier at $\phi=0$ has defect $-\bar{x}^*(y)$ (circles, \eqref{eq:mirror}), reaching $-\tfrac13$ at $y=0$; at $\phi=\sqrt5-2$ the defect is small but not zero. Right: largest defect over $y\in[0,0.99]$ against $\phi$ for tiers with $\beta_1=\beta_2=1.5$ (dotted), $3$ (solid) and $20$ (dashed), and for the two-form node with $\beta=3$. The tier curves have minima of about $0.04$ near $\phi=\sqrt5-2$ (dash-dotted line).}
\label{fig:defect}
\end{figure}

Figure~\ref{fig:defect} shows the result. The left panel plots the defect against $y$ for three nodes. The two-form node at $\phi=0$ has zero defect at every input, as \cite{jayathilaka2024two} predicts. The tier at $\phi=0$ has defect $-\bar{x}^*(y)$, reaching $-\tfrac13$ at $y=0$; the circles mark $-\bar{x}^*(y)$ computed independently and confirm \eqref{eq:mirror}. The tier at $\phi=\sqrt5-2$ is centered at $y=0$ by construction, but its defect is not zero at other inputs. The right panel plots the largest defect over $y$ against $\phi$. For the two-form node it vanishes only at $\phi=0$ and grows with $|\phi|$. For the tiers it never vanishes: it is smallest at $\phi\approx0.15$, $0.22$ and $0.25$ for $\beta_1=\beta_2=1.5$, $3$ and $20$, with minimum values of about $0.04$, all close to $\sqrt5-2$ (dash-dotted line). No choice of $\phi$ therefore makes a tier orientable at all inputs, and the best compromise is a positive bias close to $\sqrt5-2$. This agrees with the NRA: at $\phi=\sqrt5-2$, the mean Method 1  bias over the sixteen saturation pairs $\beta_1,\beta_2\in\{2,5,10,20\}$ is $\phi'=0.007$, so the fitted node is itself almost unbiased.

\subsubsection{Catalytic pathways}

\begin{figure}[t]
\centering
\includegraphics[width=0.4\textheight]{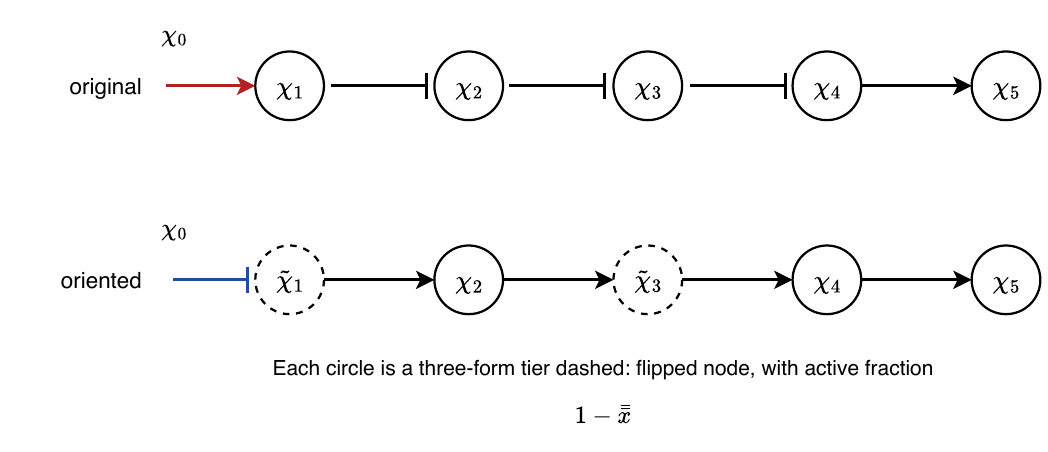}
\caption{The pathway of Figure~5 of \cite{jayathilaka2024two} and its oriented form. Nodes~1 and~3 are flipped (dashed), and the stimulus $\chi_0$ becomes an inhibition. Only the output $\chi_5$ is compared.}
\label{fig:orientpath}
\end{figure}

% \begin{figure}[t]
% \centering
% \begin{tikzpicture}[scale=0.92,every node/.style={transform shape},
%   nd/.style={circle,draw=black!70,minimum size=0.62cm,inner sep=0,font=\small,fill=xbbfill},
%   hd/.style={circle,draw=black!70,minimum size=0.62cm,inner sep=0,font=\small,fill=white,dashed},
%   act/.style={-{Stealth[length=2mm]},thick}, inh/.style={-{Bar[width=2.6mm]},thick}]
% \foreach \i in {1,...,5} \node[nd] (u\i) at (2.0*\i,0) {$x_{\i}$};
% \draw[act,red!70!black] (0.6,0) -- (u1);
% \draw[inh] (u1) -- (u2); \draw[inh] (u2) -- (u3); \draw[inh] (u3) -- (u4); \draw[act] (u4) -- (u5);
% \node[font=\small,anchor=east] at (0.4,0) {original};
% \foreach \i in {2,4,5} \node[nd] (o\i) at (2.0*\i,-1.4) {$x_{\i}$};
% \foreach \i in {1,3} \node[hd] (o\i) at (2.0*\i,-1.4) {$x^*_{\i}$};
% \draw[inh,blue!70!black] (0.6,-1.4) -- (o1);
% \draw[act] (o1) -- (o2); \draw[act] (o2) -- (o3); \draw[act] (o3) -- (o4); \draw[act] (o4) -- (o5);
% \node[font=\small,anchor=east] at (0.4,-1.4) {oriented};
% \node[nt,text width=4.0cm,anchor=west] at (10.7,-0.7) {each circle is a three-form tier;\\ dashed = flipped (active part $1-\bar{\bar{x}}$)};
% \end{tikzpicture}
% \caption{The pathway of Figure~5 of \cite{jayathilaka2024two} and its oriented form. Nodes 1 and 3 are flipped and the stimulus becomes an inhibition. Only the output $x_5$ is compared.}
% \label{fig:orientpath}
% \end{figure}

%Simulation details for pathways.

To test whether canonicalisation carries over to three-form pathways, we compared the output of each pathway with that of its oriented form. We used the $15$ distinct linear pathways of length five that need at least one flip, as in Figure~6 of \cite{jayathilaka2024two}. By the orientation rule of \cite{jayathilaka2024two}, node $k$ is flipped if an odd number of the edges from node $k$ to the output are inhibitions, and the stimulus changes type when node~1 is flipped. The output node is never flipped, so its state $\tilde\chi_5$ can be compared directly (Figure~\ref{fig:orientpath}). Five models were compared: C2 (with $\alpha=\alpha_2$, $\beta=\beta_2$), C3, the NRA (every C3 node replaced by its fitted two-form node), R2 and R3. For every edge independently we drew $\alpha_1,\alpha_2\sim U(0.5,2)$ and $\beta_1,\beta_2$ uniformly from $\{2,5,10,20\}$, and the same $150$ parameter sets were used for every $\phi$, model and pathway. With $\chi_5$ and $\tilde\chi_5$ the outputs of the original and oriented pathways and $\langle\cdot\rangle$ the average over parameter sets, we computed

\begin{align}
\delta_{\rm ss}&=\big\langle\chi_5(\infty)-\tilde\chi_5(\infty)\big\rangle,\qquad\text{stimulus }\chi_0=0.5, \label{eq:dss}\\
\delta_{100}&=\big\langle\chi_5(100)-\tilde\chi_5(100)\big\rangle,\qquad\text{stimulus }\chi_0=1,\ \text{all nodes starting at }\chi=0 ,\label{eq:d100}
\end{align}

for $\phi=-0.95,-0.85,\dots,0.95$; $\phi=0$ is not on this grid, so the values closest to neutral bias are those at $\phi=\pm0.05$. Because the pathway is feed-forward and each node has a unique resting state, $\chi_5(\infty)$ is the composition of the node maps $y\mapsto2A(y)-1$, with each node receiving $\pm$ the state of the node upstream according to its incoming edge, so $\delta_{\rm ss}$ needs no time integration. For $\delta_{100}$, all nodes start at $\chi=0$ ($\bar{\bar{x}}=\tfrac12$, with $x=\bar{x}=\tfrac14$ for three-form nodes), as in \cite{jayathilaka2024two}, and the full pathway equations were integrated to $t=100$ by the classical fourth-order Runge--Kutta method with step $0.05$. The NRA uses Method 1 for $\delta_{\rm ss}$ and Method 2 for $\delta_{100}$, with fits computed once for each of the sixteen saturation pairs at each $\phi$.

Two measures are needed because with a full stimulus the steady-state error vanishes identically. With $\chi_0=1$, every catalytic node in a feed-forward pathway is driven by $y=\pm1$, where $M=0$ or $P=0$, so it rests exactly at $\chi=\pm1$ whatever its type and parameters. For the pathway of Figure~\ref{fig:orientpath} at $\phi=0.8$, for example, the error is large at $t=100$ but tends to zero as $t\to\infty$. The errors at full stimulus reported in Figure~6 of \cite{jayathilaka2024two} therefore measure differences in response time, not in steady states. The steady-state measure $\delta_{\rm ss}$ uses a partial stimulus to test the steady states, and the transient measure $\delta_{100}$ reproduces the earlier test.

\begin{figure}[t]
\centering
\includegraphics[width=\textwidth]{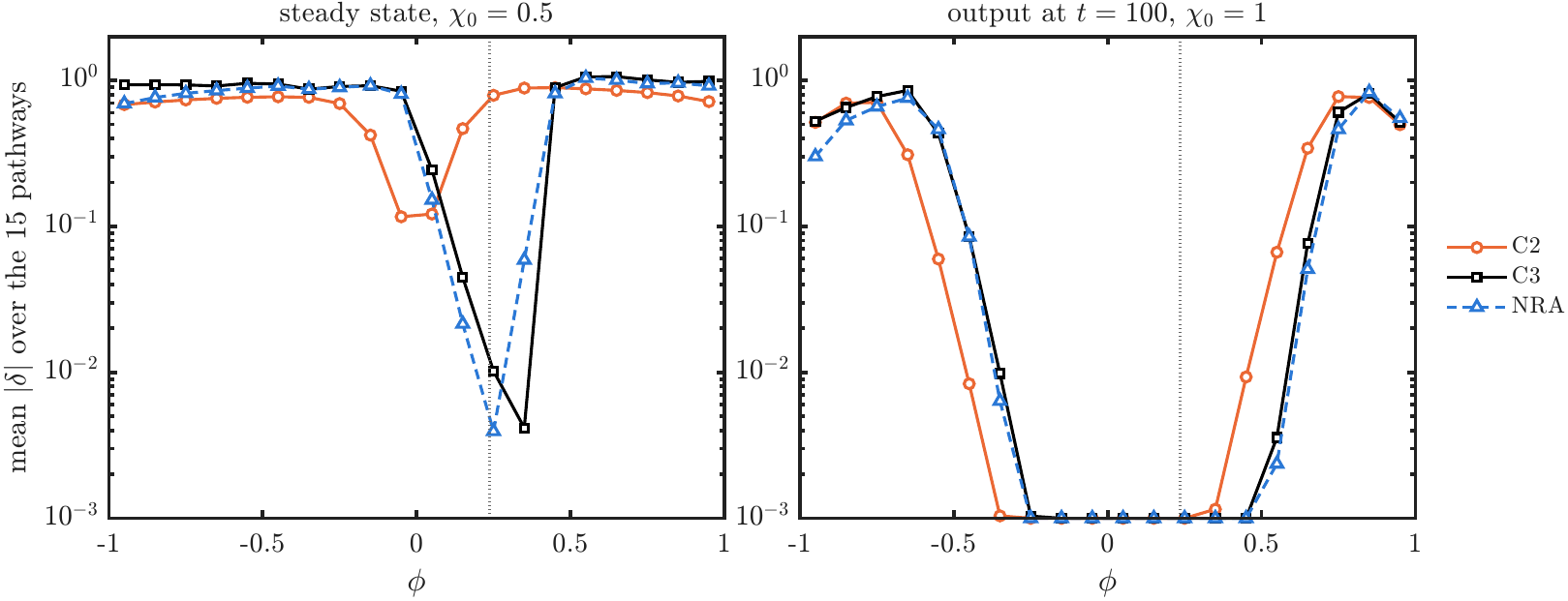}
\caption{Mean $|\delta|$ over the $15$ pathways against $\phi$ for the catalytic models C2, C3 and the NRA ($150$ parameter sets; $\phi=-0.95,\dots,0.95$ in steps of $0.1$), on a logarithmic scale; values below $10^{-3}$ are drawn at $10^{-3}$. Left: steady-state measure \eqref{eq:dss}, $\chi_0=0.5$. Right: transient measure \eqref{eq:d100}, $\chi_0=1$. Dotted line: $\phi=\sqrt5-2$ \eqref{eq:golden}.}
\label{fig:canonsum}
\end{figure}

Under the steady-state measure, three-form pathways are orientable not near $\phi=0$, as two-form pathways are, but near $\phi\approx\sqrt5-2$. Figure~\ref{fig:canonsum} (left) shows the mean error $|\delta_{\rm ss}|$ over the $15$ pathways on a logarithmic scale. The C2 error is smallest in a narrow band around $\phi=0$, where \cite{jayathilaka2024two} predicts it to vanish. The C3 error is large there and falls below $0.05$ only for $0.15\le\phi\le0.35$, a range centered near $\sqrt5-2$ (dotted line). This is the intrinsic negative bias of the intermediate form \eqref{eq:mirror}, seen at the pathway level: a positive nominal bias is needed to offset it.

The NRA reproduces this shift, and it is accurate where its fitted bias is close to zero. Its mean error follows the C3 error over the whole range of $\phi$ and is smallest in the same range, although that range ends one grid step earlier. Across this range the mean fitted bias $\phi'$ runs from $-0.08$ to $0.13$. To leading order, therefore, the canonicalisation theory of two-form pathways extends to three-form pathways once the nominal bias $\phi$ is replaced by the fitted bias $\phi'$ (Method 1, Section~\ref{sec:closure}).

Under the transient measure the same shift appears, but it is much smaller. Figure~\ref{fig:canonsum} (right) shows that the low-error ranges are much wider than at steady state: the mean error is below $0.01$ for $-0.45\le\phi\le0.45$ for C2 and for $-0.35\le\phi\le0.55$ for C3 and the NRA, a shift of one grid step. The shift is small because the full stimulus drives every node towards a saturated state, where the intermediate form is almost empty and a three-form node behaves almost like a two-form node. Outside these ranges the two models differ strongly, C3 being worse at negative bias and C2 at positive bias.

Figures~\ref{fig:canonss} and~\ref{fig:canonT} resolve these means into the $15$ individual pathways for the catalytic models, and Figures~\ref{fig:canonss_nra}--\ref{fig:canonT_relax} in Appendix~\ref{app:suppfigs} do the same for the NRA and relaxation models, where each figure is also described in detail. The panels follow the arrangement of Figure~6 of \cite{jayathilaka2024two}: pathways are grouped by the number of internal nodes flipped (one, two, three, four), and within each group, pathways whose flips lie further upstream come first. Above each panel, the top row shows the pathway and the second row its oriented form, with flipped nodes drawn hollow and the stimulus red (activation) or blue (inhibition). An error of $0$ means that the original and oriented pathways give the same output, and $\pm2$ means that they settle at opposite extremes.

The two-form pathways reproduce the four properties of orientation errors identified in \cite{jayathilaka2024two}: (i) orientation is accurate near $\phi=0$; (ii) it remains accurate at negative bias when the stimulus changes type on orientation, and at positive bias otherwise; (iii) the accurate range ends at a critical bias, beyond which the error grows rapidly, in the worst cases to $\pm2$; and (iv) the critical bias lies closer to $\phi=0$, and the worst errors are larger, the more nodes are flipped and the further downstream they lie. Under the transient measure all four properties are visible in Figure~\ref{fig:canonT}; for example, pathways whose stimulus changes type remain accurate for all negative $\phi$, while the pathways with three or four flips fail on both sides. Under the steady-state measure (Figure~\ref{fig:canonss}) the C2 errors change sign at $\phi=0$ in every pathway, as Theorem~2 of \cite{jayathilaka2024two} requires, but the accurate ranges are much narrower, and property (iv) is more pronounced: already at $\phi=\pm0.05$ the error roughly doubles from the one-flip to the three- and four-flip pathways.

Three-form pathways retain the four properties, but with a shifted center. Near $\phi=0$, where the two-form theory predicts exact agreement, C3 is far from accurate; in three of the one-flip pathways (A--A--I--I, A--I--I--A and I--I--A--A) the error is a narrow spike there and negligible elsewhere. Instead, every one of the $15$ pathways is accurate at $\phi\approx0.25$, close to the single-node optimum $\sqrt5-2$ \eqref{eq:golden}. The asymmetry of property (ii) and the narrowing of property (iv) persist about this center: the accurate range shrinks as the number of flips grows, but in every pathway it still contains $\phi\approx0.25$.

Beyond the critical bias, three-form pathways fail more abruptly and more completely than two-form pathways. Each C3 curve resembles the corresponding C2 curve shifted towards positive bias and made steeper, and in every pathway with two or more flips the error approaches the extreme value $2$. The NRA pathways follow the C3 curves in every panel (Supplementary Figure~\ref{fig:canonss_nra}), with accurate ranges that end one grid step earlier and slightly smaller largest errors, consistent with replacing $\phi$ by the fitted bias $\phi'<\phi$.

Under the transient measure the individual three-form pathways differ from the two-form pathways only by a one-step shift. In Figure~\ref{fig:canonT} and Supplementary Figure~\ref{fig:canonT_nra}, the C3 and NRA pathways show the same pattern as C2, with the edges of the accurate ranges moved by $0.1$ towards positive bias, for the reason given above: a full stimulus leaves the intermediate form almost empty.

\subsubsection{Relaxation pathways}

\begin{figure}[t]
\centering
\includegraphics[width=\textwidth]{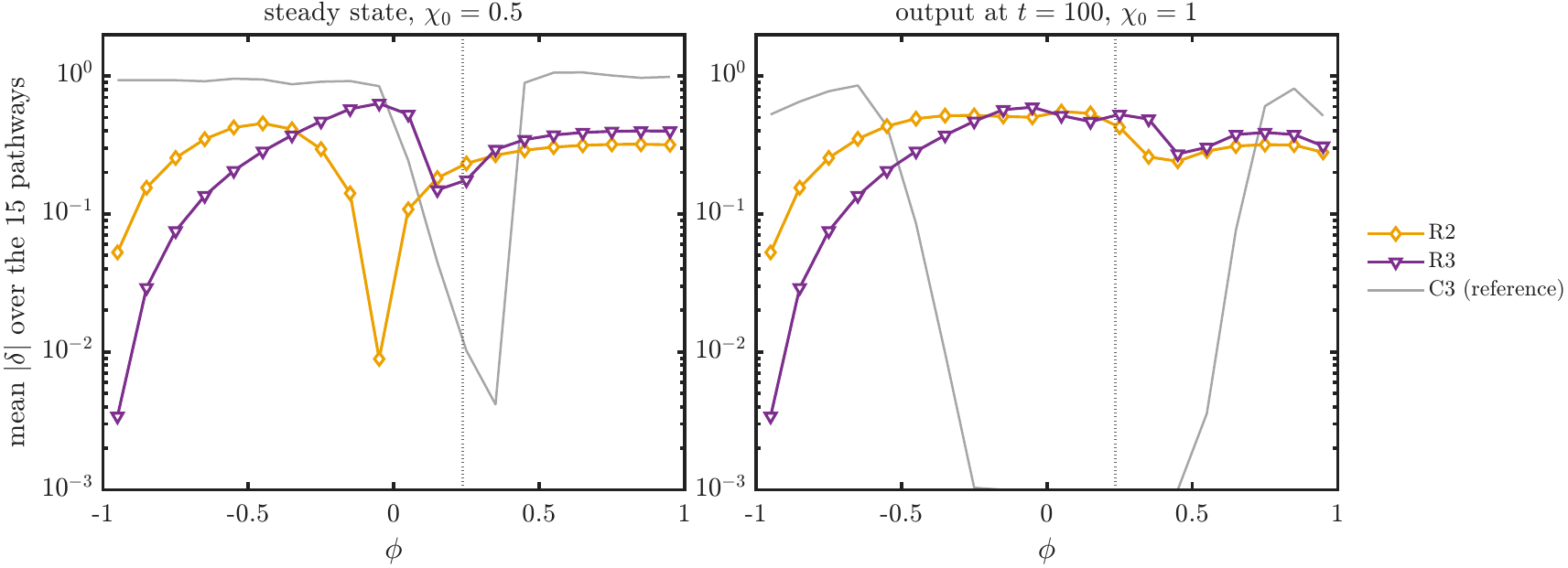}
\caption{Mean orientation error over the $15$ pathways against the bias $\phi$ for the relaxation models R2 (gold) and R3 (purple), with the catalytic three-form model C3 (grey) for reference ($150$ parameter sets; $\phi=-0.95,\dots,0.95$ in steps of $0.1$). The vertical axis is logarithmic, and values below $10^{-3}$ are drawn at $10^{-3}$. Left: steady-state measure $|\delta_{\rm ss}|$ \eqref{eq:dss}, with stimulus $\chi_0=0.5$. Right: transient measure $|\delta_{100}|$ \eqref{eq:d100}, with $\chi_0=1$ and all nodes starting at $\chi=0$. Dotted line: $\phi=\sqrt5-2$ \eqref{eq:golden}. Neither relaxation model is orientable at any bias. At steady state the R2 error is smallest near $\phi=0$, whereas the R3 error is largest there and smallest near $\phi=0.15$--$0.25$, reflecting the negative bias of the intermediate form; both lie below C3 at negative bias, where relaxation pathways switch off in both forms. Under the transient measure both relaxation models keep errors of $0.3$--$0.6$ for $-0.35\le\phi\le0.35$, where C3 is essentially exact.}
\label{fig:canonsum_relax}
\end{figure}

\begin{figure}[p]
\centering
\includegraphics[width=\textwidth]{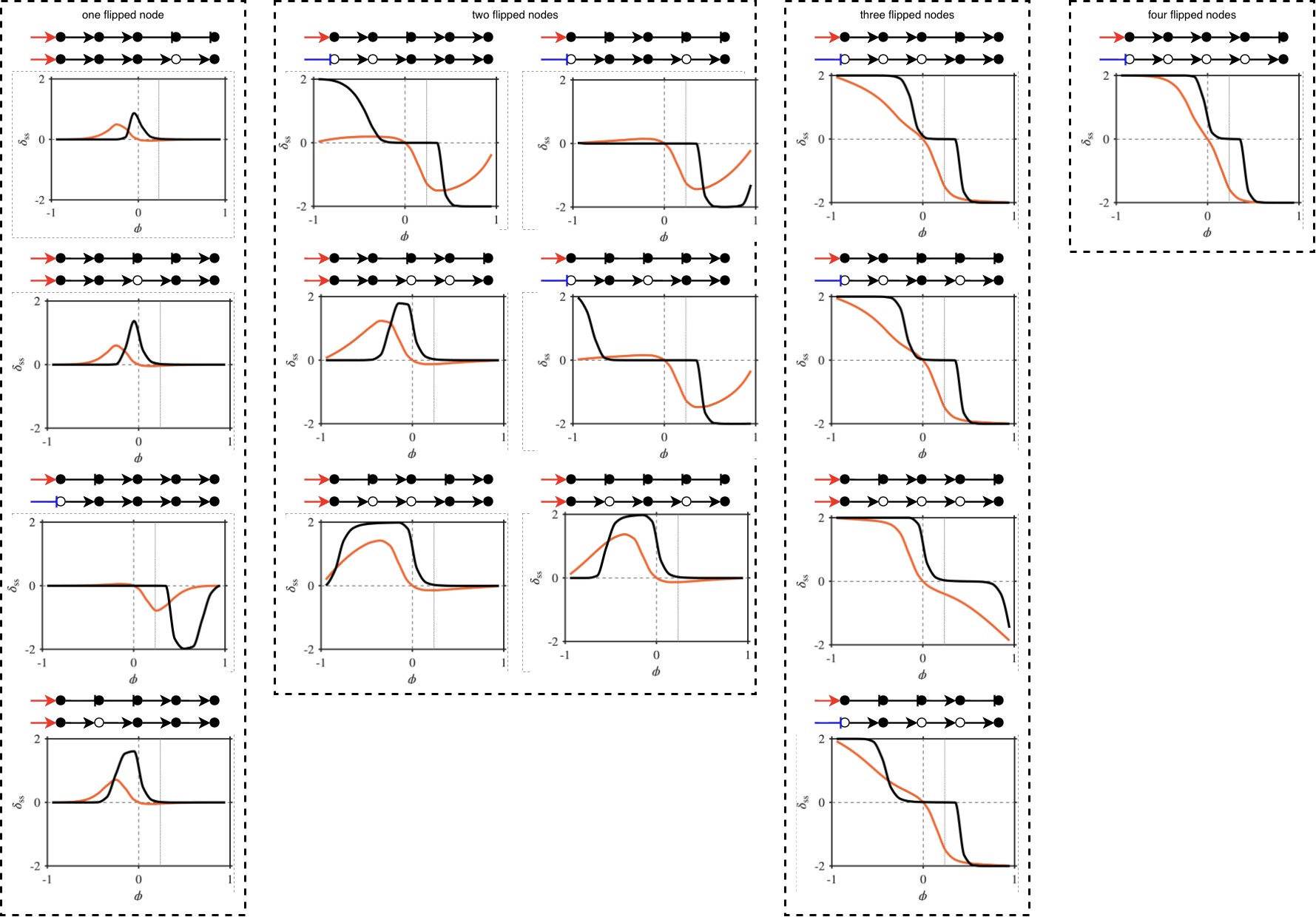}
\caption{Steady-state orientation error $\delta_{\rm ss}$ \eqref{eq:dss} of the $15$ pathways of length $N=5$ for the catalytic two-form model C2 (orange) and three-form model C3 (black) ($\chi_0=0.5$; $150$ parameter sets). Each chart plots $\delta_{\rm ss}$ against the bias $\phi$; above each chart are the pathway (top) and its oriented form (bottom), with flipped nodes hollow and the stimulus red (activation) or blue (inhibition). The columns separate the number of flipped nodes in the orienting process (one, two, three and four), and each column is ordered from top to bottom from more upstream to more downstream flips, as in Figure~6 of \cite{jayathilaka2024two}. Dotted line: $\phi=\sqrt5-2$.}
\label{fig:canonss}
\end{figure}

\begin{figure}[p]
\centering
\includegraphics[width=\textwidth]{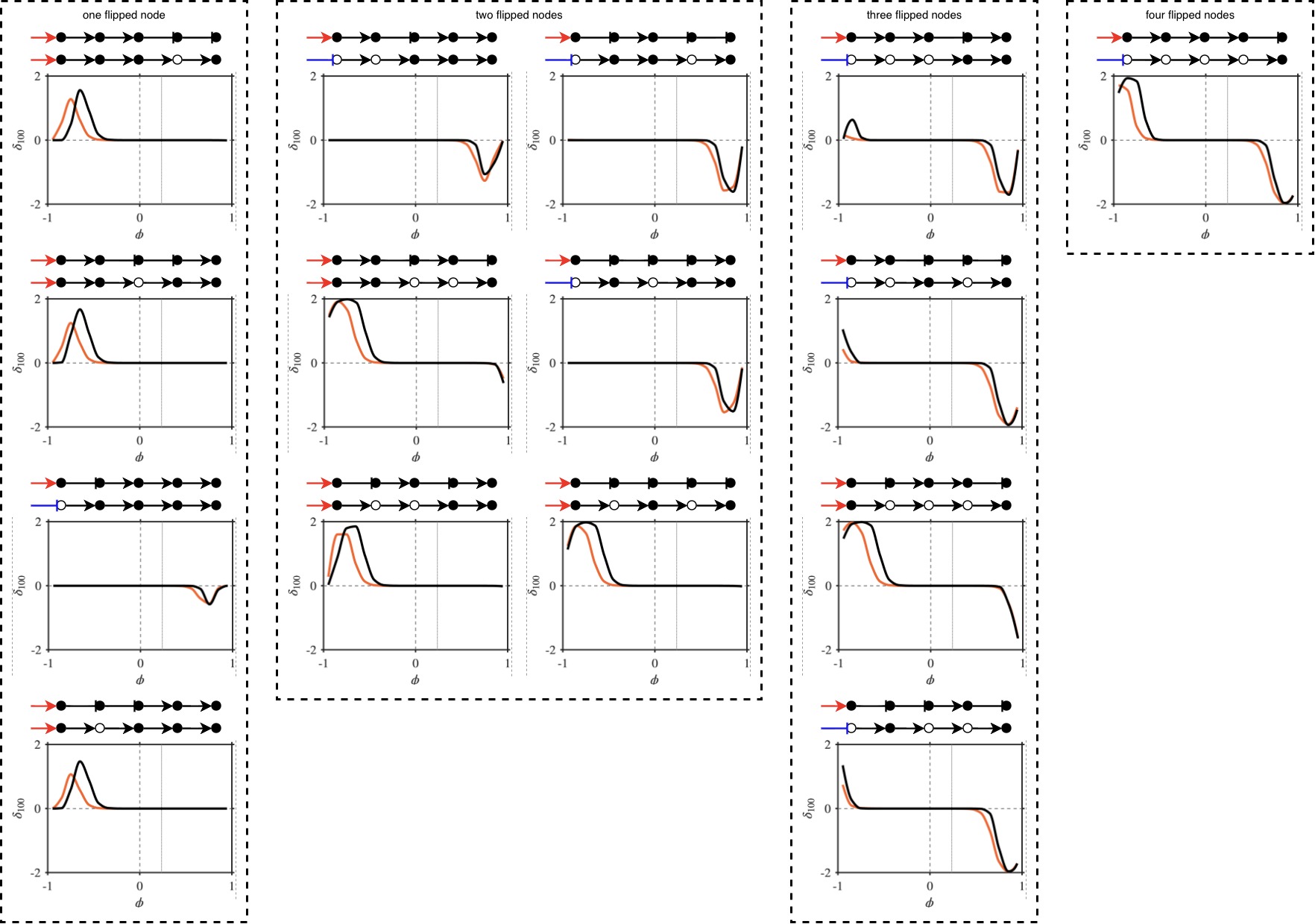}
\caption{Transient orientation error $\delta_{100}$ \eqref{eq:d100}, the measure used in \cite{jayathilaka2024two}, for C2 (orange) and C3 (black) ($\chi_0=1$, all nodes starting at $\chi=0$). The chart arrangement is the same as that of Figure~\ref{fig:canonss}.}
\label{fig:canonT}
\end{figure}

Relaxation pathways are not orientable at any bias. Neither R2 nor R3 is exactly orientable even at $\phi=0$, because the relaxation rate does not depend on $y$, so replacing $y$ by $-y$ no longer exchanges the two drives; moreover, relaxation nodes never reach $\chi=\pm1$. Under the steady-state measure (Figure~\ref{fig:canonsum_relax}, left) the R2 error is smallest near neutral bias, while the R3 error is largest there and smallest near $\phi=0.15$--$0.25$, again reflecting the negative bias of the intermediate form. At negative bias both are much smaller than the C3 error, but part of this advantage is trivial: as $\phi\to-1$, relaxation pathways switch off in both forms, so the two outputs agree. Under the transient measure (right panel) the order reverses: near neutral bias C3 is essentially exact, whereas both relaxation models retain errors of order $0.3$--$0.6$ because their outputs differ at steady state. These results depend on the choice of relaxation rate in \eqref{eq:gamma}.

In the individual relaxation pathways the errors have no critical bias. They vary smoothly with $\phi$ and never reach $\pm2$ (Supplementary Figures~\ref{fig:canonss_relax} and~\ref{fig:canonT_relax}). Some one-flip pathways (A--I--I--A, I--A--A--A and I--I--A--A) are accurate over most of the bias range, but for four of the five pathways with three or four flips the error is small only at extreme bias, where both outputs are switched off. In every pathway the largest R3 error exceeds the largest R2 error, and in most pathways the R3 error peaks at a more positive bias.

\subsection{Wave propagation in three-form pathways}\label{sec:res_waves}

Following \cite{jayathilaka2024wave}, we consider uniform pathways of activating edges in which node $i$ is a tier $(x_i,\bar{x}_i,\bar{\bar{x}}_i)$ whose state $\chi_{i}=2\bar{\bar{x}}_i-1$ drives node $i+1$ through \eqref{eq:coupling}.

\subsubsection{The tier is exactly linear in its input}\label{sec:linearity}

The continuum reduction of \cite{jayathilaka2024wave} rests on the edge law being linear in the upstream state. Let $z:=(\bar{x},\bar{\bar{x}})$ and let $G(z,y)$ denote the right-hand side of the $(\bar{x},\bar{\bar{x}})$-equations of \eqref{eq:tier}. Every flux in \eqref{eq:flux1}--\eqref{eq:flux2} carries exactly one factor $P$ or $M$, both affine in $y$, so
\begin{equation}\label{eq:affine}
G(z,y)=G_0(z)+y\,G_1(z),\qquad G_1:=\frac{\partial G}{\partial y},
\end{equation}
exactly. The $\bar{\bar{x}}$-component of $G_1$ is
\begin{equation}\label{eq:G1}
\frac{\alpha_2\beta_2}{8}\Big[(1+\phi)\,m_2(\bar{x})+(1-\phi)\,m_2(\bar{\bar{x}})\Big]>0 ,
\end{equation}
and the $\bar{x}$-component is $\tfrac{\alpha_1\beta_1}{8}[(1+\phi)m_1(x)+(1-\phi)m_1(\bar{x})]$ minus \eqref{eq:G1}. Hence $G(z_i,y_{i-1})=G(z_i,y_i)+G_1(z_i)(y_{i-1}-y_i)$ without truncation, and the pathway obeys
\begin{equation}\label{eq:pathexact}
\frac{\dd z_i}{\dd t}=G(z_i,y_i)+G_1(z_i)\,(y_{i-1}-y_i),
\end{equation}
the three-form counterpart of Eq.~(15) of \cite{jayathilaka2024wave}. Treating $i$ as continuous, writing $a=\bar{\bar{x}}$ and expanding $a_{i-1}=a-\partial_ia+\tfrac12\partial_{ii}a-\cdots$ gives
\begin{equation}\label{eq:continuum}
\partial_tz=G(z,2a-1)-2\,G_1(z)\,\partial_ia+G_1(z)\,\partial_{ii}a+O(\partial^3),
\end{equation}
a two-component reaction--advection--diffusion system in which transport acts only through the active form. The nonlinearity in $y$ of the closed node \eqref{eq:closed} is therefore created by the closure, not by the tier, and the continuum reduction of \cite{jayathilaka2024wave} carries over exactly at the cost of a second state component per node.

\subsubsection{Uniform steady states and the bistable window}\label{sec:uniform}

A uniform state has every node at the same active fraction $a$, so with $A(y)$ as in Section~\ref{sec:rest},
\begin{equation}\label{eq:uniform}
a=A(2a-1),\qquad h(a):=A(2a-1)-a .
\end{equation}
Since $A(1)=1$ ($M=0$) and $A(-1)=0$ ($P=0$), the fully active and fully inactive pathways are always uniform states. A uniform state is stable for the uniform dynamics when $h$ changes sign from positive to negative across it; since $h'(a)=2A'(2a-1)-1$, the end states are stable when $2A'(-1)<1$ and $2A'(1)<1$, respectively.

\emph{two-form node.} Near $y=-1$, $P$ is small, $M\approx2(1-\phi)$, $m(X)\approx1/\beta$ and $m(\bar{\bar{x}})\approx\bar{\bar{x}}/(\beta-1)$, so $A(y)\approx\frac{\beta-1}{\beta}\frac{(1+\phi)(1+y)}{2(1-\phi)}$ and $2A'(-1)<1$ exactly when $\phi<1/B$, $B=2\beta-1$. By symmetry the active state is stable when $\phi>-1/B$, recovering Eq.~(4) of \cite{jayathilaka2024wave}.

\begin{figure}[t]
\centering
% \tierdiagram{$\propto(1+y)$}{$\propto M\,\bar{x}$}{$\propto(1+y)\,\bar{x}$}{$\propto M\,\bar{\bar{x}}$}{$x\approx1$, \quad $\bar{x}^*=O(1+y)$}{$\bar{\bar{x}}^*=O\big((1+y)^2\big)$ \;\eqref{eq:quadonset}}{}
\includegraphics[width=0.85\textwidth]{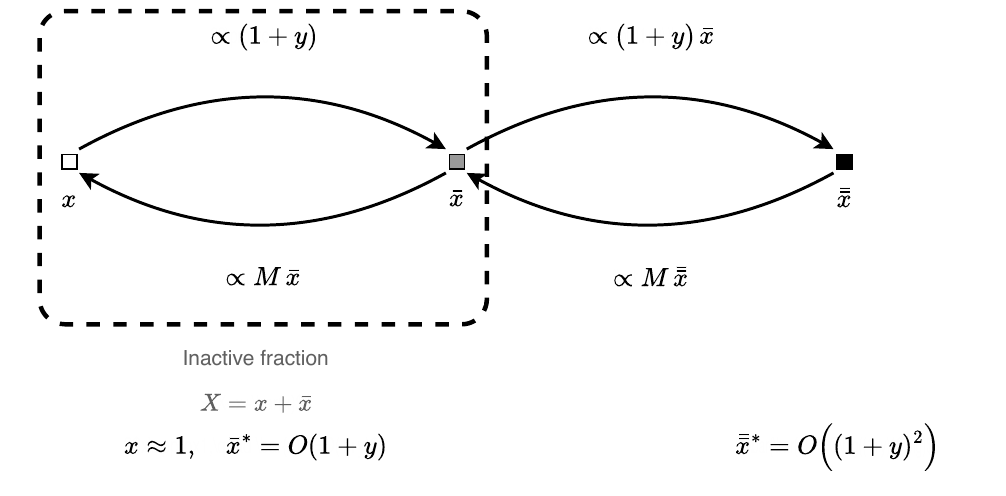}
\caption{Why the inactive state of a three-form pathway is protected. With the upstream node nearly off ($1+y$ small), each forward arrow carries one factor $1+y$, and the active form is two such factors away. A two-form node has only one forward arrow, so its response is linear in $1+y$.}
\label{fig:quad}
\end{figure}

\emph{Three-form tier near the inactive state.} With $1+y$ small, $x\approx1$ and $\bar{x},\bar{\bar{x}}$ small, the two balances of \eqref{eq:rest} give
\begin{equation}\label{eq:quadonset}
\bar{x}^*\approx\frac{\beta_1-1}{\beta_1}\,\frac PM,\qquad
\bar{\bar{x}}^*\approx\frac PM\,\bar{x}^*=\frac{\beta_1-1}{\beta_1}\Big(\frac{(1+\phi)(1+y)}{2(1-\phi)}\Big)^{2}.
\end{equation}
Each step contributes one factor $1+y$ (Figure~\ref{fig:quad}), so $A(y)=O\big((1+y)^2\big)$ and $A'(-1)=0$.

\emph{Three-form tier near the active state.} With $1-y$ small, $\bar{\bar{x}}\approx1$ and $x,\bar{x}$ small, the step-2 balance gives $\bar{x}^*\approx\frac{\beta_2-1}{\beta_2}\frac MP$ and the step-1 balance $x^*\approx\frac MP\bar{x}^*=O\big((1-y)^2\big)$, so
\begin{equation}\label{eq:activeonset}
1-A(y)\approx\frac{\beta_2-1}{\beta_2}\,\frac{(1-\phi)(1-y)}{2(1+\phi)},\qquad
2A'(1)=\frac{(\beta_2-1)(1-\phi)}{\beta_2(1+\phi)} .
\end{equation}

These two expansions determine the bistable window of a uniform pathway of catalytic tiers. By \eqref{eq:quadonset}, $h'(0)=2A'(-1)-1=-1<0$ for every $\phi<1$, so the inactive uniform state is always stable. By \eqref{eq:activeonset}, $h'(1)<0$ exactly when $(\beta_2-1)(1-\phi)<\beta_2(1+\phi)$, that is, when $\phi>-1/B_2$ with $B_2:=2\beta_2-1$. The pathway is therefore bistable for
\begin{equation}\label{eq:window}
-\frac1{B_2}<\phi<1,\qquad\text{compared with}\qquad -\frac1B<\phi<\frac1B\quad\text{for two-form pathways \cite{jayathilaka2024wave}.}
\end{equation}
The stability of the inactive state also holds for the full two-variable uniform dynamics, not only for the scalar function $h$. At $(\bar{x},\bar{\bar{x}})=(0,0)$ the forward flux of step~2 is quadratic, since it carries both $P\propto\bar{\bar{x}}$ and $m_2(\bar{x})\propto\bar{x}$. Hence $\partial\dot{\bar{\bar{x}}}/\partial\bar{x}=0$ there, the Jacobian is triangular, and its eigenvalues, $-\frac{\alpha_1\beta_1}{8}\frac{2(1-\phi)}{K_1}$ and $-\frac{\alpha_2\beta_2}{8}\frac{2(1-\phi)}{K_2}$, are both negative.

A three-form pathway thus has no Region~3, the regime of \cite{jayathilaka2024wave} in which the inactive pathway activates spontaneously: however positive the bias, a three-form pathway at rest stays at rest until stimulated. The reduced activation flux of the closed node does not narrow the bistable window; the lower boundary is unchanged at $-1/B_2$ and the upper boundary moves from $1/B$ to $1$.

\emph{Relaxation models.} For R2 near $y=-1$, the balance $\tfrac{\alpha\beta}{8}P\,m(X)=\gamma\bar{\bar{x}}$ with $m(1)=1/\beta$ gives $A(y)\approx(1+\phi)(1+y)/(1-\phi)$ and $h'(0)=2(1+\phi)/(1-\phi)-1$, so the inactive state is stable only for $\phi<-1/3$, for every $\beta$, and the active branch is born at the same point: R2 is never bistable. R3 has the quadratic onset and stable inactive state of C3, and its active branch appears through a saddle-node bifurcation.

\begin{figure}[t]
\centering
\includegraphics[width=\textwidth]{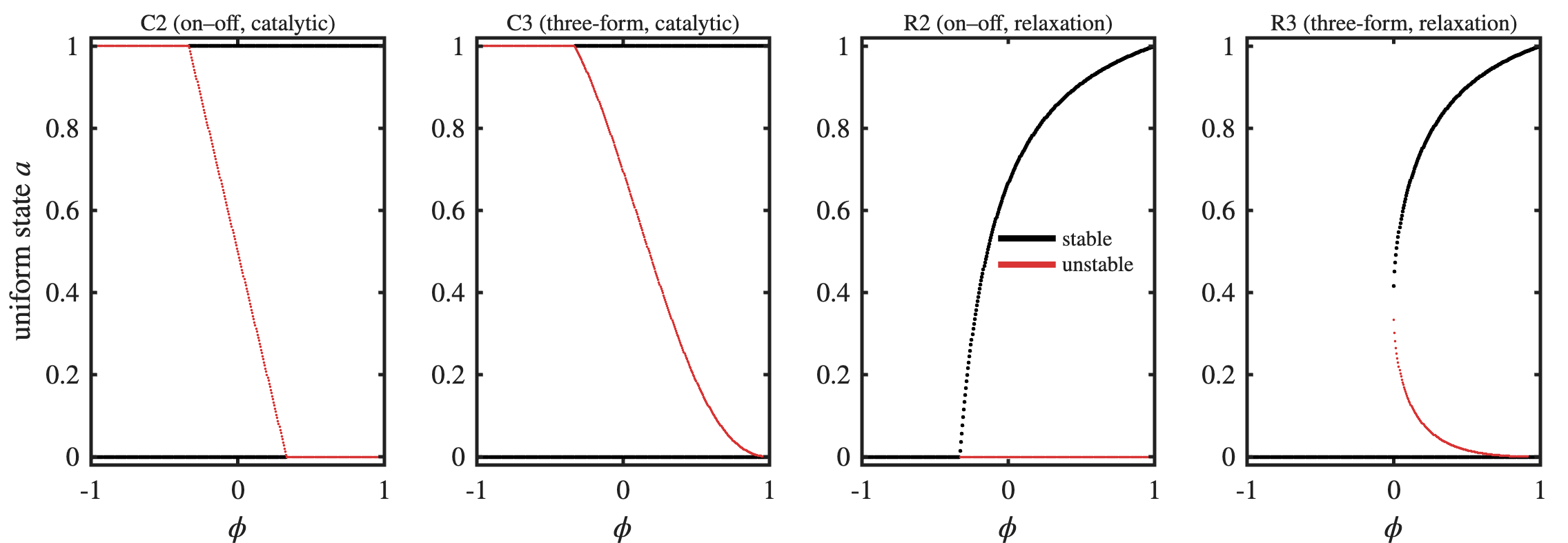}
\caption{Uniform steady states \eqref{eq:uniform} against $\phi$ for $\beta_1=\beta_2=2$ ($B=3$) for the four models (experiment E8), the analogue of ~1 of \cite{jayathilaka2024wave}; stable states in black, unstable states in red. C2 reproduces \cite{jayathilaka2024wave}; C3 keeps a stable inactive state up to $\phi=1$ and loses the active state at $-1/B$; R2 has a transcritical bifurcation at $\phi=-1/3$ and no bistability; R3 becomes bistable through a saddle-node bifurcation near $\phi=0$.}
\label{fig:uniform}
\end{figure}

Experiment E8 (Figure~\ref{fig:uniform}) confirms these results for $\beta=2$ ($B=3$). C2 is bistable for $|\phi|<0.330\approx1/3$, as in \cite{jayathilaka2024wave}. C3 has a stable inactive state up to $\phi=0.99$ (the largest value computed) and loses its active state at $\phi\approx-0.330=-1/B_2$. R2 has a stable inactive state up to $\phi\approx-0.335$, where it exchanges stability with the active branch in a transcritical bifurcation, with no bistable range. R3 becomes bistable through a saddle-node bifurcation at $\phi\approx0.00$.

\subsubsection{Travelling activation fronts}\label{sec:res_speeds}

To test whether the wider bistable window \eqref{eq:window} carries travelling fronts, we followed the protocol of Section~2.4 of \cite{jayathilaka2024wave}. A uniform pathway of $N=100$ nodes was started fully inactive (two-form nodes at $\bar{\bar{x}}=0$, three-form nodes at $x=1$), with every edge an activation and node~1 receiving $\chi_0=1$. Node $i$ was considered switched on when $\bar{\bar{x}}_i$ first reached half of the active uniform state, with crossing times found by linear interpolation between time steps. The speed $c$ (nodes per unit time) is the reciprocal slope of the least-squares line through the crossing times of nodes $30$--$70$, which avoids boundary effects at both ends. We integrated the equations using the fourth-order Runge--Kutta method with step $0.05$ ($0.02$ when $\alpha_1=10\alpha_2$) until node $71$ switched on or $t=4000$; halving the step changed C3 speeds by less than $0.01\%$. Parameters were $\alpha_2=1$, $\beta_1=\beta_2=\beta\in\{1.25,2,5.5\}$ ($B=2\beta-1=1.5,3,10$) and $\phi=-0.95,-0.90,\dots,0.95$, for six pathways: C2 ($\alpha=\alpha_2$, $\beta=\beta_2$); C3 with $\alpha_1=\alpha_2$ and with $\alpha_1=10\alpha_2$; the NRA pathway with each node fitted by Method 2; R3 with $\alpha_1=\alpha_2$; and R2.

\begin{figure}[ht]
\centering
\includegraphics[width=\textwidth]{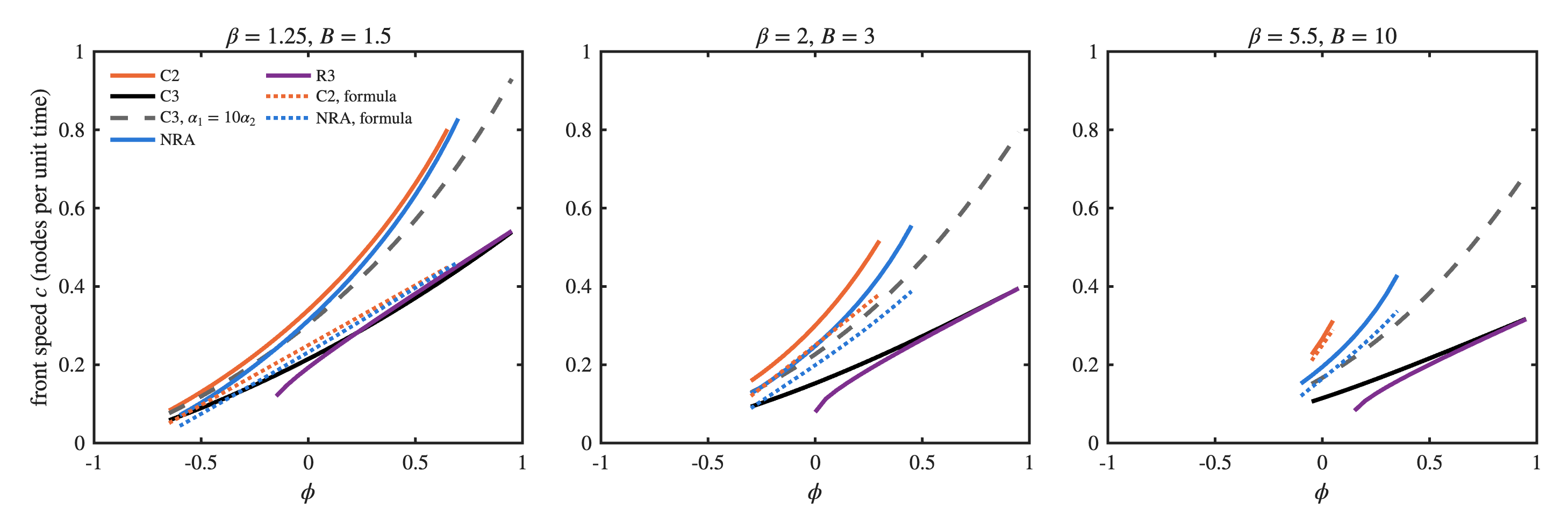}
\caption{Front speed against $\phi$ for $B=1.5$, $3$ and $10$ ($N=100$, stimulus $\chi_0=1$, speed extracted from nodes $30$--$70$): C2 within its bistable window, with the analytical closed form (dotted); C3 with $\alpha_1=\alpha_2$ (solid) and $\alpha_1=10\alpha_2$ (dashed); the NRA (Method 2) within its bistable range; and R3. R2 fronts are pulled, with speed \eqref{eq:pulled}, and are omitted.}
\label{fig:speeds}
\end{figure}

\emph{Catalytic pathways.} Figure~\ref{fig:speeds} shows the resulting speeds. Three-form pathways support travelling fronts throughout the window \eqref{eq:window}, including the range $\phi>1/B$ in which two-form pathways have no bistable fronts. C3 fronts were found for $-0.65\le\phi\le0.95$, $-0.30\le\phi\le0.95$ and $-0.05\le\phi\le0.95$ for $B=1.5$, $3$ and $10$, that is, at every grid point inside $(-1/B_2,1)$. Within these ranges the transit times between successive nodes $30$--$70$ were constant to a relative standard deviation below $10^{-5}$, so the fronts move at constant speed. Three-form fronts are, however, slower than two-form fronts with the same second-step parameters: at $\phi=0.05$ with $\alpha_1=\alpha_2$, the C3 speed is $0.63$, $0.50$ and $0.40$ times the C2 speed for $B=1.5$, $3$ and $10$ (for example $0.164$ against $0.330$ for $B=3$), because each node must first fill its intermediate form before the front can advance.

Near neutral bias the NRA carries the wave theory of \cite{jayathilaka2024wave} over to three-form pathways. With $\beta=2$, the speed of the NRA pathway agrees with that of the C3 pathway with a fast first step ($\alpha_1=10\alpha_2$) to within $4.5\%$ at $\phi=-0.15$, $11\%$ at $\phi=0.05$, $17\%$ at $\phi=0.25$ and $27\%$ at $\phi=0.45$; the remaining difference is the time each node still spends filling its intermediate form at this finite rate. At larger bias the fitted node satisfies $\phi'>1/B'$, with $B'=2\beta'-1$, and so loses bistability, and the two-form description fails. The closed-form estimate \eqref{eq:speedII} of \cite{jayathilaka2024wave}, evaluated at the fitted parameters, is accurate for strong saturation ($0.187$ against $0.183$ for C3 with $\alpha_1=10\alpha_2$ at $\phi=0.05$ and $B=10$) but underestimates the speed as saturation weakens ($0.218$ against $0.246$ at $B=3$, and $0.248$ against $0.326$ at $B=1.5$).

\emph{Relaxation pathways.} The relaxation tier R3 behaves like C3. It supports fronts once it is bistable, from $\phi=-0.15$, $0.00$ and $0.15$ for $B=1.5$, $3$ and $10$, and its speed approaches that of C3 with $\alpha_1=\alpha_2$ as $\phi\to1$ (within $0.5\%$ at $\phi=0.95$). The two-form relaxation node R2 is different. It is never bistable (Section~\ref{sec:uniform}), so a front cannot connect two stable uniform states as in the cases above. Instead, an activation front invades the inactive state where that state is unstable; such a front is \emph{pulled} \cite{vanSaarloos2003}, meaning that its speed is set by the growth of small perturbations ahead of it rather than by the full nonlinear dynamics. Its speed can therefore be predicted from the linearisation of R2 about the inactive state, as follows.

Linearising R2 about $a=\bar{\bar{x}}=0$, with $X\approx1$, $m(X)\approx1/\beta$ and $1+\chi_{i-1}=2a_{i-1}$, gives
\[
\frac{\dd a_i}{\dd t}=k_1\,a_{i-1}-k_0\,a_i,\qquad k_1:=\frac{\alpha(1+\phi)}{4},\quad k_0:=\gamma=\frac{\alpha(1-\phi)}{8}.
\]
A leading edge $a_i\propto e^{\lambda(ct-i)}$, $\lambda>0$, gives $c(\lambda)=(k_1e^{\lambda}-k_0)/\lambda$, and pulled fronts select the minimum speed \cite{vanSaarloos2003}
\begin{equation}\label{eq:pulled}
c^*=\min_{\lambda>0}\frac{\tfrac\alpha4(1+\phi)e^{\lambda}-\tfrac\alpha8(1-\phi)}{\lambda},
\end{equation}
independently of $\beta$. The R2 speeds measured with the protocol above lie $3$--$4\%$ below $c^*$ for $\phi\ge-0.05$, about $7\%$ below at $\phi=-0.25$ and $10$--$12\%$ below at $\phi=-0.30$, near the transcritical point. This is consistent with the known slow convergence of pulled fronts to their asymptotic speed, which is slowest near marginal stability \cite{vanSaarloos2003}. Because R2 fronts are governed by \eqref{eq:pulled} rather than by bistability, they are omitted from Figure~\ref{fig:speeds}.

\section{Discussion}\label{sec:discussion}
%==================================================================

We investigated when a signalling tier with multiple sequential modification steps can be reduced to a single activity variable, and which network-level predictions are preserved when such a reduction is only approximate. Two messages emerge. First, many network-level behaviours are retained after recalibrating the effective parameters of a two-form surrogate. Second, a three-form tier has two qualitative signatures that cannot be eliminated by recalibration: its effective bias depends on the input, and its response to weak upstream drive is quadratic (rather than linear).

\subsection{What carries over from two-form pathways}

For both two-form and three-form nodes the resting state is unique and independent of the step timescales (Section~\ref{sec:rest}). In the mass-action limit a three-form tier is exactly reducible to a two-form node, but only with an input-dependent effective bias $\phi_\eff(y)<\phi$ and a slower effective timescale (Equation~\eqref{eq:phieff}). Away from mass action (finite saturation), the best calibrated two-form surrogate consistently requires a reduced bias and saturation, with a rate $\alpha'$ up to $\sim10\%$ smaller than $\alpha_2$ (Section~\ref{sec:res_bestnode}); the Latin hypercube study shows the same downward bias shift across all tested samples (Section~\ref{sec:res_lhs}). Because the effective bias is input-dependent, three-form pathways are not exactly orientable. The smallest orientation error occurs near $\phi=\sqrt5-2$, where the calibrated node is nearly unbiased; in this regime the canonicalisation results of \cite{jayathilaka2024two} apply at leading order after replacing $\phi$ by $\phi'$ (Section~\ref{sec:res_canon}).

For dynamics, the full three-form tier satisfies an edge law that is exactly linear in the input, so the continuum reductions of \cite{jayathilaka2024wave} extend to three-form pathways. By contrast, the quasi-steady-state closure breaks this exact linearity. Travelling fronts nevertheless remain of constant speed over the wider bias window $-1/B_2<\phi<1$, …although they are slower tha two-form fronts with the same second-step parameters, because each node must first fill its intermediate form (Section~\ref{sec:res_waves}).

\subsection{Implications for modelling multi-step nodes}

These findings provide practical guidance for network-level modelling. Simply reusing the second-step parameters $(\alpha_2,\beta_2,\phi)$ in a two-form node is systematically inaccurate: the surrogate over-activates for all inputs and throughout transients (Section~\ref{sec:res_nominal}), with steady-state errors of order $0.1$ at moderate saturation. A useful reduction instead requires (i) a lower bias, (ii) a lower effective saturation, and (iii) a modestly slower timescale (up to $\sim10\%$ relative to step~2); close to mass action the bias correction is given by \eqref{eq:phieff}.

Parameter fitting should be matched to the target observable: fits to resting states (Method 1) support steady-state questions such as orientability, whereas fits to rates (Method 2) better preserve dynamic quantities such as front speeds. The reduction becomes unreliable when step~1 is not fast compared with step~2: the closure error then scales as $\alpha_2/\alpha_1$, …and each tier delays the signal while its intermediate form fills, which a single-step two-form node does not reproduce. The reduction is also inappropriate at positive bias: the fitted two-form node loses bistability once $\phi'\gtrsim 1/B'$ (with $B'=2\beta'-1$), while the three-form pathway remains bistable for all $\phi<1$. Finally, qualitative graph rules that replace an inhibited inhibitor by an activator are most trustworthy near $\phi\approx\sqrt5-2$, rather than at $\phi=0$ as suggested by the two-form theory.

\subsection{Biological implications for MAPK cascades}

For MAPK cascades, for example, distributive ERK phosphorylation by MEK, dual phosphorylation is the operational switch, and the three-form structure has two immediate architectural consequences. First, the inactive state is protected to second order: under weak or basal upstream drive the output grows quadratically (Figure~\ref{fig:quad}), so small upstream ``leaks'' do not appreciably activate the cascade, regardless of the nominal bias. This provides a network-level analogue of the ultrasensitivity associated with multisite phosphorylation \cite{HuangFerrell1996,gunawardena2005multisite}. Consequently, representing ERK as a two-form node with positive bias can predict spontaneous activation (Region~3 of \cite{jayathilaka2024wave}) that is absent in the three-form description.

Second, the intermediate form induces an intrinsic negative bias: at neutral input the tier partitions equally among its three forms, so only one third is active, whereas an unbiased two-form node would predict one half. This makes ``inhibited-inhibitor'' $\to$ activator heuristics least reliable near $\phi=0$, precisely where they are often assumed safe. Finally, in the three-form relaxation tier (phosphatase deactivation independent of the upstream signal), bistability is retained, whereas the two-form relaxation analogue R2 is never bistable; multi-form models are therefore required to capture switch-like behaviour in phosphatase-driven modules.

\subsection{Generalisation to $n$-form nodes}

Many proteins undergo modification on more than two sites. For a node with $n$ forms $x_0,\dots,x_{n-1}$ (with $x_0$ unmodified and $x_{n-1}$ active) connected by $n-1$ steps of the form \eqref{eq:flux1} driven by common $P$ and $M$, the balance argument of Section~\ref{sec:rest} extends directly: each step balances independently and the step timescales cancel,
\begin{equation}\label{eq:nrest}
P\,m_k(x_{k-1}^*)=M\,m_k(x_k^*)\qquad(k=1,\dots,n-1),\qquad \sum_{k=0}^{n-1}x_k^*=1 .
\end{equation}
At $\phi=0$ and $y=0$ the resting state is the equal partition, so $A(0)=1/n$. Under equal saturations, the mirror argument of Equation~\eqref{eq:mirror} yields
\begin{equation}\label{eq:ndefect}
\mathcal{D}(y) = A(y)+A(-y)-1=-\sum_{k=1}^{n-2}x_k^*(y),
\end{equation}
so the orientation defect equals the total intermediate occupancy and therefore increases with the number of sites. Near $y=-1$, each step contributes one factor of $(1+y)$, giving $A(y)=O\big((1+y)^{n-1}\big)$. For all $n\ge3$ the inactive uniform state is stable for every $\phi<1$, and applying the argument that led to \eqref{eq:window} to the final modification step suggests the bistable window $-1/B_{n-1}<\phi<1$, where $\beta_{n-1}$ is the saturation of that final step ($k=n-1$) and $B_{n-1}:=2\beta_{n-1}-1$; for $n=3$ this is \eqref{eq:window}.

\subsection{Limitations and open questions}

The relaxation models require a convention for how bias enters when deactivation is upstream-independent; our choice \eqref{eq:gamma} reproduces the qualitative behaviour but quantitative predictions depend on this modelling decision. We derived exact orientation statements for equal saturations ($\beta_1=\beta_2$), although our numerical results include unequal saturations. Stability of interior uniform states was inferred from sign changes of the scalar function $h(a)$ and from the Jacobian at the inactive state, rather than from a full spectral analysis of the uniform pathway. We assumed purely distributive phosphorylation by a shared upstream kinase, omitting processive mechanisms, enzyme sequestration, and phosphatase feedback. Wave propagation was analysed only for uniform pathways, and how the delay added by the intermediate form depends on the step rates, and whether it extends to heterogeneous pathways, remain open. Finally, because transient error measures at a fully on stimulus conflate response-time differences with steady-state offsets, both types of error should be reported when benchmarking network-level reductions.

\subsection{Conclusion}

Sequential activation is not a two-form switch ``with extra steps''. Three-form tiers retain the tractable resting-state structure of two-form nodes and coincide with them in the mass-action limit, but only after introducing an input-dependent effective bias below the nominal one. The intermediate form creates an intrinsic negative bias (precluding exact orientability) and confers quadratic protection of the inactive state, which expands the bistable window and the range of travelling fronts …while slowing each front, since every node must first fill its intermediate form. After appropriate recalibration, two-form reductions can capture much of the network-level behaviour near neutral bias, and the present results delineate where such reductions necessarily fail.

% \appendix

\appendix
\clearpage

\section{The admissible root of the closure quadratic}\label{app:root}

Write \eqref{eq:quad} as $a\bar{x}^2+b\bar{x}+c=0$ with $a=-(\phi+y)$, $b=(\phi+y)X-(1+\phi y)K_1$ and $c=\tfrac12PK_1X\ge0$. At the ends of $[0,X]$,
\[
q(0)=\tfrac12PK_1X\ge0,\qquad q(X)=K_1X\Big[\tfrac12P-(1+\phi y)\Big]=-\tfrac12MK_1X\le0,
\]
using $1+\phi y=\tfrac12(P+M)$ from \eqref{eq:PMid}, so $q$ has a root in $[0,X]$. It has exactly one:
\begin{itemize}
\item if $\phi+y>0$, $q$ is a downward parabola and the product of its roots, $c/a$, is negative, so one root is negative and exactly one lies in $[0,X]$;
\item if $\phi+y<0$, $q$ is an upward parabola, negative only between its roots; since $q(X)\le0$, $X$ lies between them, so the smaller root lies in $[0,X]$ and the larger exceeds $X$ (which would make $x=X-\bar{x}$ negative);
\item if $\phi+y=0$, $q$ is linear with root $\bar{x}=PX/(P+M)=X/2$, since $P=M$.
\end{itemize}
Rationalising the quadratic formula gives the roots as $2c/\big(-b\mp\sqrt{b^2-4ac}\big)$, a form that remains valid when $a=0$. The admissible root is the one with the plus sign in the denominator. If $a<0$, then $b^2-4ac\ge b^2$, so $-b+\sqrt{b^2-4ac}\ge0$ and the root is non-negative while the other is negative. If $a>0$, both roots are positive, $-b>0$, and the larger denominator $-b+\sqrt{\cdot}$ gives the smaller, admissible root. If $a=0$, then $b=-(1+\phi y)K_1<0$, so $-b+|b|=-2b$ and the formula returns $c/(-b)$, the linear solution. Substituting $a,b,c$ and $b^2-4ac=b^2+2(\phi+y)PK_1X$ gives \eqref{eq:Phi}. The relaxation case \eqref{eq:quadR} is simpler: the leading coefficient is $1$, $f(0)=\beta_1r_RX\ge0$ and $f(X)=-K_1X\le0$, so the smaller root, \eqref{eq:PhiR}, is the unique root in $[0,X]$.

\section{Validity of the fast-first-step closure}\label{app:tikhonov}

Let $\varepsilon:=\alpha_2/\alpha_1$ and $\tau:=\alpha_2t$. In the coordinates $(x,\bar{\bar{x}})$, with $\bar{x}=1-x-\bar{\bar{x}}$, the catalytic tier reads
\[
\varepsilon\,\frac{\dd x}{\dd\tau}=-\frac{\beta_1}{8}\Big[P\,m_1(x)-M\,m_1(1-\bar{\bar{x}}-x)\Big],\qquad
\frac{\dd\bar{\bar{x}}}{\dd\tau}=\frac{\beta_2}{8}\Big[P\,m_2(1-\bar{\bar{x}}-x)-M\,m_2(\bar{\bar{x}})\Big].
\]
For $\varepsilon\to0$ the fast variable relaxes to the slow manifold $x=X-\Phi(X)$, on which the slow equation is the closed node \eqref{eq:closed}. The derivative of the fast right-hand side with respect to $x$ at fixed $\bar{\bar{x}}$ is $-\frac{\beta_1}{8}\big[P\,m_1'(x)+M\,m_1'(X-x)\big]<0$ whenever $P+M=2(1+\phi y)>0$, i.e.\ for all $|\phi|<1$, so the manifold is uniformly attracting. By Tikhonov's theorem \cite{Tikhonov1952,Fenichel1979}, after an initial layer of duration $O(1/\alpha_1)$ the tier and the closed node differ by $O(\varepsilon)$: $\bar{\bar{x}}_{\rm tier}(t)-\bar{\bar{x}}_{\rm closed}(t)=O(\alpha_2/\alpha_1)$. For R3 the fast right-hand side is $-\frac18\big[\beta_1P\,m_1(x)-(1-\phi)(X-x)\big]$, whose derivative with respect to $x$ is $-\frac18\big[\beta_1P\,m_1'(x)+(1-\phi)\big]<0$, and the same conclusion holds for the closed relaxation node \eqref{eq:closedR}. Experiment E5 confirms the predicted slope $-1$ of the closure error against $\alpha_1/\alpha_2$ (Figure~\ref{fig:lhs_scatter}).

\section*{Supplementary figures}\label{app:suppfigs}
\setcounter{figure}{0}
\renewcommand{\thefigure}{S\arabic{figure}}
\section*{Pathway-by-pathway orientation errors}
\label{app:suppfigs}

\begin{figure}[H]
\centering
\includegraphics[width=0.65\textheight]{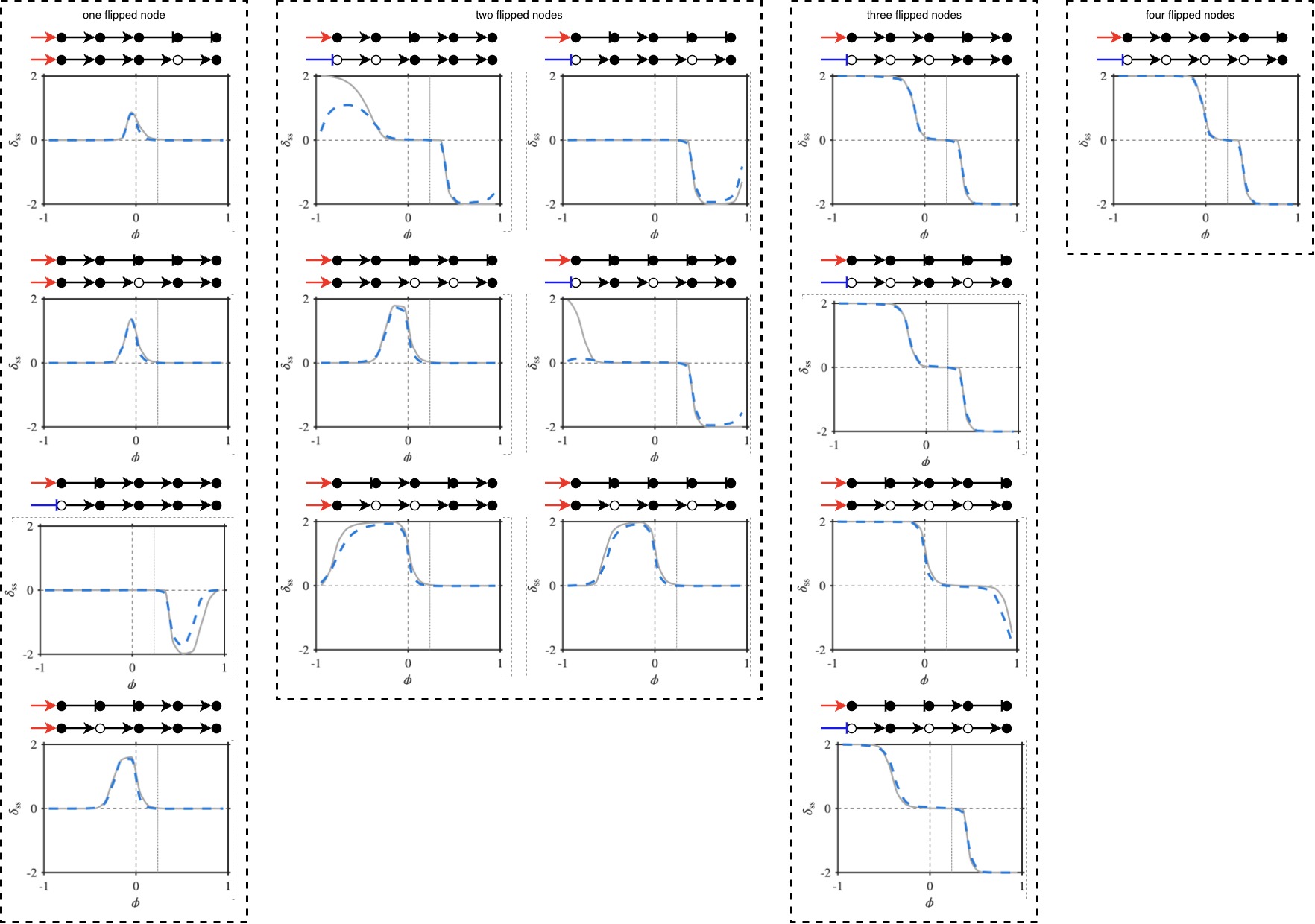}
\caption{Steady-state orientation error $\delta_{\rm ss}$ \eqref{eq:dss} for the NRA pathway (blue, dashed), in which every C3 node is replaced by its Method~1 two-form node, and for C3 (grey) for reference. The chart arrangement is the same as that of Figure~\ref{fig:canonss}.}
\label{fig:canonss_nra}
\end{figure}

\begin{figure}[H]
\centering
\includegraphics[width=0.65\textheight]{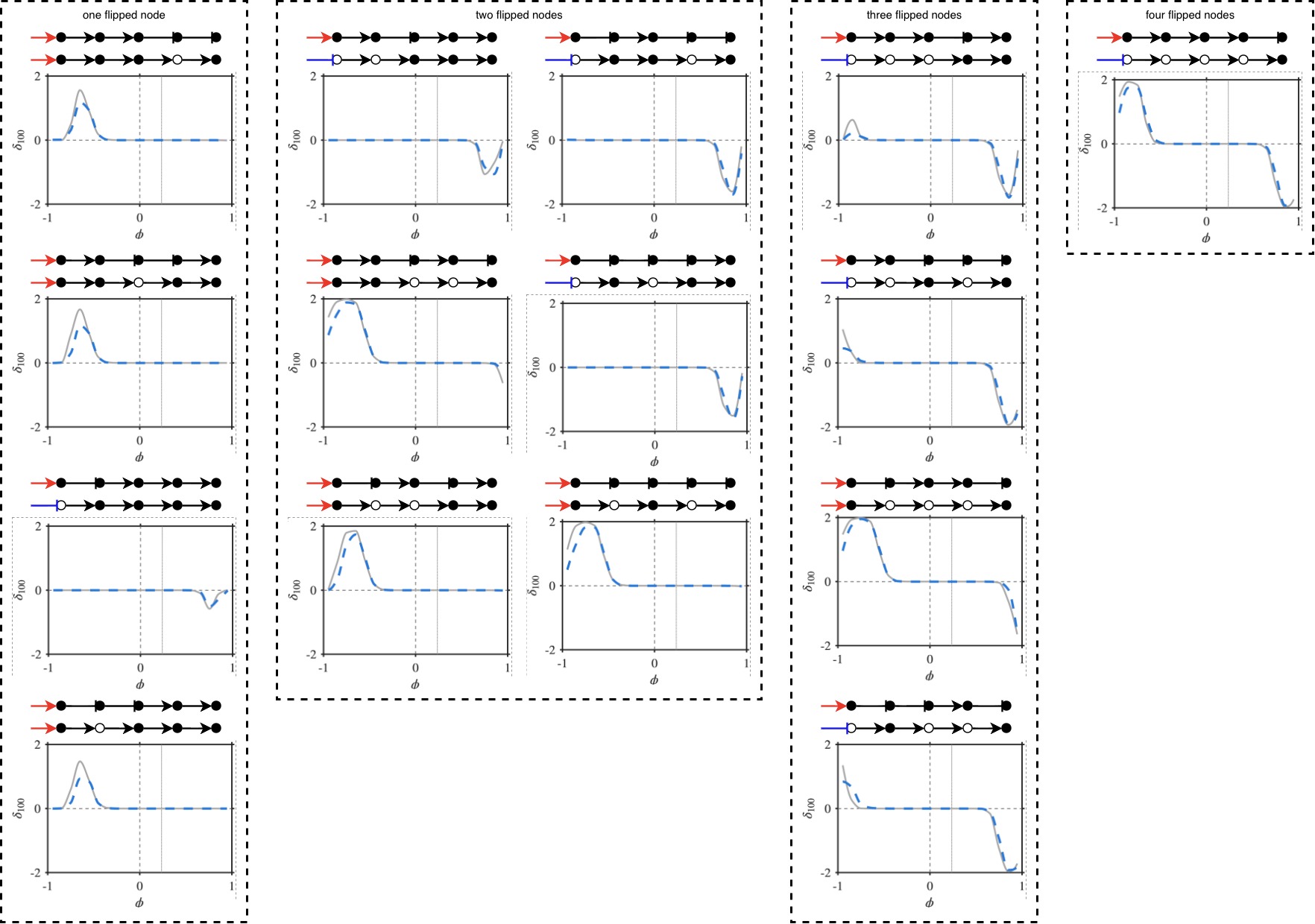}
\caption{Transient orientation error $\delta_{100}$ \eqref{eq:d100} for the NRA pathway with Method~2 nodes (blue, dashed) and for C3 (grey) for reference. The chart arrangement is the same as that of Figure~\ref{fig:canonss}.}

\label{fig:canonT_nra}
\end{figure}

\begin{figure}[H]
\centering
\includegraphics[width=0.65\textheight]{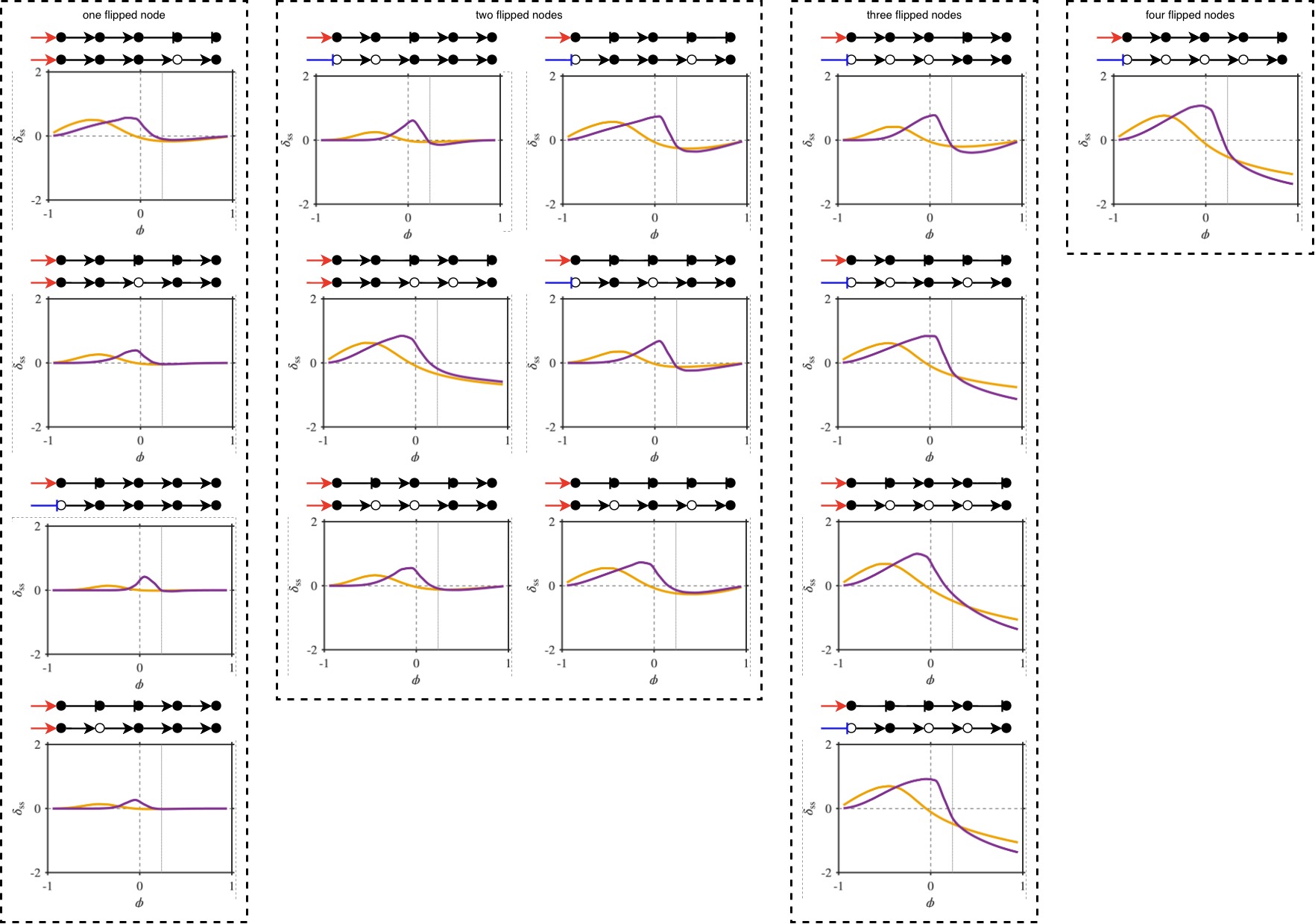}
\caption{Steady-state orientation error $\delta_{\rm ss}$ \eqref{eq:dss} for the two-form relaxation model R2 (gold) and the three-form relaxation model R3 (purple). The chart arrangement is the same as that of Figure~\ref{fig:canonss}.}
\label{fig:canonss_relax}
\end{figure}

\begin{figure}[H]
\centering
\includegraphics[width=0.65\textheight]{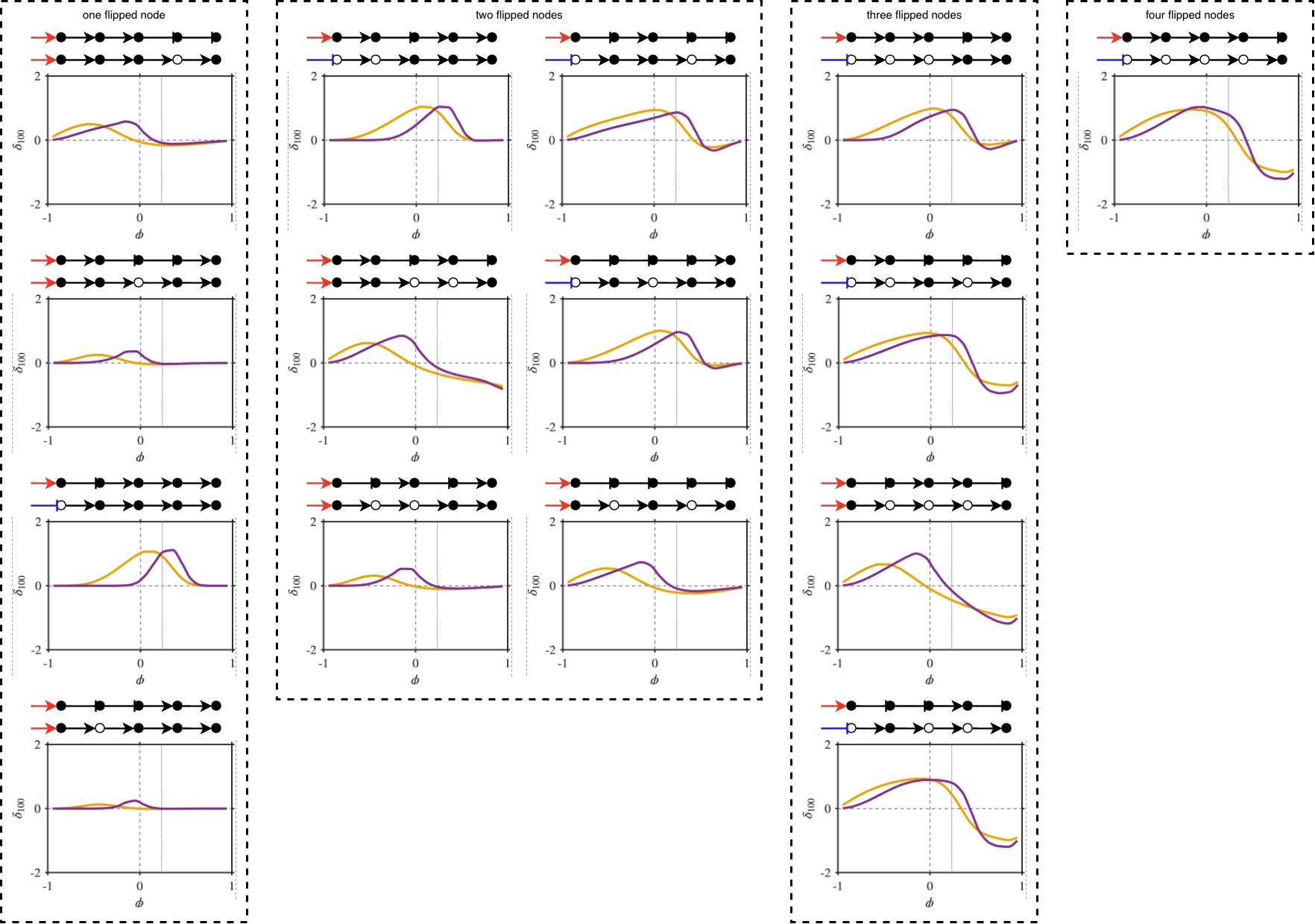}
\caption{Transient orientation error $\delta_{100}$ \eqref{eq:d100} for R2 (gold) and R3 (purple). The chart arrangement is the same as that of Figure~\ref{fig:canonss}.}
\label{fig:canonT_relax}
\end{figure}

This appendix shows, for each of the $15$ linear pathways of Section~\ref{sec:res_canon}, the orientation error against the bias $\phi$. Figures~\ref{fig:canonss} and~\ref{fig:canonT} compare the catalytic models C2 and C3, Figures~\ref{fig:canonss_nra} and~\ref{fig:canonT_nra} the NRA pathway (with C3 in grey for reference), and Figures~\ref{fig:canonss_relax} and~\ref{fig:canonT_relax} the relaxation models R2 and R3. In each pair, the first figure uses the steady-state measure $\delta_{\rm ss}$ \eqref{eq:dss} and the second the transient measure $\delta_{100}$ \eqref{eq:d100}.

All six figures share the layout of Figure~6 of \cite{jayathilaka2024two}. Above each chart, the top row shows the pathway and the second row its oriented form, obtained by the orientation rule of Section~\ref{sec:background}: arrows are activations, bars are inhibitions, and hollow circles are the nodes flipped in the orienting process. The stimulus is drawn red when it is an activation and blue when it is an inhibition, so a blue stimulus in the second row marks a pathway whose stimulus changes type on orientation. The charts are arranged in columns by the number of flipped nodes (one node in the first column, two in the second, three and four in the third), and within each column from top to bottom so that pathways whose flips lie further upstream come first. Each chart plots the error against $\phi\in[-1,1]$; an error of $0$ means that the pathway and its oriented form give the same output, and $\pm2$ means that they settle at opposite extremes. We call a pathway \emph{accurate} at a bias $\phi$ when $|\delta|<0.1$, and refer to pathways by their internal edges from node~1 to node~5 (A activation, I inhibition).

\emph{NRA, steady-state measure (Figure~\ref{fig:canonss_nra}).} The NRA curve lies on or close to the C3 curve in every chart; over all pathways and biases the median difference between the two is $0.013$. In the first column the two have the same accurate ranges, and the NRA reproduces the C3 error window that straddles $\phi=0$ in the three pathways whose stimulus does not change type, with peak errors within $0.06$ of C3. In the second and third columns and in the four-flip pathway, the NRA accurate range is that of C3 moved one grid step towards negative bias: where the range is bounded above, it ends at $\phi=0.25$ instead of $0.35$, and where it is bounded below (A--I--A--I, I--A--I--A, I--I--I--I and I--A--A--I), it starts at $\phi=0.15$ instead of $0.25$. This shift is consistent with the NRA replacing the nominal bias by the fitted bias $\phi'<\phi$ (Section~\ref{sec:res_bestnode}). The largest NRA--C3 differences occur only at that single grid point, where one model has already failed and the other has not; elsewhere, the NRA reproduces the sign and size of the C3 errors, including the values near $\pm2$ beyond the critical bias.

\emph{NRA, transient measure (Figure~\ref{fig:canonT_nra}).} Under the transient measure the NRA and C3 curves are almost indistinguishable inside the accurate ranges (median difference $2\times10^{-4}$), and the accurate ranges coincide in ten of the $15$ pathways and differ by one grid step in the other five. The two models differ only outside these ranges. In the first column, the three pathways whose stimulus does not change type fail less severely in the NRA than in C3 at strongly negative bias (peak errors $0.95$ to $1.23$ against $1.42$ to $1.63$ at $\phi=-0.65$); in the other charts the peak errors agree to within about $0.1$.

\emph{Relaxation models, steady-state measure (Figure~\ref{fig:canonss_relax}).} The relaxation errors differ in kind from the catalytic ones: they vary smoothly with $\phi$, have no critical bias, and never reach $\pm2$ (the largest is $1.36$ in magnitude). In the first column the errors are small, at most $0.58$. R2 is accurate over most of the bias range for I--A--A--A, I--I--A--A and A--I--I--A, but for A--A--I--I only for $\phi\ge0.75$. In these pathways the R2 error peaks at negative bias, near $\phi=-0.45$, and the R3 error near $\phi=0$, again reflecting the negative bias of the intermediate form. In the second column, the pathways whose stimulus changes type show opposite behaviour in the two models: R3 is accurate at negative bias and R2 at positive bias. Of the other three, A--I--A--I and I--I--I--I are accurate in either model only at the most negative biases. In the third column and in the four-flip pathway, the error is small only for $\phi\le-0.85$, where both outputs are switched off, and grows steadily with $\phi$ to about $-1.05$ (R2) and $-1.35$ (R3) at $\phi=0.95$, so the oriented pathway settles more active than the original. The exception is A--A--I--A, whose error is positive and peaks near neutral bias. In every chart the largest R3 error exceeds the largest R2 error.

\emph{Relaxation models, transient measure (Figure~\ref{fig:canonT_relax}).} In the pathways whose stimulus does not change type, the transient errors are close to the steady-state errors of Figure~\ref{fig:canonss_relax}, because relaxation nodes have nearly settled by $t=100$. The pathways whose stimulus changes type behave differently. In I--A--A--A, in the three such pathways of the second column, and in A--A--I--A, a large positive error of about $1$ appears near neutral bias, for R2 at $\phi\approx0.05$--$0.15$ and for R3 at $\phi\approx0.25$--$0.35$; this error is absent under the steady-state measure. It arises from the full stimulus. In the original pathway node~1 is driven by $y=1$ and, being a relaxation node, stays below full activation, whereas in the oriented pathway node~1 is driven by $y=-1$, where $P=0$ and it switches off completely, so the flip is not exact even at the first node. In the remaining charts of the third column and in the four-flip pathway, the error grows towards about $-1$ at large positive bias, as at steady state. Because relaxation nodes never reach $\chi=\pm1$, errors of this size persist near neutral bias, which is why the relaxation curves in Figure~\ref{fig:canonsum_relax} (right) stay between $0.3$ and $0.6$ where C3 is essentially exact.

\bibliographystyle{plainnat}
\bibliography{paper_refs}

\end{document}